\documentclass[11pt]{article}
\PassOptionsToPackage{hyphens}{url}
\PassOptionsToPackage{dvipsnames}{xcolor}
\usepackage{xcolor}

\usepackage{setspace,graphicx,epstopdf,amsmath,amsfonts,amssymb,amsthm}
\usepackage{enumitem,rotating}
\usepackage{hyperref,float}
\usepackage{natbib}

\usepackage{booktabs}
\usepackage{pdflscape}
\usepackage{chngcntr}
\usepackage{longtable}
\usepackage{subfig}
\usepackage{graphicx}
\usepackage{adjustbox}
\usepackage{multirow}

\usepackage{titlesec}
\newcommand{\periodafter}[1]{#1.}
\titleformat{\subsubsection}[runin]
{\normalfont\bfseries}{\thesubsubsection}{1em}{\periodafter}

\usepackage[margin=1in]{geometry}

\newtheorem{corollary}{Corollary}
\newtheorem{proposition}{Proposition}

\newcommand{\papertitle}{When Money Cannot Buy Compute: Model Design, Competition and Subsidies in the LLM Market}
\usepackage{mathtools,bm,array,tabularx,needspace}
\hypersetup{colorlinks=true,linkcolor=NavyBlue,citecolor=ForestGreen,urlcolor=RoyalBlue,breaklinks=true,hypertexnames=false,pdftitle={\papertitle},pdfauthor={Difang Huang, Shuo Jiang, Boyao Wu, Xiaoyue Xu}}

\newtheorem{lemma}{Lemma}
\theoremstyle{remark}
\newtheorem{remark}{Remark}
\theoremstyle{plain}

\newcommand{\tr}{\mathrm{tr}}
\newcommand{\se}{\mathrm{sv}}
\newcolumntype{Y}{>{\raggedright\arraybackslash}X}
\newcolumntype{P}[1]{>{\raggedright\arraybackslash}p{#1}}
\newcolumntype{Q}[1]{>{\centering\arraybackslash}p{#1}}

\begin{document}

\setlist{noitemsep}
\onehalfspacing

\title{{\Large\bf \papertitle}\thanks{Alphabetically ordered. The authors contribute equally to this project.}}

\author{%
	{\bf Difang Huang}\\ Chinese Academy of Sciences\\[6pt]
	{\bf Shuo Jiang}\\ Xiamen University\\[6pt]
	{\bf Boyao Wu}\\ University of International Business and Economics\\[6pt]
	{\bf Xiaoyue Xu}\\ University of Chinese Academy of Sciences}

\date{December 2026}

\maketitle
\thispagestyle{empty}

\clearpage
\pagenumbering{arabic}

\doublespacing

\begin{center}{\Large\bf \papertitle}\end{center}

\vspace*{0.5in}

\centerline{\bf Abstract}
\medskip
Some governments restrict the computing power used to train large language models, and others subsidize it. When can a subsidy offset a restriction? In our model, developers choose model size and training data under compute limits and then compete in application programming interface (API) prices, while independent hosts serve open-weight models at cost. A subsidy leaves a constrained developer's models unchanged until it covers the gap between the price of additional compute and its value to the developer. Market data do not reveal this gap, because developers that differ only in it choose the same models and prices and respond identically to a lower cap on total compute. Training efficiency acts as additional compute and improves models at every gap. We calibrate and estimate the model with data on 244 API products. Removing the sparse architectures that Chinese developers have documented would lower their spending share from 19.8\% to 13.2\%, about as much as halving their compute. A 50\% subsidy raises the share to 41.6\% if constrained developers already buy compute at the margin and has no effect if additional compute costs twice its value to them. Doubling training efficiency raises it to at least 27.8\% in either case.

\bigskip
\noindent\textit{Keywords}: compute restrictions; training subsidies; export controls; large language models; algorithmic efficiency; model design; price competition; open-weight models

\medskip
\noindent\textit{JEL codes}: D45, L13, L86, O33, O38, F13

\clearpage

\section{Introduction}\label{sec:intro}

Computing power has become an instrument of technology policy. U.S. export controls on advanced accelerators restrict Chinese developers' access to the input that trains large language models (LLMs) \citep{fr2023rule}, and a government that wants to support the affected developers can subsidize that input. Neither measure acts on capability directly. A developer turns compute into a model by choosing how many parameters to train and on how much data. It then sells access through an application programming interface (API) in competition with rivals that also adjust. The commercial effect of a compute restriction, and the support that could offset it, therefore depend on how design and competition respond.

They also depend on something that usage data do not reveal. A developer that values its next unit of compute at several times what a rival pays may be unable to obtain more hardware at any price, may be able to buy it only at a steep premium, or may already be buying it at that premium. All of these situations can generate the same observed compute, the same models, and the same market shares, yet they call for different policies. This paper asks how restrictions on training compute shape model design and API competition, and when a training subsidy can offset a restriction.

We develop a two-stage oligopoly model that links LLM training technology to strategic design and API pricing under heterogeneous compute limits. Developers first choose active parameters and training tokens for their product portfolios. Developers of closed models then compete in prices, while independent hosts serve open-weight models at cost. Scaling laws determine capability, active model size determines serving cost, and constant-expenditure logit demand translates these attributes and prices into spending shares. Open-model programs value adoption because hosts leave them no serving margin. The game remains tractable despite multiproduct design and pricing. Building on the aggregative approach of \citet{nocke2018multiproduct}, we reduce closed-model pricing to a scalar market-clearing condition and establish its unique equilibrium. An exact frontier between compute and attractiveness then separates the engineering allocation at a given compute budget from the strategic choice of total compute, and concavity of equilibrium profits yields a pure-strategy subgame-perfect equilibrium under restrictions on primitive elasticities.

The equilibrium shows what each form of support can do for a constrained developer. We let a developer buy compute at a normal price up to its limit and at a premium beyond it. A limit that cannot be exceeded and a developer that already buys at the margin are then the two ends of one range. A training subsidy leaves the developer's models unchanged until its rate passes a threshold, which equals the fraction of the premium price that the developer's own valuation of compute does not cover. Past the threshold, the subsidy works as a smaller one would for a developer without a limit. An efficiency gain has no threshold. It expands usable compute and lowers its effective price at the same time, so it improves models at every premium, and by at least as much as a subsidy that cuts the cost of compute in the same proportion. An efficiency gain equal to the ratio of unrestricted to permitted compute restores the outcome without the limit, including rivals' designs, prices, and consumer surplus. That a price instrument loses force at a binding quantity constraint is familiar from the theory of rationing \citep{neary1980theory} and from the comparison of price and quantity regulation \citep{weitzman1974prices}. The model shows where between these cases a subsidy begins to work, and what changes when the rationed input passes through technical design, when architecture and efficiency act as additional units of it, and when rivals respond in both design and price.

The same analysis limits what a regulator can learn from the market. Developers that differ only in the premium they face use the same compute, offer the same models at the same prices, attract the same spending, and respond identically to a lower cap on their total compute. Public data on the API market can therefore support a prediction of what such a cap would do, while they are silent on what a subsidy would do. The premium shows up only in how much compute a developer buys when demand grows or when the price of compute changes.

We take the model to usage on the OpenRouter gateway, where we observe 244 API products over 46 weeks between January 2025 and April 2026, linked to disclosed training designs, capability benchmarks, and hosting prices. Disclosed training runs show how far architecture can stand in for compute. A sparse architecture holds many more parameters than it activates on any token. At our estimate, a tenfold increase in the ratio of total to active parameters is worth a 4.5-fold increase in training compute, and the calibrated market values the architectures that developers have documented.

The calibrated market shows how much these differences matter. Halving the training compute of every Chinese program lowers the Chinese share of API spending from 19.8\% to 13.4\% at every premium. Removing the sparse architectures that Chinese developers have documented would lower it to 13.2\%, so these designs are worth about as much to them as half of their compute. A 50\% training subsidy to the constrained programs raises the share to 41.6\% if they already buy compute at the margin, and it has no effect if additional compute costs twice what it is worth to them or cannot be bought. Doubling their training efficiency raises the share to at least 27.8\% in all of these cases. This pattern holds in every specification we examine.

These results require knowing which developers are constrained and not how tightly. Under conditions that we state, the spending that an open portfolio attracts per unit of training compute measures a developer's marginal cost of compute relative to an unconstrained firm. The measure separates Alibaba, which operates one of China's largest clouds, from DeepSeek, Kimi, and Zhipu, whose ratios are several times higher. We use the measure only to classify developers, and the policy comparisons are the same whatever the size of a ratio above one.

\subsection{Related Literature}\label{sec:literature}

This paper relates first to research on the organization and pricing of AI markets. \citet{mahmood2024pricing} studies price competition between generative-AI providers with different task performance. \citet{bergemann2026menu} derive optimal menus of inference and fine-tuning token budgets, including multiple differentiated models and competition between a proprietary leader and an open-source fringe. \citet{raghavan2026competition} shows that competition among content producers favors diverse generative models. Empirically, \citet{demirer2025emerging} document API price declines and estimate demand responses using model-level prices and usage, and \citet{egan2026competition} estimate demand and supply for consumer subscriptions from card transactions. \citet{azoulay2024old} analyze strategic openness and control of complementary assets, \citet{jamison2026competing} model openness as a dynamic investment in adoption and subsequent quality, and \citet{gans2024market} synthesizes the sources of market power across AI inputs and outputs. We add a training stage with heterogeneous access to compute. A restriction on training resources then changes which models developers sell, what those models cost to serve, and how rivals price.

The paper also builds on research that explains how compute becomes model performance. Scaling laws characterize how training loss varies with model size, data, and compute \citep{kaplan2020scaling,hoffmann2022}. Adding deployment costs changes the preferred design. \citet{sardana2024beyond} show how sufficiently high inference demand favors smaller models trained on more data than a training-only criterion would prescribe, and \citet{hao2026theory} analyze profit-maximizing training by a monopolist, distinguishing compute-bound and data-bound regimes. We place this design problem in an oligopoly and show that competition affects the scale of compute but leaves the optimal mix of parameters and data at given compute unchanged.

Finally, the paper contributes to research on policies that act on technological inputs. \citet{sastry2024computing} explain why compute is a tractable governance target and recognize that efficiency improvements can weaken the durability of compute-based restrictions. \citet{han2024mapping} measure technology decoupling between the United States and China and relate industrial policy to firm innovation and performance. \citet{qian2026economics} analyze compute subsidies and competition policy in an AI supply chain with one foundation-model provider and two downstream firms. While this work highlights technological adaptation as a concern, it does not characterize the equilibrium in which compute limits, model design, and API prices are determined jointly among competing developers. Existing frameworks therefore do not determine when a training subsidy can offset an access restriction, how competitors adjust, or what market data reveal about either question. Our analysis addresses these questions. Proofs, a numerical example, data construction, additional results, and limitations are in the Online Appendix.

\section{Industry Setting and Data}\label{sec:setting}

\subsection{Compute, Model Design, and Export Controls}\label{sec:background}

A language model is trained by passing tokens of text through a network of parameters. Training compute is approximately $C=6ND$ floating-point operations (FLOP), where $N$ is the number of parameters active on each token and $D$ is the number of training tokens, and the developer chooses the balance between them. Larger models reach lower loss with a given amount of data but cost more to serve \citep{hoffmann2022,sardana2024beyond}. Many recent models are sparse, meaning that they contain many more parameters than they activate on any token, which raises capability without raising the computation per token.

Users reach models in two ways. Closed models are available only through their developers' APIs and authorized cloud platforms, and their developers set prices. Open-weight models can be downloaded and run by anyone, so third-party hosts compete to serve them. Gateways such as OpenRouter route requests from application developers to many models and hosts through one interface and publish rankings of usage over seven-day windows.

U.S. export controls restrict Chinese access to advanced accelerators. The rule of October 7, 2022, restricted Nvidia's A100 and H100 chips, partly through a threshold on interconnect bandwidth \citep{fr2022rule}; Nvidia answered with the A800 and H800, which fell below that cap. The later rule of October 17, 2023, replaced the criterion with measures of total performance and performance density, bringing those modified chips under the restrictions as well \citep{fr2023rule}. 
The rules of December 2, 2024, extended controls to high-bandwidth memory and additional Chinese entities \citep{fr2024rule}, and in January 2025 Zhipu AI was added to the Entity List \citep{fr2025zhipu}. Each rule redefined the technical object of control and was followed by a redesign of chips or of models. 
Policy then moved in both directions. 
Nvidia's H20, designed to meet the 2023 rule, became subject to a licensing requirement in April 2025 \citep{nvidia2025form8k}. In July 2025, the U.S. government indicated that it would grant H20 export licenses \citep{reuters2025h20}, while Chinese regulators raised security concerns and discouraged domestic purchases  \citep{register2025cac,standard2025h20}. 
In January 2026, license applications for chips such as the H200 shifted from a presumption of denial to case-by-case review, subject to a cap that limits shipments of a product to China and Macau, measured by aggregate processing performance, to half the volume of the same product shipped for U.S. end use \citep{bis2026licensereview}. 

\subsection{Data}\label{sec:data}

We combine the public sources listed in Table \ref{tab:datasources} of the Online Appendix.

\paragraph{Usage.} We construct a model-level usage panel covering 46 observed weeks between January 2025 and April 2026 using OpenRouter's public rankings recovered from the Internet Archive \citep{orcatalog}. The rankings report request counts and input and output token volumes over seven-day windows. We select platform-wide rankings that list at least 150 paid standard API products before matching to Artificial Analysis, retaining one ranking per observed week. We treat different model versions as distinct API products. Following matching and sample screening, the final analysis panel contains 5,386 product-week observations for 244 API products from 30 developers.

\paragraph{Capability and prices.} Artificial Analysis (AA) provides a capability index, input and output token list prices, release dates, and indicators for open weights and reasoning. We standardize capability within each contemporaneous AA snapshot, so $x_{jt}$ measures a model's relative capability under the benchmark definition used in that week.\footnote{Within each AA snapshot, we subtract the mean capability score from each model's score and divide by the standard deviation, using AA's contemporaneous index definition.} We match OpenRouter API products to AA records for the same model versions. Matched products account for 86.2\% of requests in the retained rankings. After screening for positive prices and available capability scores, the final analysis panel covers 81.4\% of requests and 86.6\% of tokens in the same rankings. Based on the average request composition in the retained weekly rankings, we define each product's price as the listed cost of a standardized request containing 5,957 input and 353 output tokens. \mbox{We calculate} spending by valuing observed input and output token volumes at their respective list prices.\footnote{Across 19 weekly rankings with comparable gateway-reported spending, the correlation between log product spending shares based on gateway-reported and list-price spending is 0.97.}

\paragraph{Technology and compute.} We link 77 API products to 66 training records using Epoch AI data and model documentation \citep{epochrecords}. The classification of developers uses 60 of these records for open-weight models, 37 Chinese and 23 U.S. For technology calibration, we compile and cross-check total and active parameter counts, training-token counts, and base-model MMLU accuracy for 50 dense and 10 sparse models using technical reports and model cards \citep{hendrycks2021mmlu}. We use Epoch AI's compute estimates for closed U.S. models. For models with documented active parameter counts and training-token counts, we construct compute proxies using $C\approx6ND$, where $N$ is the number of parameters active per token and $D$ is the number of training tokens \citep{hoffmann2022}.\footnote{For example, DeepSeek-V3's 37 billion active parameters and 14.8 trillion training tokens imply approximately $3.3\times10^{24}$ FLOP of pretraining compute \citep{deepseek2024v3}.}

\paragraph{Hosting, downloads, and compute prices.} We obtained hosting prices for 1,384 endpoints covering 336 models across 80 providers from OpenRouter's endpoints API. We collected all-time and 30-day model-download counts from Hugging Face for 220 open-weight runs.\footnote{Hosting prices and download counts were collected after the usage window and are used as cross-sectional snapshots.} We compiled 20 quotes for renting accelerator servers in China, dated between October 2025 and October 2026, and compared prices per unit of compute with U.S. rental benchmarks for the corresponding dates.

\subsection{Stylized Facts}\label{sec:facts}

\begin{figure}[!htbp]
\centering
\includegraphics[width=.8\textwidth]{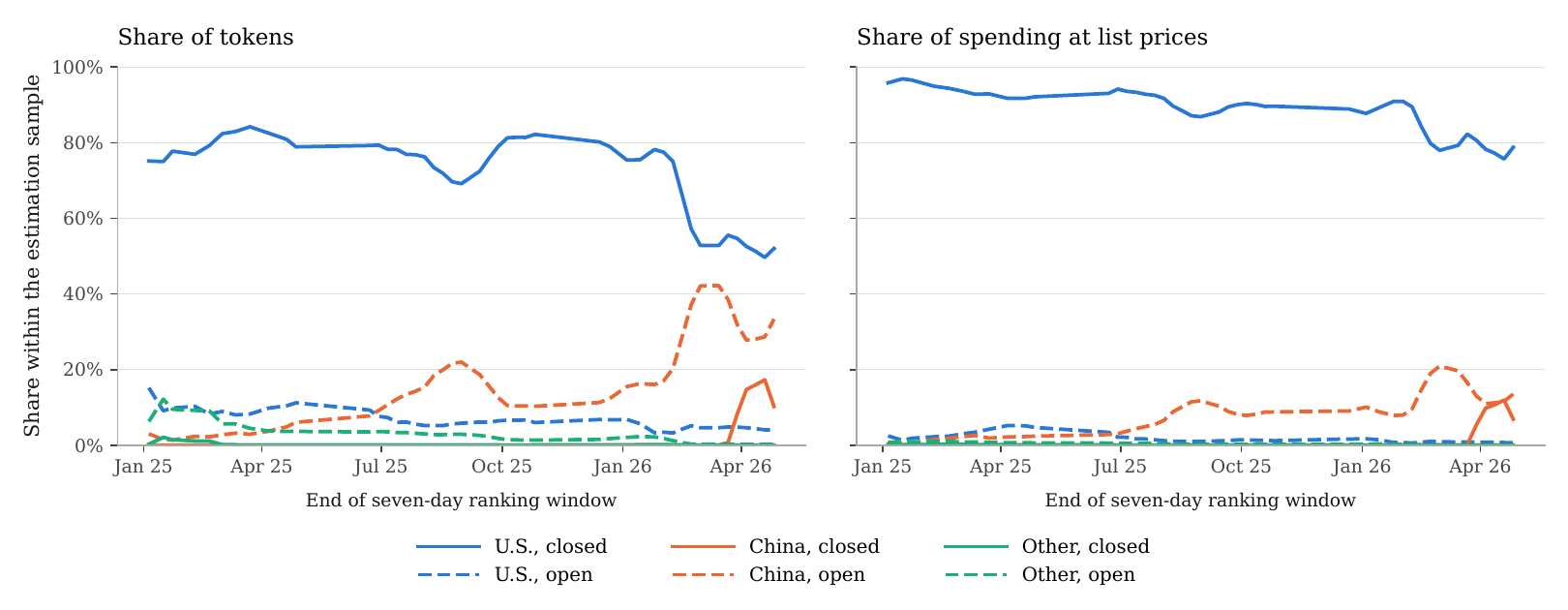}
\caption[Usage by developer origin and model openness]{{\bf Usage by developer origin and model openness.} Shares of matched tokens (left) and of spending at list prices (right), four-week moving average.}\label{fig:usage}
\end{figure}

Table \ref{tab:datastats} and Figure \ref{fig:usage} summarize key empirical patterns in the sample. Chinese models gained usage share rapidly, led by open-weight models. Between the first and last eight observed weekly rankings, Chinese models' share of tokens in the analysis panel rose from 3.1\% to 42.6\%, and their share of spending at list prices from 2.0\% to 19.8\%. The lower spending share reflects lower API prices relative to the U.S. closed models that dominate spending.

Prices are widely dispersed. Across the full panel, the 90th percentile of closed-model prices is 150 times the 10th percentile. At comparable capability, closed models have substantially higher API prices than open-weight models (Figure \ref{fig:pricecap} in the Online Appendix).

\begin{figure}[!htbp]
\centering
\includegraphics[width=.7\textwidth]{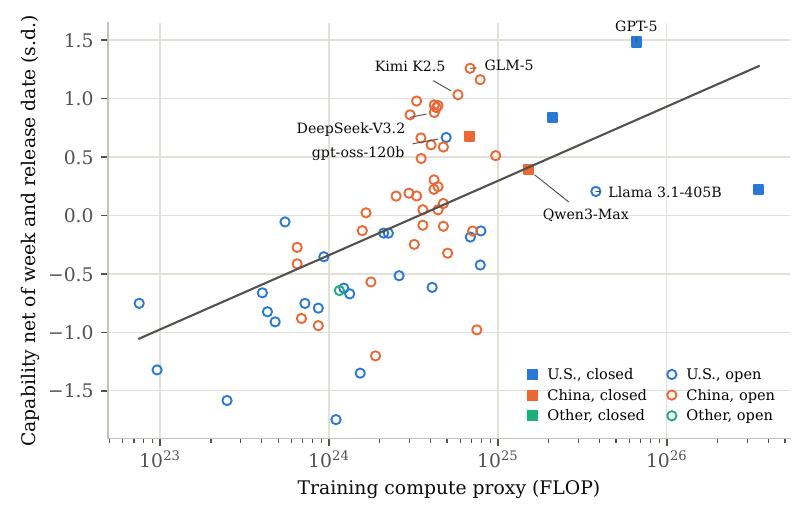}
\caption[Compute and capability in the market]{{\bf Compute and capability in the market.} Each mark is a training run. Capability is net of week means and of the release-date slope in Table \ref{tab:computereg}, column (1). The line has that column's compute slope.}\label{fig:computecap}
\end{figure}

Chinese models also achieve higher capability at comparable training compute (Figure \ref{fig:computecap}). Controlling for training compute, release timing, reasoning status, openness, and week effects, Chinese models score 0.33 standard deviations higher than non-Chinese models (Table \ref{tab:computereg}, column (2), in the Online Appendix). Together, these patterns motivate a model with price dispersion, competitive hosting of open-weight models, and differences in developers' technical and architectural efficiency.

\begin{table}[!htbp]
\small\centering
\caption{\textbf{Usage shares, prices, and capability by developer origin and model openness.} First 8 and Last 8 refer to the first and last eight observed weekly rankings. Token and spending shares are calculated from period totals within the analysis panel, with spending valued at list prices. Price and capability are medians across product-week observations in the last eight rankings. Price is in U.S. dollars per 1,000 standardized requests; capability is the AA index standardized within each snapshot. Different model versions are distinct API products. Product counts are group-specific; one product observed under both openness statuses is counted in both groups.}\label{tab:datastats}
\resizebox{\textwidth}{!}{\begin{tabular}{lrrrrrrrr}\toprule
& & & \multicolumn{2}{c}{Token share (\%)} & \multicolumn{2}{c}{Spending share (\%)} & \multicolumn{2}{c}{Last eight rankings}\\
Group & \shortstack[r]{API\\products} & Obs. & First 8 & Last 8 & First 8 & Last 8 & \shortstack[r]{Median\\price} & \shortstack[r]{Median\\capability}\\\midrule
U.S., closed & 91 & 2,288 & 82.4 & 52.8 & 93.0 & 79.4 & 8.11 & 0.43\\
U.S., open & 40 & 968 & 9.5 & 4.4 & 4.0 & 0.7 & 1.25 & $-$0.81\\
China, open & 71 & 1,235 & 3.1 & 32.3 & 2.0 & 13.2 & 3.51 & 0.30\\
China, closed & 7 & 51 & 0.0 & 10.3 & 0.0 & 6.7 & 4.04 & 1.69\\
Other, open & 29 & 671 & 4.9 & 0.2 & 0.7 & 0.0 & 1.58 & $-$0.74\\
Other, closed & 7 & 173 & 0.1 & 0.0 & 0.2 & 0.0 & 3.09 & $-$0.25\\
\bottomrule\end{tabular}}
\end{table}

\section{Model}\label{sec:model}

Developers sell AI models through APIs. The game has two stages. In the first, each firm chooses the designs of its models, which fix their capability, their serving cost, and the compute the firm uses. In the second, firms set prices given all designs. We present the model for a single API market.

\subsection{Technology}\label{sec:technology}

The design of model $j$ consists of its active parameters $N_j>0$ and its training tokens $D_j>0$. Training uses compute $C_j=6N_jD_j$, and firm $f$'s compute is limited by
\begin{equation}\label{eq:limit}
 C_f=\sum_{j\in\mathcal J_f}C_j\le\overline C_f ,
\end{equation}
where $\mathcal J_f$ is the set of firm $f$'s models. The limit applies to cumulative training compute for one generation of models. 
Specifically, the compute limit equals the throughput of the hardware the firm can operate, times its utilization, times the length of the training period. Export controls can lower the first two, raise the price of remaining hardware, or delay its delivery. 
We interpret changes in $\overline C_f$ as changes in the effective training resources available to the next generation of models; models already trained are sunk. Below its limit, a firm buys compute at price $\kappa_f>0$ per FLOP, which may differ across firms. Section \ref{sec:premium} also allows purchases beyond the limit at a premium. 
A firm may withdraw a model by assigning it zero compute; withdrawing its entire portfolio constitutes exit, with zero compute and an empty product set. The set of models a firm can offer is otherwise fixed. Capability depends on the reducible loss
\begin{equation}\label{eq:loss}
 \ell(N_j,D_j)=A_\ell\,(N_jr_j^{\theta})^{-a}+B_\ell\,(\tau_jD_j)^{-b},
\end{equation}
with $A_\ell,B_\ell,a,b>0$, the parametric form of \citet{hoffmann2022}. Two efficiency parameters enter. The architecture fixes the ratio $r_j\ge1$ of total to active parameters, with $r_j=1$ for dense models, and total parameters raise effective size through the exponent $\theta\in[0,1]$. Training efficiency $\tau_j\ge1$ multiplies the effective number of tokens; we impose it equal to one in the baseline and use it to study improvements in training technique. Capability is $h_j=-\log\ell_j$. Serving a standardized request with $b^{\rm in}$ input and $b^{\rm out}$ output tokens costs
\begin{equation}\label{eq:servingcost}
 c_j=2N_j\,(b^{\rm in}+b^{\rm out})\,\kappa_{\se},
\end{equation}
where $\kappa_{\se}$ is the price of a FLOP at inference. A larger model is more capable and more expensive to serve; sparsity raises capability without raising the computation per token.

\subsection{Demand}\label{sec:demand}

User $i$ allocates a budget $y_i>0$ to one model or to an outside option representing other uses of the budget. For any closed or open model $j$, priced at $p_j$ per standardized request, utilities are
\[
 u_{ij}=v_j+\eta\log(y_i/p_j)+e_{ij},\qquad
 u_{i0}=\eta\log y_i+e_{i0},\qquad \eta>0,
\]
where $v_{j}$ denotes the deterministic appeal of model $j$.
The outside option has deterministic appeal zero and unit price, both normalizations. The shocks $e_{ij}$, including $e_{i0}$, are independent and identically distributed type-I extreme value with unit scale, independently of budgets. For every model,
\begin{equation}\label{eq:utility}
 v_j=\beta_hh_j+z_j'\beta_z+\gamma_f+\xi_j .
\end{equation}
Here $z_j$ collects other characteristics, $\gamma_f$ is a developer effect, and $\xi_j$ is unobserved appeal. Developers price closed models. Hosts are third-party inference providers that run released weights on their own hardware and sell API requests. We assume identical service for a given open model, common serving cost $c_o$, and Bertrand competition without capacity constraints, so $p_o=c_o$. Thus an open model's utility is $u_{io}=v_o+\eta\log(y_i/c_o)+e_{io}$, with $v_o$ given by \eqref{eq:utility}.
Instances of the same open model served by different hosts are aggregated into a single choice. 

Subtracting the common term $\eta\log y_i$ leaves $v_j-\eta\log p_j+e_{ij}$ for models and $e_{i0}$ for the outside option. The logit choice probabilities therefore have outside weight one and open-model weights $e^{v_o}c_o^{-\eta}$. Because budgets are independent of shocks, these probabilities also equal shares of potential spending:
\begin{equation}\label{eq:shares}
 s_j=\frac{e^{v_j}p_j^{-\eta}}{1+\sum_{k\ \mathrm{closed}}e^{v_k}p_k^{-\eta}+\sum_{o\ \mathrm{open}}e^{v_o}c_o^{-\eta}} .
\end{equation}
This is the constant-expenditure logit of \citet{bjornerstedt2016does}. The outside share $s_0$ is the reciprocal of the denominator in \eqref{eq:shares}. Because each user spends the whole budget, quantity demanded is $Es_j/p_j$, where $E$ is total potential spending, and its own-price elasticity in absolute value is $1+\eta(1-s_j)$. Here $\eta$ measures substitution across models, and the unit term reflects the budget. Proportional price effects accommodate price differences of two orders of magnitude. Expected utility, up to an additive constant, is $\eta\log y_i+\log(1/s_0)$. Thus $\Delta[\log(1/s_0)/\eta]$ measures a welfare change in log budget units. In the policy exercises, we report consumer-surplus changes as $CS_{\rm pts}=100\Delta[\log(1/s_0)/\eta]$, in log points of potential spending. The first-order money metric is $(CS_{\rm pts}/100)E$, so one reported point corresponds to $0.01E$ dollars. Online Appendix \ref{app:toy} reports the unscaled level $\log(1/s_0)/\eta$ for the numerical example.

The developer's return from an open model comes through adoption, valued at $\varphi\ge0$ per dollar that users spend on it. Adoption value represents future sales, influence, and talent recruitment; we use hosted spending as the adoption measure in Section \ref{sec:id_shadow}. For closed models, multiplying the per-request margin $p_j-c_j$ by quantity $Es_j/p_j$ and dividing by $E$ gives the firm's API operating profit per dollar of potential spending,
\begin{equation}\label{eq:profit}
 V_f=\sum_{j\in\mathcal J_f\ \mathrm{closed}}\Bigl(1-\frac{c_j}{p_j}\Bigr)s_j.
\end{equation}

\subsection{Payoffs and Equilibrium}\label{sec:payoffs}

Throughout the model and policy analysis, we treat a developer's closed and open portfolios as separate programs, each with its own payoff, training resources, and compute limit. Each program optimizes its own payoff, taking the other program's designs as given. This separation is particularly relevant for Alibaba, whose two programs are both large. In the first stage, a closed firm chooses its designs to maximize $U_f=E\,V_f-\kappa_fC_f$, and an open firm maximizes $U_f=\varphi E\,S_f^O-\kappa_fC_f$, where $S_f^O=\sum_{o\in\mathcal J_f}s_o$ is the share of its open models, both subject to \eqref{eq:limit}. Exit earns zero. The payoff compares the return from one generation of models with its training cost; Online Appendix \ref{app:proofs} extends it to several sales periods. Because only the ratio of the training price to market size matters for the first stage, we write $k_f=\kappa_f/E$. We study subgame-perfect Nash equilibria (SPNE) in pure strategies.

\section{Equilibrium Analysis}\label{sec:equilibrium}

Backward induction first gives a unique equilibrium of the pricing subgame for every design profile. We then reduce design choices to scalar compute and establish concavity of each firm's payoff in its own compute to prove pure-strategy SPNE existence.

\subsection{Prices}\label{sec:prices}

Fix all designs. Let $S_f=\sum_{j\in\mathcal J_f}s_j$ be closed firm $f$'s spending share. At any prices, \eqref{eq:shares} gives $S_f/s_0=\sum_{j\in\mathcal J_f}e^{v_j}p_j^{-\eta}$. If $f$ priced every model at serving cost, this ratio would equal $W_f=\sum_{j\in\mathcal J_f}e^{v_j}c_j^{-\eta}$, its attractiveness at cost. Open models already sell at cost, so $B=1+\sum_{o\ \mathrm{open}}e^{v_o}c_o^{-\eta}$ is the combined weight of the outside option and the open fringe. Define
\begin{equation}\label{eq:H}
 m_\eta(S)=\frac{\eta(1-S)}{1+\eta(1-S)},\qquad H_\eta(S)=S\,m_\eta(S)^{-\eta},\qquad S\in(0,1).
\end{equation}

\begin{proposition}[Price equilibrium]\label{prop:price}
For $\eta>0$, the pricing game has a unique Nash equilibrium. The outside share $s_0^*$ is the unique root of $s_0B+\sum_fH_\eta^{-1}(W_fs_0)=1$, and closed firm $f$'s share is $S_f^*=H_\eta^{-1}(W_fs_0^*)$. All of firm $f$'s models carry the Lerner index $\mu_f=\{1+\eta(1-S_f^*)\}^{-1}$, so that $p_j^*=c_j/m_\eta(S_f^*)$, and operating profit is $V_f=S_f^*/\{1+\eta(1-S_f^*)\}$.
\end{proposition}

The pricing first-order conditions give $(1+\eta)(1-c_j/p_j^*)=1+\eta V_f$ for every active $j\in\mathcal J_f$. The cost-to-price ratio $c_j/p_j^*=m_\eta(S_f^*)$ is therefore common within the firm. Substituting it into \eqref{eq:shares} and the common Lerner index into \eqref{eq:profit} gives
\[
 \frac{S_f^*}{s_0^*}=\sum_{j\in\mathcal J_f}e^{v_j}(p_j^*)^{-\eta}
 =m_\eta(S_f^*)^\eta W_f,\qquad V_f=\mu_fS_f^*.
\] Closed firms' shares, Lerner indexes, and operating profits depend on designs only through the closed-firm indexes $(W_g)_g$ and the fringe value $B$, an aggregative structure in the sense of \citet{nocke2018multiproduct}. Two portfolios with the same $W_f$ thus earn the same operating profit against the same rival designs, even if individual model prices and shares differ.

\begin{lemma}[Marginal value of attractiveness]\label{lem:psi}
Vary one attractiveness index $W_g$ or $w_o=e^{v_o}c_o^{-\eta}$, holding the others fixed and allowing all closed firms' prices to re-equilibrate. Let $a_\eta(s)=[1/s+\eta/\{(1-s)(1+\eta(1-s))\}]^{-1}$ and $T=s_0^*B+\sum_ga_\eta(S_g^*)$, where the sum runs over all closed firms, including $f$. Then
\begin{equation}\label{eq:Psi}
 \Psi_f\equiv\frac{\partial V_f}{\partial\log W_f}=\frac{(1+\eta)\,a_\eta(S_f^*)}{\{1+\eta(1-S_f^*)\}^2}\Bigl(1-\frac{a_\eta(S_f^*)}{T}\Bigr).
\end{equation}
An improvement by any rival, closed or open, lowers firm $f$'s profit. The share of a single open model $o$ responds to $w_o$ with elasticity $1-s_o^*/T$, and the share $S_f^O$ of all of firm $f$'s open models responds to a proportional improvement of all of them with elasticity $1-S_f^O/T$.
\end{lemma}

Thus a small proportional increase $dW_f/W_f$ raises equilibrium operating profit by $\Psi_f\,dW_f/W_f$ to first order, with $\Psi_f>0$ even after rivals reprice. Given $\eta$ and the inside share, it is computable from equilibrium shares. Holding rivals' prices fixed instead gives the weakly larger return $\mu_fS_f^*(1-S_f^*)$; the difference isolates their repricing response. For an open portfolio, the relevant elasticity is the portfolio's, because improving one open model also draws users from the firm's other open models.

\subsection{Design and Usable Compute}\label{sec:design}

Fix rivals' designs, allowing prices to re-equilibrate. At given compute, training cost is fixed and a closed firm or an open firm with $\varphi>0$ prefers greater own attractiveness by Lemma \ref{lem:psi}. Define $G_f(C)$ as the largest attractiveness attainable with compute $C>0$, given architecture and efficiency, with $G_f(0)=0$ for exit. For an open firm, attractiveness is $\sum_{o\in\mathcal J_f}e^{v_o}c_o^{-\eta}$. The firm can therefore find the best design at each $C$ and then choose $C$ along this frontier.

\begin{lemma}[Usable compute]\label{lem:frontier}\label{lem:sep}\label{lem:sparse}
Let $v_j=\beta_hh_j$ plus a term independent of $(N_j,D_j)$, and let $\eta<\beta_ha$, so that $\varepsilon=b(\beta_ha-\eta)/(a+b)>0$.
\begin{enumerate}
\item[(i)] For every $C>0$, the attractiveness-maximizing design of a model conditional on compute $C$ is unique and interior. The parameter term accounts for the constant fraction $(\eta/\beta_h+b)/(a+b)$ of the loss, active parameters grow as $N\propto C^{\chi}$ and tokens as $D\propto C^{1-\chi}$, with $\chi=b/(a+b)$, and capability grows as $h=\gamma\log C$ plus a constant, with $\gamma=ab/(a+b)$.
\item[(ii)] Each model's optimized attractiveness is $K_jC_j^{\varepsilon}$, and $G_f(C)=K_fC^{\varepsilon}$, where these coefficients are independent of compute, rivals' designs, the training price, and the limit. If $\varepsilon<1$, a firm with several models trains all of them and divides compute in proportion to their shares within the firm; if $\varepsilon\ge1$, it trains only models with the largest $K_j$, and only one of them if $\varepsilon>1$.
\item[(iii)] Sparsity and training efficiency act as usable compute: if a firm's models share the ratio $r$ and the efficiency $\tau$, $G_f(C;r,\tau)=r^{\theta\eta}\,G_f(r^{\theta}\tau C;1,1)$, and the same relation holds model by model when they differ.
\item[(iv)] Given rivals' designs, a firm's design portfolio is a best response if and only if it attains $G_f(C_f)$ and $C_f$ maximizes its payoff, evaluated at $G_f(C_f)$, over $0\le C_f\le\overline C_f$.
\end{enumerate}
\end{lemma}

Conditional on total compute and fixed demand and technology coefficients, the optimal mix is independent of rivals. At fixed $C_j=6N_jD_j$, an increase in $\log N_j$ requires an equal decrease in $\log D_j$ and raises $\log c_j$ one for one. In the differential of equilibrium operating profit $V_f$, the resulting change in $v_j-\eta\log c_j$ is multiplied by $\Psi_f e^{v_j}c_j^{-\eta}/W_f>0$. This factor drops out of the optimal mix condition. At the optimal design, the marginal capability of parameters exceeds that of tokens by $\eta/\beta_h$,
\begin{equation}\label{eq:designmix}
 \frac{\partial h_j}{\partial\log N_j}-\frac{\partial h_j}{\partial\log D_j}=\frac{\eta}{\beta_h},
\end{equation}
so profit-maximizing models are smaller and trained on more data than the compute-optimal models of \citet{hoffmann2022}; we call \eqref{eq:designmix} the design-mix condition. Part (iii) separates the usable-compute factor $r^\theta$ from the additional serving-cost contribution to attractiveness, $r^{\theta\eta}$. The architecture exercise counts the former and offsets the latter.

Along the frontier, $d\log G_f(C_f)/d\log C_f=\varepsilon$. Thus $dV_f/d\log C_f=\varepsilon\Psi_f$ for a closed firm, with rivals' designs fixed and prices at equilibrium. For any active firm the compute first-order condition is
\begin{equation}\label{eq:firmfoc}
 (k_f+\lambda_f)\,C_f=\varepsilon\,\mathrm{MB}_f,\qquad \mathrm{MB}_f=\begin{cases}\Psi_f&\text{closed firm},\\ \varphi\,S_f^O(1-S_f^O/T)&\text{open firm},\end{cases}
\end{equation}
where $\lambda_f\ge0$ is the multiplier on its limit, normalized by $E$, and $\lambda_f=0$ when the limit is slack. For an open firm, the marginal benefit is that of the whole portfolio, by Lemma \ref{lem:psi}. The condition is necessary; under the conditions of Proposition \ref{prop:exist}, the payoff is strictly concave in compute, so the condition also identifies the firm's best response.

\subsection{Existence}\label{sec:existence}

Lemma \ref{lem:frontier}(iv) replaces each multidimensional design choice by scalar compute. With rivals' designs fixed, a closed firm's reduced payoff is $EV_f\{G_f(C_f)\}-\kappa_fC_f$. If $G_f$ is strictly increasing and concave and $V_f$ is increasing and strictly concave in attractiveness, the reduced payoff is strictly concave in $C_f$. Its unique maximizer gives the firm's globally optimal scale against those rivals. The next lemma establishes the required profit curvature, allowing all prices to adjust.

\begin{lemma}[Concavity]\label{lem:concave}
At the pricing equilibrium, with rivals' designs fixed, a closed firm's operating profit $V_f$ is strictly concave in its attractiveness $W_f$, and an open firm's share is strictly concave in its attractiveness.
\end{lemma}

The lemma rests on a closed form for the curvature of $V_f$, derived in Online Appendix \ref{app:proofs}, which keeps $\partial\log\Psi_f/\partial\log W_f$ below one at every share and every $\eta$.

\begin{proposition}[Existence]\label{prop:exist}
Suppose that $\eta<\beta_ha$ and $\varepsilon\le1$. Then the game has a subgame-perfect equilibrium in pure strategies. Each firm's optimal compute and attractiveness given any designs of its rivals are unique, and so are its designs if $\varepsilon<1$.
\end{proposition}

Both conditions restrict primitives. The first condition, $\eta<\beta_ha$, ensures an interior design at any positive compute level. The second, $\varepsilon\le1$, requires that optimized attractiveness rises at most proportionally with compute. 
Both conditions hold at the values we use, $\eta=0.431<\beta_ha=1.88$ and $\varepsilon=0.654$, and under each of the three sets of loss coefficients that we consider. 

Uniqueness of compute and attractiveness carries over to designs when $\varepsilon<1$. Training costs depend only on aggregate compute, so any best response maximizes total attractiveness at its chosen compute (Lemma \ref{lem:sep}(iv)). An active firm then trains all of its models and divides compute across them in a unique way (Lemma \ref{lem:sep}(ii)), and each model's design is unique given its compute (Lemma \ref{lem:sep}(i)). At $\varepsilon=1$, models tied for the largest $K_j$ can split the firm's compute in any proportions and attain the same frontier value.

Uniqueness here concerns a firm's best response to fixed rival designs. The proposition guarantees at least one profile of mutual best responses and leaves the uniqueness of that profile open. Online Appendix \ref{app:toy} solves and verifies a three-firm numerical example. The concavity condition also rules out the discontinuous scale-or-exit responses illustrated there under increasing returns.

\subsection{Access versus Price}\label{sec:access}

\begin{proposition}[Access versus price]\label{prop:access}\label{prop:equiv}\label{prop:offset}
Suppose that the conditions of Proposition \ref{prop:exist} hold with $\varepsilon<1$, and consider an active firm with $\overline C_f>0$. Larger demand means a larger $E$ at given appeal and outside option, and $\kappa_f$ is in dollars per FLOP and $F_f$ in dollars. Parts (i) and (iv) hold rivals' designs fixed, and part (iii) concerns equilibria.
\begin{enumerate}
\item[(i)] If firm $f$'s limit binds and its architecture and efficiency are fixed, its designs, capability, and attractiveness depend only on $\overline C_f$, whether or not rivals' designs adjust. With rivals' designs fixed and the limit binding, prices and shares remain fixed while a lower training price or larger demand changes the firm's profit and the multiplier $\lambda_f=\varepsilon\,\mathrm{MB}_f/\overline C_f-k_f$. If the limit does not bind, compute depends on $\kappa_f$ and $E$ only through $k_f$, and it rises with demand and falls with the training price.
\item[(ii)] An efficiency gain that multiplies $\tau_f$ by $\tau$ is equivalent to multiplying $\overline C_f$ by $\tau$ and dividing $\kappa_f$ by $\tau$. Under this equivalent representation, active parameters, capability, attractiveness, serving costs, prices, shares, and payoffs are unchanged. Physical training tokens and compute in the efficiency-gain case are $1/\tau$ of those in the expanded-limit, lower-price case.
\item[(iii)] Let $\tilde C_f$ be firm $f$'s compute in an equilibrium without its limit, and impose a limit $\overline C_f<\tilde C_f$.
The outcome of this equilibrium (attractiveness, prices, shares, and rivals' designs) remains an equilibrium outcome under the limit if and only if the efficiency gain is $\tau_f^*=\tilde{C}_f/\overline{C}_f$: a smaller gain leaves attainable attractiveness below its former level, and a larger gain leads the firm to choose more effective compute than in the original equilibrium. At $\tau_f^*$, all prices, shares, rivals' designs, and consumer surplus equal their values without the limit.
\item[(iv)] Suppose instead that firm $f$ can raise its efficiency $\tau_f$ at an increasing and convex cost $F_f(\tau_f)$, and its limit binds in the situations compared.
A lower training price leaves its efficiency and capability unchanged. Larger demand, or a lower marginal cost of efficiency, weakly raises both.
\end{enumerate}
\end{proposition}

Part (i) states the distinction between access and price. A subsidy to the price of training compute raises $E\lambda_f$, the multiplier in dollars per FLOP, by the amount of the subsidy and leaves unchanged what a constrained developer would pay for one more FLOP, $\kappa_f+E\lambda_f=\varepsilon E\,\mathrm{MB}_f/\overline C_f$; market growth raises that amount. At fixed architecture and efficiency, usable compute determines capability under a binding limit. Part (ii) shows that an efficiency gain combines an expansion of usable compute with a reduction in the effective compute price. Part (iv) extends the comparison to endogenous efficiency. With a binding compute limit, demand growth can raise capability through the efficiency margin, and a training-price subsidy raises profit at the same efficiency and capability. The direction of the equilibrium shadow-value response depends on rivals' adjustments through $\mathrm{MB}_f$; Online Appendix \ref{app:toy} illustrates a case in which $\lambda_f$ rises as the market grows. Part (iii) expresses the size of a limit as the efficiency lead the constrained developer would need, which depends on demand and competition through $\tilde C_f$. All four parts take the limit as a quantity that cannot be exceeded. Section \ref{sec:premium} relaxes this assumption.

\subsection{Support When Compute Is Sold at a Premium}\label{sec:premium}

A limit rarely closes every channel. Controlled hardware can be resold or rented in small lots, and permitted chips can replace it at a higher cost per unit of usable throughput. Suppose that firm $f$ pays $\kappa_f$ per FLOP up to $\overline C_f$ and $\kappa_f^{+}\ge\kappa_f$ beyond it, with both prices measured at the utilization achieved in training. The quantity limit in \eqref{eq:limit} is the case $\kappa_f^{+}=\infty$. Let $\Gamma_f=\varepsilon E\,\mathrm{MB}_f/C_f$ be the value to the firm of one more FLOP in equilibrium, which by \eqref{eq:firmfoc} equals $\kappa_f+E\lambda_f$ at a binding limit. A firm uses exactly its limit when $\kappa_f\le\Gamma_f\le\kappa_f^{+}$. We write $\delta_f=\kappa_f^{+}/\Gamma_f\ge1$ for the price of additional compute relative to its value to the firm. At $\delta_f=1$ the firm is at the margin of buying at the premium, and at $\delta_f=\infty$ it cannot exceed its limit at any price.

\begin{proposition}[Support at a premium]\label{prop:premium}
Suppose that the conditions of Proposition \ref{prop:exist} hold with $\varepsilon<1$ and that an active firm $f$ uses exactly $\overline C_f$ in equilibrium. Parts (ii) to (iv) hold rivals' designs fixed when firm $f$'s own designs change.
\begin{enumerate}
\item[(i)] The equilibrium designs, prices, shares, and compute are the same for every $\delta_f\in[1,\infty]$, and the same as if the firm had no limit and paid $\Gamma_f$ for every FLOP. Under a ceiling on its total compute below $\overline C_f$, every equilibrium in which the ceiling binds at the price $\Gamma_f$ is also an equilibrium for every $\delta_f$.
\item[(ii)] A subsidy at rate $\sigma\in(0,1)$ on the firm's compute leaves the equilibrium unchanged if $\sigma\le\sigma_f^*=1-1/\delta_f$. If $\sigma>\sigma_f^*$, the firm expands and chooses the same compute and designs as a firm that has no limit, pays $\Gamma_f$ for every FLOP, and receives a subsidy at rate $(\sigma-\sigma_f^*)/(1-\sigma_f^*)$. The subsidy paid on compute up to $\overline C_f$ is a transfer that does not affect these choices.
\item[(iii)] An efficiency gain that multiplies $\tau_f$ by $\tau>1$ raises the firm's attractiveness for every $\delta_f$. The increase is at least as large as under a subsidy at rate $1-1/\tau$, which lowers the cost of compute in the same proportion. It is strictly larger if $\kappa_f^{+}>\kappa_f$ and the subsidy alone would leave the firm's compute below $\tau\overline C_f$.
\item[(iv)] An increase in demand that multiplies $E$ by $n>1$ leaves the firm's compute unchanged if and only if $n\le\delta_f$.
\end{enumerate}
\end{proposition}

Part (ii) places two familiar cases at the ends of one range. A developer that already buys at the margin has a threshold of zero, and a subsidy works in full. A developer that cannot buy more at any price has a threshold of one, and no subsidy changes its models, as in Proposition \ref{prop:access}(i). In between, the subsidy must first close the gap between what additional compute costs and what it is worth to the developer. If the next FLOP costs twice its value, a subsidy of up to 50\% changes nothing, and a subsidy of 60\% acts like one of 20\% in a market without limits. When a subsidy covers several developers, the same rescaling applies to each of them in equilibrium (Online Appendix \ref{app:proofs}).

Part (i) concerns what market data can show. Given demand and technology, compute, designs, prices, and shares pin down $\Gamma_f$ and place no restriction on $\delta_f$. A regulator that observes the API market can predict the effect of a lower ceiling on total compute and cannot predict the effect of a subsidy. Part (iv) indicates what would separate the cases. A developer far from the margin holds its compute fixed as its market grows, while a developer close to the margin expands. Records of compute purchases around changes in demand, or in the price of compute, are thus informative about $\delta_f$ in a way that shares and prices are not.

Part (iii) explains why efficiency differs from financial support. By Proposition \ref{prop:access}(ii), an efficiency gain multiplies the limit by $\tau$ and divides the price of compute by $\tau$. The second effect is that of a subsidy, and the first relaxes the constraint that a subsidy has to overcome. The comparison holds the proportional reduction in cost fixed and leaves aside what it costs to obtain either one.

\section{Quantitative Analysis Based on Calibration and Estimation}\label{sec:identification}

The preceding analysis derives qualitative results from the theoretical model. We now turn to quantitative analysis using parameters obtained through calibration or estimation.

Table \ref{tab:identification} distinguishes estimated technology-bridge parameters from the demand and cost inputs calibrated for the policy exercises. The technology bridges are estimated under the conditional-mean restrictions set out below.

Outside appeal zero, unit outside price, unit extreme-value scale, and reference firm/week effects are normalizations. Architecture ratios $r_j$, product sets and request baskets are observed inputs; the FLOP factors 6 and 2 and one-year payoff horizon are fixed. $\gamma,\chi,\varepsilon,K_f$, markups, $\lambda_f$ and $\Theta_f$ are derived. The efficiency-cost function $F_f$ and discount factor $\varrho$ parameterize the analytical extensions.

\begin{table}[!htbp]
\begin{singlespace}
\footnotesize
\setlength{\tabcolsep}{4pt}
\renewcommand{\arraystretch}{1.06}
\noindent\caption[Parameter implementation]{{\bf Parameter implementation.} Baseline inputs; Sections \ref{sec:id_demand} and \ref{sec:id_tech} explain the restrictions and calibrations.}\label{tab:identification}
\begin{tabularx}{\textwidth}{P{.21\textwidth}P{.24\textwidth}Y}
\toprule
Parameter / input & Quantitative implementation & Implementation details\\\midrule
Price sensitivity $\eta$ & calibration & 0.431 from the closed-token IV fit; vary 0.34 to 0.69 (Table \ref{tab:demand}) and 0.10 to 1.19 (Table \ref{tab:subsidygrid}).\\
Utility $\beta_h$, $\beta_z,\gamma_f$ & calibration & Demand-regression inputs; $\beta_x=1.70$, $\beta_h=\beta_x\zeta_1\psi_1=5.53$.\\
Baseline appeal $\xi_{jt}$ & calibration & Product constants reproduce spending shares through \eqref{eq:demandest}.\\
Inside share $\iota$; spending $E$ & calibration & $\iota=0.5$; $E=\$2.02$ billion/year, observed list-price spending divided by $\iota$.\\
Loss $A_\ell,B_\ell,a,b$ & calibration & $(406.4,410.7,0.340,0.280)$ from \citet{hoffmann2022}; alternatives in Table \ref{tab:bridgefinal}.\\
Sparsity $\theta$; bridge $\psi_0,\psi_1$ & bridge estimation & \eqref{eq:techbridge}; fixed loss coefficients and $\tau_j=1$, mean restriction, dense/sparse variation.\\
Market link $\zeta_1$ & bridge estimation & \eqref{eq:marketbridge}; mean restriction and nondegenerate base accuracy in matched pairs.\\
Training efficiency $\tau_j$ & calibration & One in the baseline; varied in efficiency scenarios.\\
Serving price $\kappa_{\se}$ & calibration & $4.17\times10^{-18}$ \$/FLOP; median implied by lowest host prices and \eqref{eq:servingcost}.\\
Training price $\kappa_f$; $k_f=\kappa_f/E$ & calibration & Program costs match \eqref{eq:firmfoc} at observed compute, with the price up to the limit set by $\Theta_f$ (Section \ref{sec:cf_approach}).\\
Adoption value $\varphi_f$ & calibration & Common value one; open-program costs measured in these payoff units.\\
Compute limit $\overline C_f$ & calibration & Observed compute for programs classified as constrained; slack otherwise (Section \ref{sec:cf_approach}).\\
Premium on additional compute $\delta_f$ & scenario & Varied from one to infinity (Section \ref{sec:cf_policy}).\\
\bottomrule
\end{tabularx}

\end{singlespace}
\end{table}

\subsection{Demand}\label{sec:id_demand}

Let $s_{jt}$ be product $j$'s share of potential spending in week $t$, equal to the inside share $\iota$ times its share of observed spending. By \eqref{eq:shares},
\begin{equation}\label{eq:demandest}
 \log\frac{s_{jt}}{s_{0t}}=\beta_xx_{jt}+z_{jt}'\beta_z+\gamma_f+\alpha_t-\eta\log p_{jt}+\xi_{jt},
\end{equation}
where $x_{jt}$ is measured capability, $z_{jt}$ includes reasoning status, log context length, log age, log speed, log latency, and visual-input support, and $\alpha_t$ is a week effect. Under common request composition and tokens per request, the token and request equations have price coefficient $-(1+\eta)$; varying composition makes this an approximation.

\paragraph{Utility calibration.} We instrument price with the mean log price of the firm's other products in the week, following the price-comparison logic of \citet{hausman1996valuation} and \citet{nevo2001measuring}. Sibling prices incorporate shared demand and markup responses (Proposition \ref{prop:price}), and capability choices can respond to unobserved appeal through design. The IV fit disciplines the demand system used for the counterfactuals, which we calibrate using $\eta=0.431$ and $\beta_x=1.70$, with the fitted control slopes and developer effects. Under equal serving costs at equal capability, the price gap between closed and open models supplies a complementary calibration comparison. Given these inputs, product constants reproduce baseline spending shares through \eqref{eq:demandest}; separating developer effects from unobserved appeal additionally requires centering the shocks.

\paragraph{Market-size calibration.} Observed gateway expenditure equals $E\iota$. We set $\iota=0.5$ to map this expenditure into annual potential spending of $E=\$2.02$ billion at list prices, and vary $\iota$ in Section \ref{sec:robust}. Week effects absorb common movements in the inside share, which enters the quantitative analysis as a calibration input.

\subsection{Technology and Costs}\label{sec:id_tech}

\paragraph{Technology calibration.} We fix $(A_\ell,B_\ell,a,b)$ at the published loss coefficients in Table \ref{tab:bridgefinal} and impose $\tau_j=1$ in the baseline. The published coefficients anchor the loss scale relative to the capability-bridge intercept, and $\tau_j=1$ anchors efficiency relative to $B_\ell$; the three published coefficient sets and efficiency scenarios provide sensitivity checks.

\paragraph{Technology bridge estimation.} For disclosed training run $d$, let $Q_d\in(0,1)$ be base-model MMLU accuracy and let $h_d(\theta)$ follow \eqref{eq:loss} at the fixed coefficients and efficiency. We estimate $(\psi_0,\psi_1,\theta)$ by least squares under
\begin{equation}\label{eq:techbridge}
 \mathbb E[\operatorname{logit}Q_d\mid N_d,D_d,r_d]
 =\psi_0+\psi_1h_d(\theta),\qquad \psi_1>0.
\end{equation}
Variation in dense-run losses identifies the intercept and slope; sparse runs with $r_d>1$ identify $\theta$ because $h_d(\theta)$ is strictly increasing in $\theta$. For a matched base-run/product pair $(d,j)$, the auxiliary regression is
\begin{equation}\label{eq:marketbridge}
 \mathbb E[x_j\mid Q_d,N_d,D_d,r_d]
 =\zeta_0+\zeta_1\operatorname{logit}Q_d.
\end{equation}
Nonzero variation in base accuracy identifies $(\zeta_0,\zeta_1)$ under this restriction. The intercept is absorbed into appeal constants. Composing the fitted bridges gives the calibrated utility slope $\beta_h=\beta_x\zeta_1\psi_1=5.53$; Lemma \ref{lem:frontier} then gives $\varepsilon=0.654$. The design-mix condition \eqref{eq:designmix}, including its necessary sign restriction, supplies a separate check on the technology mapping.

\paragraph{Cost and access calibration.} We treat the lowest third-party host prices as serving costs and set $\kappa_{\se}$ to the median value implied by \eqref{eq:servingcost}, assuming the host-cost mapping applies during the usage period. Given calibrated demand, Proposition \ref{prop:price} maps closed prices and shares to serving costs. Given demand, technology, and optimal expected returns in the measured market, \eqref{eq:firmfoc} maps a slack-cap closed program to $k_f$ and an open program to the composite $(k_f+\lambda_f)/\varphi_f$. Online Appendix \ref{app:ktr} reports the corresponding closed-run benchmark. We set the common adoption value to $\varphi_f=1$ and calibrate program-specific costs at observed compute. Section \ref{sec:cf_approach} sets constrained programs' limits to observed compute, and policy scenarios vary the price of compute beyond them. Conversion of $k_f$ to dollars uses $E$ and requires the measured market to cover the relevant returns.

\subsection{The Shadow Value of Compute}\label{sec:id_shadow}

We construct a relative marginal-compute-cost measure, $\Theta_f=(k_f+\lambda_f)/k_u$, where $u$ is an unconstrained reference firm. It combines the compute-price ratio $k_f/k_u$ and the normalized shadow cost of restricted access $\lambda_f/k_u$. A firm with $\Theta_f=3$ would pay three times the reference price for one more FLOP. $\Theta_f$ exceeds one only if the firm faces a binding limit, a higher price of compute, or both, and a value below one means only that its price of compute is below the reference price. Let $A_f=S_f^O(1-S_f^O/T)/C_f^O$ be firm $f$'s adoption per unit of compute adjusted for market-share feedback; its marginal adoption is $dS_f^O/dC_f^O=\varepsilon_f A_f$.

\begin{proposition}[Shadow value from open models]\label{prop:shadow}
Let $f$ and $u$ be open firms in the same market that use compute, with adoption values $\varphi_f,\varphi_u$ and frontiers $K_fC^{\varepsilon_f}$ and $K_uC^{\varepsilon_u}$, and let $u$ have a slack compute limit. Then
\begin{equation}\label{eq:shadowratio}
 \frac{A_f}{A_u}=\Theta_f\,\frac{\varphi_u\varepsilon_u}{\varphi_f\varepsilon_f}.
\end{equation}
If adoption values and elasticities are common, the ratio of these adjusted adoption-to-compute measures equals $\Theta_f$.
\end{proposition}

Proposition~\ref{prop:shadow} focuses on open models because their developers earn adoption value on spending and competitive hosts charge serving cost, which can change with design. An open firm's compute condition is $k_f+\lambda_f=\varphi_f\varepsilon_f A_f$. The factor $1-S_f^O/T$ in $A_f$ uses the demand parameter $\eta$ and firms' equilibrium shares of potential spending to account for market-share feedback, including repricing by closed firms. A closed firm's markup adjusts along with its share when its training compute changes, so applying \eqref{eq:shadowratio} to closed models would generally fail to identify $\Theta_f$. For an active closed program, \eqref{eq:firmfoc} gives $k_f+\lambda_f=\varepsilon\Psi_f/C_f$, which requires $\varepsilon$ and the profit response $\Psi_f$ in \eqref{eq:Psi}.

Applying \eqref{eq:shadowratio} requires neither the frontier levels $K_f,K_u$ nor the absolute level of training prices. It requires that compute is measured as $6ND$ and chosen optimally for the adoption a developer expected, that adoption values and elasticities are comparable across developers, and that the sales channel covers a similar part of each developer's marginal benefit (Remark \ref{rem:channels}). Because $\Theta_f$ combines the price of compute with the shadow cost of restricted access, it measures the value of additional compute and, by Proposition \ref{prop:premium}(i), carries no information about what additional compute costs. We therefore use it to classify developers as constrained or unconstrained. Prices of compute link it to $\delta_f$.

\begin{remark}[Prices of compute]\label{rem:pricebound}
If, beyond its limit, firm $f$ can buy any quantity of compute at a constant price $\kappa_f^{+}$ per FLOP, measured as in $C_f$ at the utilization achieved in training, and can combine it with its other compute in the same runs, then its marginal cost of compute is at most $\kappa_f^{+}$, so $\Theta_f\le\kappa_f^{+}/\kappa_u$ and $\delta_f=(\kappa_f^{+}/\kappa_u)/\Theta_f$ when it uses exactly its limit. For training runs requiring thousands of accelerators in one cluster, small-lot offers and hardware that must serve an entire run separately provide price benchmarks for those procurement configurations.
\end{remark}

\section{Estimates}\label{sec:estimates}

\subsection{Demand}\label{sec:est_demand}

Table \ref{tab:demand} reports the demand regressions. For closed products, the instrumented coefficient on log price in the token equation is $-$1.43 (standard error 0.46, first-stage Wald $\chi^2(1)$ statistic 11.5), which implies $\eta=0.431$ (0.46); the ordinary least squares estimate, $-$0.93, is smaller in magnitude, as expected when prices respond to unobserved appeal. At equal capability and in the same week, closed models are priced 1.14 log points above open ones (0.24), which corresponds to $\eta=0.49$ at the average closed firm's share of 0.05 if serving costs are equal at equal capability. The policy calibration uses $\eta=0.431$ from the closed-token IV transformation (Table \ref{tab:demand}) and sensitivity values of 0.34 and 0.69. The price-gap estimate provides a complementary calibration comparison from the same data.

\begin{table}[!htbp]
\small
\noindent\caption[Demand estimates]{{\bf Demand estimates.} Equation \eqref{eq:demandest} in tokens, requests, or spending. All columns include capability, reasoning, log context length, log age, log speed, log latency, visual-input support, and week and firm effects. The instrument is the mean log price of the firm's other products in the week. Under approximately common request composition and tokens per request, the price coefficient is approximately $-(1+\eta)$ in the token and request equations and $-\eta$ in the spending equation. Standard errors are clustered by model; OLS uses the same controls. Counts reflect estimator-specific data availability. The open-model column provides a diagnostic of cost-related price variation. The lower panel reports the demand and supply reference values and the closed-token IV policy calibration (Section \ref{sec:id_demand}).}\label{tab:demand}
\centering
\adjustbox{max width=\textwidth}{\begin{tabular}{lccccc}\toprule
& \multicolumn{3}{c}{Closed, IV} & Closed, OLS & Open, IV\\\cmidrule(lr){2-4}
& Tokens & Requests & Spending & Tokens & Tokens\\\midrule
Log price & $-$1.43 (0.46) & $-$1.58 (0.45) & $-$0.36 (0.45) & $-$0.93 (0.16) & $-$0.42 (0.39)\\
Capability & 1.70 (0.59) & 1.51 (0.55) & 1.56 (0.57) & 1.11 (0.28) & 1.47 (0.43)\\
First-stage Wald $\chi^2(1)$ & 11.5 & 11.5 & 11.5 &  & 36.6\\
Observations & 2,056 & 2,056 & 2,056 & 2,110 & 2,334\\
Models & 96 & 96 & 96 & 102 & 126\\\midrule
$\eta$ from demand & \multicolumn{5}{l}{0.431 (0.46)}\\
$\eta$ from open-minus-closed price gap & \multicolumn{5}{l}{0.49 (0.18); gap $-$1.14 (0.24), Lerner 0.68 (0.08)}\\
$\eta$, policy calibration & \multicolumn{5}{l}{0.431}\\
\bottomrule\end{tabular}}
\end{table}

The calibration implies an own-price elasticity of quantity of about 1.43 for a closed product with a small share, mostly the budget effect, close to the elasticities slightly above one reported on the same gateway \citep{demirer2025emerging}. The calibrated capability coefficient, $\beta_x=1.70$ (regression standard error 0.59), implies that one standard deviation of capability multiplies a product's share relative to the outside share by 5.5.

\subsection{Technology and Design}\label{sec:est_tech}

Table \ref{tab:bridgefinal} in the Online Appendix reports the capability bridge under three published sets of loss coefficients. The parametric loss fit of \citet{hoffmann2022} fits capability best, with a root mean squared error of 4.31 MMLU points, against 6.01 and 7.26 for the two replication fits of \citet{besiroglu2024chinchilla}, without and with five outlying runs. The market-capability link estimates \eqref{eq:marketbridge} on 10 base-to-product pairs using a standardized index, distinct from the loss bridge fitted on disclosed runs. Sparsity matters for capability. The estimated exponent is $\theta=0.66$ (90\% interval [0.44, 0.90]), and ignoring total parameters raises the error for sparse runs from 4.66 to 11.16 points. In these disclosed runs, $\theta$ summarizes the conditional relationship between the total-to-active parameter ratio and capability. The slope of market capability on logit base-model accuracy is $\zeta_1=1.46$ (0.43), which gives $\beta_h=5.53$. Lemma \ref{lem:frontier} then yields $\gamma=0.154$, $\chi=0.45$, and $\varepsilon=0.654$, with a conditional standard error of about 0.15 (joint demand covariance, bridge fixed). The two replication fits give $\varepsilon$ of 0.508 and 0.423.

Developers have scaled mainly through parameters. Active parameters rise with compute at a slope of 0.81 (standard error 0.09), faster than the frontier's $\chi=0.45$. The policy analysis therefore uses expansion paths anchored at observed designs, which preserve each developer's departure from the frontier mix (Section \ref{sec:cf_approach} and Table \ref{tab:designfit}). A fixed-token path gives $\varepsilon=0.31$ at DeepSeek-V3's design (Section \ref{sec:robust}).

Market data are consistent with these magnitudes. Across the 77 products with compute records (1,596 product-weeks), the elasticity of the spending share with respect to compute is 0.72 (0.19) in the cross section and 0.47 (0.24) with developer effects (Table \ref{tab:computereg} and Figure \ref{fig:computecap}), values of a similar order to the three structural elasticities.

The gateway data point in the same direction for architecture. Among the 70 products whose architectures are documented, capability rises with sparsity across developers by about as much as it rises with compute, with coefficients of 0.28 on the log ratio of total to active parameters and 0.24 on log compute (Table \ref{tab:archcompute} in the Online Appendix). Few developers offer both dense and sparse models, so the estimate within developers is less precise. The policy analysis uses the exponent of 0.66 from disclosed training runs, which lies below every point estimate from the gateway data and makes architecture worth less.

\subsection{Serving and Training Costs}\label{sec:est_costs}

Third parties operate 93\% of the endpoints that serve Chinese open models, and for the 32 Chinese models with both kinds of endpoint, the first-party price is 1.03 times the median third-party price. We calibrate serving costs from third-party host prices under an at-cost hosting assumption. The lowest host price of 43 open models rises with active parameters with an elasticity of 0.57 (0.08), below the unit elasticity of \eqref{eq:servingcost}, and implies a median serving price of $4.17\times10^{-18}$ dollars per FLOP (Figure \ref{fig:hosting} in the Online Appendix). Proposition \ref{prop:price} gives Lerner indexes of 0.70 to 0.77 for closed firms in the last eight weeks of the sample.

Effective training prices differ across developers, which earn different parts of their revenue on the gateway (Online Appendix \ref{app:ktr}). The policy analysis therefore uses developer-specific prices $k_f$, calibrated so that observed compute satisfies \eqref{eq:firmfoc}. For programs at a limit the calibration fixes $k_f+\lambda_f$. Table \ref{tab:paramsfinal} collects the parameters used in the policy analysis.

\begin{table}[!htbp]
\small
\noindent\caption[Parameters used in the policy analysis]{{\bf Parameters used in the policy analysis.} Baseline estimates and calibrations from Sections \ref{sec:identification} and \ref{sec:estimates}, used in Section \ref{sec:cf}; Table \ref{tab:identification} distinguishes their implementation. Derived quantities follow from these inputs.}\label{tab:paramsfinal}
\centering
\adjustbox{max width=\textwidth}{\begin{tabular}{P{.36\textwidth}P{.25\textwidth}P{.32\textwidth}}\toprule
Object & Value & Source\\\midrule
Calibrated substitution, $\eta$ & 0.431 & Closed-token IV input, Table \ref{tab:demand}\\
Calibrated capability slope, $\beta_x$ & 1.70 & Demand-fit input, Table \ref{tab:demand}\\
Sparsity exponent, $\theta$ & 0.66 (0.44 to 0.90) & Table \ref{tab:bridgefinal}\\
Bridge, $(\psi_0,\psi_1)$ & ($-$2.43, 2.22) & Table \ref{tab:bridgefinal}\\
Market-link slope, $\zeta_1$ & 1.46 (0.43) & \eqref{eq:marketbridge}; ten pairs of base runs and products\\
Compute elasticity of attractiveness, $\varepsilon$ & 0.654; range 0.31 to 0.72 & Lemma \ref{lem:frontier}, Table \ref{tab:computereg}\\
Serving price, $\kappa_{\se}$ & $4.17\times10^{-18}$ \$/FLOP & Lowest host prices, Section \ref{sec:est_costs}\\
Relative cost of compute, $\Theta$, for classification & Kimi 4.94, DeepSeek 3.77, Zhipu 3.71, Alibaba 0.93; pooled 3.77 & Section \ref{sec:shadow}, Table \ref{tab:shadow}\\
Inside share, $\iota$ & 0.5 & Assumed; varied in Section \ref{sec:robust_checks}\\
Potential spending, $E$ & \$2.02 billion a year & Gateway scale at list prices, given $\iota$\\
\bottomrule\end{tabular}}
\end{table}

\subsection{Which Developers Are Constrained}\label{sec:shadow}

The policy analysis needs to know which developers are at a limit. We apply Proposition \ref{prop:shadow} to open-weight runs $m$ in week $t$ and estimate
\begin{equation}\label{eq:shadowreg}
 \log\frac{s_{mt}}{C_m}=\alpha_t+\log\Theta\cdot\mathrm{China}_m+\pi_{\rm age}\log\mathrm{age}_{mt}+u_{mt},
\end{equation}
where $s_{mt}$ is the summed share of run $m$'s products, $C_m$ is its training compute, age is measured in weeks since release, and U.S. open-weight runs are the reference. If a developer allocates compute optimally across the open runs of one generation, run-level ratios measure the portfolio ratio of Proposition \ref{prop:shadow} (Lemma \ref{lem:frontier}(ii)). The omitted factors $1-S_f^O/T$ change each Chinese developer's ratio by less than 2\% at $\iota=0.5$.

In the last eight weeks, relative to U.S. runs released from December 2024 and without the age control, the developer ratios are 4.94 for Moonshot's Kimi, 3.77 for DeepSeek, and 3.71 for Zhipu, against 0.93 for Alibaba. Alibaba operates one of China's largest clouds and plausibly pays less for compute than the reference. We classify it as unconstrained and the other Chinese developers as constrained, using the pooled ratio of 3.77 from 37 Chinese and 23 U.S. training records for developers without compute records for their current open runs. The ratio serves only to classify developers. Its size is imprecisely estimated (Table \ref{tab:shadow} and Figure \ref{fig:shadow} in the Online Appendix) and plays no role in the policy comparisons below, which are the same for every $\Theta_f$ above one. Section \ref{sec:robust} also reports them when only DeepSeek, Kimi, and Zhipu are classified as constrained. The ratio captures higher marginal costs of compute from all sources, including export controls, financing conditions, Chinese restrictions on Nvidia purchases, and limits on power and data centers.

Rental prices illustrate why the terms of access are hard to establish from outside. H100 and H800 servers rent in China at 0.55 to 0.97 times the U.S. contract price, but in lots of 8 to 128 machines, whereas a frontier run needs thousands of accelerators in one cluster. The H20, an accelerator designed to meet the 2023 export rule, costs 2.8 to 4.4 times the U.S. contract price per training FLOP (Table \ref{tab:computeprices} in the Online Appendix). Neither quote is the price of another large cluster, so we report policy outcomes for every value of $\delta_f$.

\section{Policy Analysis}\label{sec:cf}

\subsection{Approach}\label{sec:cf_approach}

We simulate the market over the last eight retained weekly rankings. Each developer has a closed program and an open portfolio where present. 
For open programs we impose common $\varphi=1$, calibrating training costs in these adoption-payoff units. At an inside share of $\iota=0.5$, potential spending is \$2.02 billion a year at gateway scale and list prices, while appeal constants are calibrated to match observed spending shares. Programs choose scale along their specified expansion paths anchored at observed designs, holding design mixes and the division of compute among products fixed. 
Scaling compute by a factor $\hat C$ multiplies attractiveness by $\hat C^{\varepsilon}$ and serving costs by $\hat C^{\chi}$ (Lemma \ref{lem:frontier}; Online Appendix \ref{app:proofs}). 
Effective training prices match the scale first-order conditions at observed compute. Service characteristics and release choices are fixed; the labelled architecture exercise varies documented architecture contributions.

The baseline calibration reproduces observed spending shares and compute by construction. The design-mix condition, within-developer compute allocation, and comparisons between gateway and download measures supply empirical diagnostics (Section \ref{sec:estimates} and Online Appendix \ref{supp:checks}). The observed design and allocation patterns motivate expansion paths anchored at observed designs. The policy scenarios trace equilibrium responses under this calibrated structure.

In the baseline, a program whose revealed shadow value exceeds one is at a limit equal to its observed compute, whereas Alibaba, with a value below one, has no limit. Efficiency parameters are held fixed. 
For a program at its limit, \eqref{eq:firmfoc} fixes the value of one more FLOP, $\Gamma_f$. We set the price of compute up to the limit to $\Gamma_f/\hat\Theta_f$ and the price beyond it to $\delta_f\Gamma_f$, and we solve the market for values of $\delta_f$ from one, where the program already buys at the margin, to infinity, where it cannot exceed its limit. Observed compute, prices, and shares are the same in every case (Proposition \ref{prop:premium}(i)). A developer's closed program takes the $\Theta_f$ of its open portfolio, and developers without compute records for their current open runs, among them MiniMax, take the pooled 3.77. Constrained programs account for 91\% of Chinese spending. Re-solving the model from random starting points gives the same equilibria.

\subsection{Compute Limits}\label{sec:cf_limits}

In Table \ref{tab:cfcaps}, we limit every Chinese program, including Alibaba's, to $x$ times its observed compute, which represents a change in the effective training resources of the next generation of models. Halving Chinese compute, which is equivalent to losing about eight months of algorithmic progress at the halving time estimated by \citet{ho2024algorithmic}, lowers the Chinese share of spending from 19.8\% to 13.4\% and the share of tokens from 42.6\% to 39.2\%. Consumer surplus falls by 6.5 log points of potential spending, a first-order money-metric loss of \$0.13 billion a year at gateway scale and list prices, using $E(6.5/100)$. U.S. firms raise their compute by 3\% to 8\%, and their API operating profit, before training costs, rises by \$0.03 billion. The cap applies to total compute and binds for every program whatever additional compute costs, so these outcomes do not depend on $\delta_f$. A cut that reached only compute sold at the normal price would do less, because a developer that already buys at the margin would replace the lost compute at the premium.

\begin{table}[!htbp]
\small
\noindent\caption[Compute limits in the calibrated market]{{\bf Compute limits in the calibrated market.} Exact hat algebra on the last eight retained weekly rankings, with $\eta=0.431$, $\varepsilon=0.654$, $\iota=0.5$ and $E=\$2.02$ billion at gateway scale and list prices. Consumer-surplus changes are $CS_{\rm pts}=100\Delta[\log(1/s_0)/\eta]$; dollar values use the first-order conversion $(CS_{\rm pts}/100)E$. The column for a limit of $1$ times observed compute is the observed market; columns above one raise the limits at the normal price of compute. Under a cap of $x$, a Chinese developer uses the smaller of $x$ times observed compute and its unconstrained choice, so Alibaba, which we classify as unconstrained, can fall below the cap. Online Appendix \ref{app:scenarios} removes the limits.}\label{tab:cfcaps}
\centering
\adjustbox{max width=\textwidth}{\begin{tabular}{lrrrrr}\toprule
Cap on Chinese compute ($\times$ observed) & $0.25$ & $0.5$ & $1$ & $2$ & $4$\\\midrule
Chinese share of spending (\%) & 8.8 & 13.4 & 19.8 & 27.8 & 38.2\\
Chinese share of tokens (\%) & 35.8 & 39.2 & 42.6 & 45.8 & 49.2\\
Consumer-surplus change (log points) & $-$10.8 & $-$6.5 & +0.0 & +8.9 & +22.2\\
First-order money metric (\$ billion) & $-$0.22 & $-$0.13 & +0.00 & +0.18 & +0.45\\
U.S. API profit (change, \$ billion) & +0.05 & +0.03 & +0.00 & $-$0.04 & $-$0.10\\
Chinese API profit (change, \$ billion) & $-$0.03 & $-$0.02 & +0.00 & +0.02 & +0.06\\
U.S. closed price index ($\times$ baseline) & 1.046 & 1.028 & 1.000 & 0.963 & 0.908\\
\midrule Compute ($\times$ observed): &  &  &  &  & \\
\quad Anthropic & 1.04 & 1.03 & 1.00 & 0.96 & 0.90\\
\quad Google & 1.12 & 1.07 & 1.00 & 0.91 & 0.79\\
\quad OpenAI & 1.12 & 1.07 & 1.00 & 0.91 & 0.78\\
\quad xAI & 1.14 & 1.08 & 1.00 & 0.90 & 0.76\\
\quad DeepSeek & 0.25 & 0.50 & 1.00 & 2.00 & 4.00\\
\quad Kimi & 0.25 & 0.50 & 1.00 & 2.00 & 4.00\\
\quad Zhipu & 0.25 & 0.50 & 1.00 & 2.00 & 4.00\\
\quad MiniMax & 0.25 & 0.50 & 1.00 & 2.00 & 4.00\\
\quad Xiaomi & 0.25 & 0.50 & 1.00 & 2.00 & 4.00\\
\quad Alibaba & 0.25 & 0.50 & 1.00 & 0.90 & 0.76\\
\bottomrule\end{tabular}}
\end{table}

\subsection{Subsidies and Efficiency}\label{sec:cf_policy}

Table \ref{tab:cfpolicy} compares forms of support at five values of $\delta_f$. Every column starts from the same observed compute, prices, and shares. The 50\% subsidy and the efficiency gain go to the same constrained programs. Both lower the price of usable compute in the same proportion.

\begin{table}[!htbp]
\small
\noindent\caption[Support by the price of additional compute]{{\bf Support by the price of additional compute.} $\delta_f=\kappa_f^{+}/\Gamma_f$ is the price of compute beyond the limit relative to its value to the developer at observed compute. At $\delta_f=1$ constrained programs already buy at the margin, and in the last column they cannot exceed their limits. The baseline Chinese spending share is 19.8\% in every column. The subsidy, the efficiency gain, and the higher limits apply to the constrained programs, and halved compute applies to all Chinese programs. Additional compute under doubled limits is bought at the normal price. Doubled spending raises $E$ at fixed training prices for all developers. Consumer surplus is the change $CS_{\rm pts}=100\Delta[\log(1/s_0)/\eta]$, in log points of potential spending. Panel C gives the range across constrained programs of physical training compute relative to observed compute.}\label{tab:cfpolicy}
\centering
\adjustbox{max width=\textwidth}{\begin{tabular}{P{.36\textwidth}ccccc}\toprule
& \multicolumn{5}{c}{Price of additional compute relative to its value, $\delta_f$}\\\cmidrule(lr){2-6}
& 1 & 1.25 & 1.5 & 2 & \shortstack{Not for sale}\\\midrule
\multicolumn{6}{l}{\emph{A. Chinese spending share (\%)}}\\
\quad All Chinese compute halved & 13.4 & 13.4 & 13.4 & 13.4 & 13.4\\
\quad 50\% training subsidy & 41.6 & 33.7 & 27.8 & 19.8 & 19.8\\
\quad Training efficiency doubled & 41.6 & 33.7 & 27.9 & 27.8 & 27.8\\
\quad Limits doubled & 27.8 & 27.8 & 27.8 & 27.8 & 27.8\\
\quad Potential spending doubled & 22.1 & 17.1 & 13.7 & 13.5 & 13.5\\
\midrule\multicolumn{6}{l}{\emph{B. Consumer-surplus change (log points)}}\\
\quad All Chinese compute halved & $-$6.5 & $-$6.5 & $-$6.5 & $-$6.5 & $-$6.5\\
\quad 50\% training subsidy & +27.1 & +16.2 & +8.9 & 0.0 & 0.0\\
\quad Training efficiency doubled & +27.1 & +16.2 & +8.9 & +8.9 & +8.9\\
\quad Limits doubled & +8.9 & +8.9 & +8.9 & +8.9 & +8.9\\
\midrule\multicolumn{6}{l}{\emph{C. Compute of constrained programs ($\times$ observed)}}\\
\quad 50\% training subsidy & 4.7 to 5.3 & 2.9 to 3.2 & 2.0 to 2.1 & 1.0 & 1.0\\
\quad Training efficiency doubled & 2.3 to 2.6 & 1.5 to 1.6 & 1.0 & 1.0 & 1.0\\
\quad Potential spending doubled & 2.8 to 2.9 & 1.6 to 1.7 & 1.0 & 1.0 & 1.0\\
\bottomrule\end{tabular}}
\end{table}

\begin{figure}[!htbp]
\centering
\includegraphics[width=.95\textwidth]{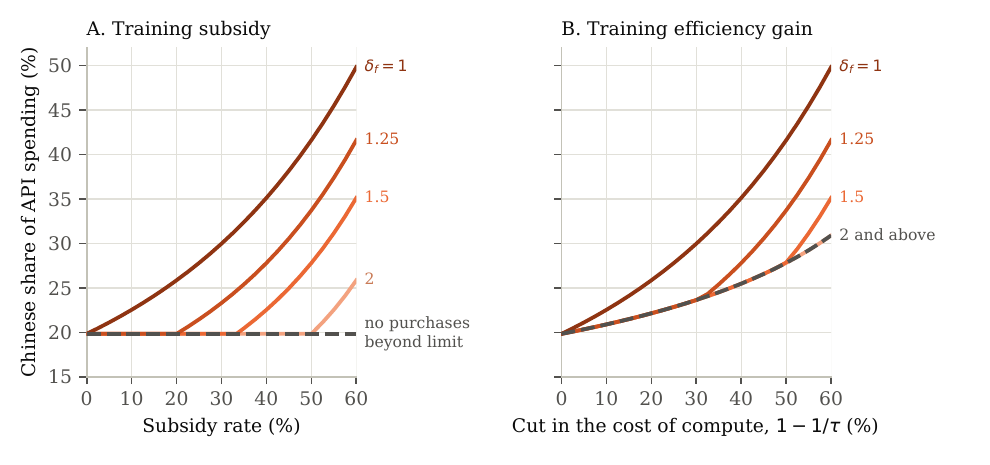}
\caption[Subsidies and efficiency gains by the price of additional compute]{{\bf Subsidies and efficiency gains by the price of additional compute.} Equilibrium Chinese share of API spending when constrained Chinese programs receive a training subsidy (panel A) or an efficiency gain $\tau$ (panel B), by the price of additional compute relative to its value, $\delta_f$. A point on the horizontal axis lowers the cost of usable compute in the same proportion in both panels.}\label{fig:premium}
\end{figure}

The effect of the subsidy depends entirely on $\delta_f$. It raises the Chinese spending share from 19.8\% to 41.6\% when constrained programs already buy at the margin, to 33.7\% when additional compute costs 1.25 times its value to them, and to 27.8\% at 1.5 times. From twice its value upward, compute, models, and shares stay where they were, and the subsidy is a transfer to developers. Consumer surplus rises by 27.1 log points in the first case and not at all in the last. Panel A of Figure \ref{fig:premium} traces all subsidy rates up to 60\%. Each curve is flat up to its threshold of $1-1/\delta_f$ and then follows the curve for $\delta_f=1$ at the rescaled rate of Proposition \ref{prop:premium}(ii).

Doubling training efficiency raises the share to between 27.8\% and 41.6\%. When programs already buy at the margin, it has the effect of the 50\% subsidy. At a higher premium its effect falls only to that of doubling the limits. Panel B of Figure \ref{fig:premium} shows that the share begins to rise at once at every premium. A policy maker who does not know $\delta_f$ can therefore count on an effect from efficiency and cannot count on one from a subsidy. The same holds when premiums differ across developers. In 300 markets with premiums drawn separately for each developer, the share after the subsidy ranges from 19.8\% to 39.6\% and the share after the efficiency gain from 27.8\% to 40.1\%, while the share when total compute is halved is always 13.4\%.

The last row of panel A shows what would tell the cases apart. If potential spending doubles and constrained programs cannot exceed their limits, unconstrained U.S. programs expand their compute by factors of 2.3 to 3.3, and the Chinese spending share falls to 13.5\%. If constrained programs already buy at the margin, they expand almost as fast, and the share rises to 22.1\%. Whether the compute of constrained developers keeps pace with demand would thus reveal how far a subsidy has to go before it works.

\subsection{The Value of Documented Architectures}\label{sec:cf_offset}

Efficiency gains of this size have already occurred. Documented architectures cover 47.8\% of Chinese spending in the calibrated market. For the open portfolios of DeepSeek, Kimi, and Zhipu, they multiply usable compute by 6.7, 9.5, and 2.4, with documentation for 99.9\%, 100\%, and 65.8\% of each portfolio's spending (Table \ref{tab:cfoffset}, panel C). We remove documented sparsity from all Chinese programs at fixed physical compute, offset its direct effect on serving costs, and leave undocumented architectures unchanged. The Chinese spending share falls from 19.8\% to 13.2\%, about as far as when all Chinese compute is halved, and consumer surplus falls by 6.7 log points. When previously unconstrained programs reoptimize, the share is 12.7\%. The share without documented sparsity lies between 12.4\% and 14.3\% over the interval for $\theta$ in disclosed training runs (Table \ref{tab:sens}).

Model design can therefore stand in for a large amount of restricted hardware. Online Appendix \ref{app:scenarios} reports the efficiency gain that would restore the outcome without any limits.

\section{Robustness}\label{sec:robust}\label{sec:robust_checks}

Table \ref{tab:sens} repeats the main comparisons over the parameters that matter most. The pattern is the same in every row. Halving compute lowers the Chinese spending share to between 12.7\% and 16.6\%, and removing documented sparsity lowers it to between 12.4\% and 14.3\%. The 50\% subsidy raises the share to between 24.5\% and 49.6\% when constrained programs already buy at the margin and has no effect in any row when additional compute costs at least twice its value. Doubling efficiency raises the share to at least 23.1\%, even when the limits cannot be exceeded.

\begin{table}[!htbp]
\footnotesize
\noindent\caption[Sensitivity of the main results]{{\bf Sensitivity of the main results.} Chinese spending shares in percent. CS is the consumer-surplus change $CS_{\rm pts}=100\Delta[\log(1/s_0)/\eta]$, in log points of potential spending. Halved compute applies to all Chinese programs. Sparsity removed takes documented sparsity out of all Chinese programs at fixed physical compute. The 50\% subsidy and the efficiency gain apply to the constrained programs. The subsidy leaves the base share and consumer surplus unchanged in every row when $\delta_f\ge2$. The efficiency columns are for limits that cannot be exceeded, and the efficiency gain has the effect of the subsidy at $\delta_f=1$. Rows for $\varepsilon=0.42$ and 0.51 use the sparsity exponents estimated with the same loss coefficients, 1.00 and 0.85. Table \ref{tab:premiumsens} reports every value of $\delta_f$.}\label{tab:sens}
\centering
\adjustbox{max width=\textwidth}{\begin{tabular}{lccccccccccc}\toprule
& Base & \multicolumn{2}{c}{\shortstack{Half\\compute}} & \multicolumn{2}{c}{\shortstack{Sparsity\\removed}} & \multicolumn{2}{c}{\shortstack{Subsidy,\\$\delta_f=1$}} & \multicolumn{2}{c}{\shortstack{Subsidy,\\$\delta_f=1.5$}} & \multicolumn{2}{c}{\shortstack{Efficiency\\doubled}}\\\cmidrule(lr){3-4}\cmidrule(lr){5-6}\cmidrule(lr){7-8}\cmidrule(lr){9-10}\cmidrule(lr){11-12}
Specification & share & Share & CS & Share & CS & Share & CS & Share & CS & Share & CS\\\midrule
Baseline & 19.8 & 13.4 & $-$6.5 & 13.2 & $-$6.7 & 41.6 & +27.1 & 27.8 & +8.9 & 27.8 & +8.9\\
\midrule\multicolumn{12}{l}{\emph{Which developers are constrained}}\\
All Chinese developers, any common $\Theta_f>1$ & 19.8 & 13.4 & $-$6.5 & 13.2 & $-$6.7 & 43.2 & +29.4 & 28.5 & +9.7 & 28.7 & +9.9\\
Only DeepSeek, Kimi, Zhipu & 19.8 & 13.4 & $-$6.5 & 13.2 & $-$6.7 & 33.0 & +15.2 & 24.1 & +4.7 & 23.8 & +4.2\\
\midrule\multicolumn{12}{l}{\emph{Compute elasticity}}\\
$\varepsilon=0.31$, fixed tokens & 19.8 & 16.6 & $-$4.2 & 13.7 & $-$7.8 & 24.5 & +6.5 & 21.7 & +2.5 & 23.1 & +4.5\\
$\varepsilon=0.42$, outliers kept & 19.8 & 15.5 & $-$5.3 & 12.8 & $-$8.3 & 27.8 & +10.7 & 22.9 & +3.9 & 24.6 & +6.2\\
$\varepsilon=0.47$, firm effects & 19.8 & 15.1 & $-$5.6 & 14.0 & $-$6.8 & 29.5 & +12.8 & 23.5 & +4.6 & 25.2 & +6.8\\
$\varepsilon=0.51$, replication coefficients & 19.8 & 14.7 & $-$5.9 & 13.0 & $-$7.8 & 31.4 & +15.0 & 24.2 & +5.3 & 25.7 & +7.3\\
$\varepsilon=0.72$, cross-section & 19.8 & 12.7 & $-$6.6 & 12.9 & $-$6.4 & 49.6 & +36.4 & 30.8 & +11.5 & 28.9 & +9.4\\
\midrule\multicolumn{12}{l}{\emph{Sparsity exponent}}\\
$\theta=0.44$, lower end in disclosed runs & 19.8 & 13.4 & $-$6.5 & 14.3 & $-$5.6 & 41.6 & +27.1 & 27.8 & +8.9 & 27.8 & +8.9\\
$\theta=0.90$, upper end in disclosed runs & 19.8 & 13.4 & $-$6.5 & 12.4 & $-$7.4 & 41.6 & +27.1 & 27.8 & +8.9 & 27.8 & +8.9\\
\midrule\multicolumn{12}{l}{\emph{Outside option}}\\
$\iota=0.25$ & 19.8 & 13.4 & $-$3.4 & 13.2 & $-$3.5 & 44.1 & +17.0 & 28.5 & +5.2 & 27.8 & +4.7\\
$\iota=0.75$ & 19.8 & 13.4 & $-$10.6 & 13.2 & $-$11.0 & 38.8 & +36.3 & 26.9 & +12.6 & 27.6 & +13.9\\
$\iota=0.90$ & 19.8 & 13.5 & $-$14.2 & 13.3 & $-$14.7 & 36.8 & +42.3 & 26.2 & +15.2 & 27.4 & +18.0\\
\midrule\multicolumn{12}{l}{\emph{Demand and prices}}\\
$\eta=0.34$ & 19.8 & 13.0 & $-$8.3 & 13.1 & $-$8.1 & 46.2 & +40.8 & 29.5 & +13.0 & 28.5 & +11.6\\
$\eta=0.69$ & 19.8 & 14.4 & $-$3.8 & 13.2 & $-$4.6 & 32.8 & +10.6 & 24.7 & +3.7 & 26.1 & +4.8\\
Actual relative prices & 21.4 & 14.5 & $-$7.1 & 14.0 & $-$7.6 & 43.9 & +28.5 & 29.8 & +9.4 & 29.9 & +9.6\\
\bottomrule\end{tabular}}
\end{table}

The size of $\Theta_f$ is immaterial for these comparisons. Applying any common $\Theta_f$ from 1.01 to 5.79 to all Chinese developers, including Alibaba, gives one and the same row. What matters is which developers are constrained. If only DeepSeek, Kimi, and Zhipu are, the subsidy raises the share to 33.0\% at most and doubling efficiency raises it to at least 23.8\%.

The compute elasticity $\varepsilon$ governs magnitudes. When $\varepsilon$ stays at its baseline and $\eta$ runs from 0.10 to 1.19, the upper end of its 90\% interval, the share after a subsidy at $\delta_f=1$ moves only between 41.2\% and 42.0\%. When $\eta$ stays at its baseline and $\varepsilon$ runs from 0.31 to 0.72, the share rises from 24.6\% to 49.2\% (Table \ref{tab:subsidygrid} in the Online Appendix). In the calibrated technology a higher $\eta$ lowers $\varepsilon$, so the rows for $\eta$ in Table \ref{tab:sens} combine the two effects. Gateway usage measures inside purchases, and the calibrated inside share $\iota$ maps these purchases into potential expenditure. It leaves the shares nearly unchanged and scales consumer surplus, whose loss under halved compute runs from 3.4 log points at $\iota=0.25$ to 14.2 at $\iota=0.9$. Online Appendix \ref{app:scenarios} reports scenarios that depend on the size of $\Theta_f$, such as removing the limits altogether.

\section{Implications}\label{sec:discussion}

\subsection{Implications for Policy}\label{sec:practice}

The results bear first on the choice of instrument. A government that supports developers facing a compute restriction needs to know on what terms they can buy additional compute. If the premium on additional compute is high relative to its value to the developer, a subsidy raises profit and leaves capability unchanged. The threshold cannot be inferred from shares, prices, or models, so a program that proposes a subsidy on the strength of market outcomes alone takes a risk that those outcomes do not disclose. Rental markets in China contain elements of several cases. Controlled hardware remains available near U.S. prices, but only in small lots, which is consistent with enforcement that constrains large clusters more than individual chips, while the H20 is offered at a premium per training FLOP. Transaction-level procurement records would show which case applies to a given developer.

The design of a subsidy can limit this risk. The part of a subsidy that pays for compute a developer would have used anyway is a transfer at every premium (Proposition \ref{prop:premium}(ii)). A subsidy paid only on purchases beyond current compute gives the same incentive to expand, and it costs nothing where it has no effect. Support for training efficiency carries less risk of this kind, because an efficiency gain improves models at every premium. Its cost lies outside our model, and a government would weigh it against the subsidy it replaces.

The results also bear on the design of input controls. Rules that use training compute as a trigger, such as the EU AI Act's presumption at $10^{25}$ FLOP, which the Commission may amend as algorithms and hardware improve \citep{eu2024aiact}, should be revised with efficiency in view. Sparse architectures alone are worth a portfolio factor of 2.4 to 9.5 in usable compute in our accounting, so a fixed physical threshold covers a widening range of capability. Total and active parameter counts, which many developers disclose, allow an agency to adjust for this. Marketplace data on usage can help identify which developers are constrained, which makes the transparency of these marketplaces a public input to regulation.

Input controls also redistribute surplus. Halving Chinese compute lowers consumer surplus on the gateway by 6.5 log points of potential spending, a first-order money-metric loss of about \$0.13 billion a year at gateway scale and list prices for users wherever they are, while U.S. developers' API operating profit rises by \$0.03 billion. A national standard that counts domestic firms' gains and the rule's security benefits, and a cosmopolitan standard that also counts foreign users' losses, can therefore rank the same rule differently. These two figures are components of a broader welfare account that also includes training-cost changes, adoption benefits, other developers' profits, and security effects.

\subsection{Implications for Developers}\label{sec:developers}

For a developer at a compute limit, architecture and training efficiency are the dependable way to better models. Cheaper compute improves its models only if more compute can be bought at close to its value, whereas a more efficient design adds usable compute in every case. In the calibrated market, the sparse architectures that Chinese developers have documented are worth about as much as half of their training compute. Market growth alone does not protect a developer that cannot exceed its limit, because unconstrained rivals expand while its own compute stays the same.

Release strategy is a second margin. Open weights let a constrained developer reach users through others' hardware, at the price of forgone API profit that adoption value must cover. The trade-off between control and adoption is central to research on open strategies \citep{west2003open,boudreau2010open}. Our counterfactuals indicate that openness is more valuable to a developer whose own serving capacity is limited (Online Appendix \ref{app:scenarios}).

\section{Conclusion}\label{sec:conclusion}

Restrictions on compute shape how developers design, release, and sell models, and the support that can offset them depends on the terms on which additional compute can be bought. A training subsidy leaves a constrained developer's models unchanged until it covers the gap between the price of additional compute and the value of that compute to the developer. Market outcomes do not reveal this gap, since developers that differ only in this gap offer the same models at the same prices and respond in the same way to a lower cap on total compute. Training efficiency acts as additional compute and improves models whatever the gap.

In the calibrated market, halving Chinese compute lowers the Chinese spending share from 19.8\% to 13.4\%, and the sparse architectures that Chinese developers have documented are worth about as much. A 50\% subsidy to the constrained programs raises the share to 41.6\% if they already buy compute at the margin and has no effect if additional compute costs twice its value to them. Doubling their training efficiency raises the share to at least 27.8\% in either case. The ranking of these policies is the same for every relative cost of compute and every elasticity that we consider. Evaluating support for developers under input controls therefore requires evidence on the terms on which the next unit of compute can be bought, in addition to evidence on how scarce compute is.

\clearpage

{
	\small
	\begin{singlespace}
		\bibliographystyle{rfs}
		\bibliography{When_Money_Cannot_Buy_Compute}
	\end{singlespace}
}

\clearpage
\pagenumbering{arabic}

\begin{center}
	{\bf \Large Online Appendix}
\end{center}

\medskip
This appendix gives the proofs (Section \ref{app:proofs}), a numerical example (Section \ref{app:toy}), additional results (Section \ref{app:extra}), the data construction (Section \ref{app:data}), secondary tables and figures (Section \ref{app:tables}), further checks on the shadow value (Section \ref{supp:checks}), and limitations (Section \ref{app:limits}). Equation, proposition, lemma, section, and table numbers without a letter refer to the paper.

	\appendix
	\counterwithin*{table}{section}
	\renewcommand{\thetable}{\Alph{section}.\arabic{table}}
	\counterwithin*{figure}{section}
	\renewcommand{\thefigure}{\Alph{section}.\arabic{figure}}
	\setcounter{equation}{0}\setcounter{proposition}{0}\setcounter{corollary}{0}\setcounter{remark}{0}
	\setcounter{lemma}{0}\setcounter{definition}{0}\setcounter{assumption}{0}
	\renewcommand{\theequation}{OA.\arabic{equation}}
	\renewcommand{\theproposition}{OA.\arabic{proposition}}
	\renewcommand{\thecorollary}{OA.\arabic{corollary}}
	\renewcommand{\theremark}{OA.\arabic{remark}}
	\renewcommand*{\thepage}{Appendices-\arabic{page}}

\section{Proofs}\label{app:proofs}

\subsection{Proof of Proposition \ref{prop:price}}
When the closed-model set is empty, $s_0=1/B$. For an active closed firm, fix rivals' prices and let $R>0$ be $B$ plus rivals' values $e^{v_k}p_k^{-\eta}$. If firm $f$'s total share is $S\in(0,1)$, then $\sum_{j\in\mathcal J_f}u_j=RS/(1-S)$ with $u_j=e^{v_j}p_j^{-\eta}$, and $s_j=u_j(1-S)/R$. Profit per dollar is $S-\sum_j(c_j/p_j)s_j$, and $(c_j/p_j)u_j=c_je^{-v_j/\eta}u_j^{1+1/\eta}$ is strictly convex in $u_j$. Minimizing the sum at a given $S$ therefore has a unique solution with a common ratio $c_j/p_j=\nu$, so that $u_j=e^{v_j}c_j^{-\eta}\nu^\eta$ and $\nu=\{RS/((1-S)W_f)\}^{1/\eta}$. Profit as a function of $S$ is
\[
 \pi_f(S)=S-\Bigl(\frac{R}{W_f}\Bigr)^{1/\eta}g(S),\qquad g(S)=S^{1+1/\eta}(1-S)^{-1/\eta}.
\]
With $q(S)=\{S/(1-S)\}^{1/\eta}$, $g=Sq$, $g'=q\{1+1/(\eta(1-S))\}$, and $g''=q'\{1+1/(\eta(1-S))\}+q/\{\eta(1-S)^2\}>0$, so $\pi_f$ is strictly concave. Its derivative is positive at $S=0$ and tends to minus infinity as $S\to1$, so the best response is unique and global. The first-order condition in $\log p_j$ is $1-\mu_j-\eta\mu_j+\eta V_f=0$ with $\mu_j=1-c_j/p_j$ and $V_f=\sum_k\mu_ks_k$. Hence $\mu_j=\mu_f$ is common across the firm's products, $V_f=\mu_fS_f$, and $\mu_f=\{1+\eta(1-S_f)\}^{-1}$, so that $p_j=c_j/m_\eta(S_f)$. Conversely, along a common ratio, $\pi_f'(S)=1-\nu\{1+1/(\eta(1-S))\}$ vanishes if and only if $\nu=m_\eta(S)$, so prices that satisfy these conditions are the best response. Substituting prices into shares gives $H_\eta(S_f)=W_fs_0$. Because $H_\eta$ is continuous and strictly increasing from zero to infinity on $(0,1)$, with $H_\eta^{-1}(0)=0$, the left side of the aggregate condition is continuous and strictly increasing in $s_0$, equals zero at $s_0=0$, and exceeds one at $s_0=1/B$, so it has exactly one root. Every equilibrium therefore has the stated shares and prices. At these prices the denominator of \eqref{eq:shares} is $1/s_0^*$, so each firm's share is $S_f^*$ and its prices satisfy its first-order conditions; they are best responses, and the equilibrium exists. The argument adapts \citet{nocke2018multiproduct}.\hfill$\square$

\subsection{Proof of Lemma \ref{lem:psi}}
The equilibrium is differentiable in the indexes by the implicit function theorem, because the derivative of the left side of the aggregate condition with respect to $s_0$ is $B+\sum_ga_\eta(S_g)/s_0>0$. Let $\phi_\eta(S)=d\log H_\eta/dS=1/S+\eta/\{(1-S)(1+\eta(1-S))\}=1/a_\eta(S)$ and $x=\log W_f$. Differentiating $\log H_\eta(S_g)=\log W_g+\log s_0$ gives $dS_g/dx=a_\eta(S_g)(\mathbf 1\{g=f\}+L)$, where $L=d\log s_0/dx$. Differentiating $s_0B+\sum_gS_g=1$ gives $s_0BL+\sum_ga_\eta(S_g)(\mathbf 1\{g=f\}+L)=0$, so $L=-a_\eta(S_f)/T$ and $dS_f/dx=a_\eta(S_f)(1-a_\eta(S_f)/T)$. Since $dV_f/dS_f=(1+\eta)/\{1+\eta(1-S_f)\}^2$, this gives \eqref{eq:Psi}. The same calculation with respect to $\log W_g$ gives $\partial V_f/\partial\log W_g=-(1+\eta)a_\eta(S_f)a_\eta(S_g)/[T\{1+\eta(1-S_f)\}^2]<0$. An improvement of an open model $o$ gives $L=-s_o/T$, as shown next, so it also lowers $S_f$ and $V_f$. For an open model $o$, the term $s_0B$ gains $s_o$, so $L=-s_o/T$ and $d\log s_o/d\log w_o=1+L$. If all of firm $f$'s open models improve in proportion, $s_0B$ gains $S_f^O$ for each unit of $d\log w$, so $L=-S_f^O/T$ and $d\log S_f^O/d\log w=1-S_f^O/T$. Because $a_\eta(s)<s$, the lemma also implies the bound $\Psi_f<(1+\eta)S_f/\{1+\eta(1-S_f)\}^2$, which depends only on the firm's own share. With rivals' prices held fixed, $d\log s_0=-dS_f/(1-S_f)$, so $dS_f/dx=a_\eta(S_f)(1-S_f)/\{1-S_f+a_\eta(S_f)\}$, and since $a_\eta(S)/\{1-S+a_\eta(S)\}=S\{1+\eta(1-S)\}/(1+\eta)$, the marginal value is $\mu_fS_f(1-S_f)$. Because $a_\eta(S_g)\le S_g$ for every rival, $T\le1-S_f+a_\eta(S_f)$, so $\Psi_f\le\mu_fS_f(1-S_f)$, with equality when $f$ is the only closed firm; the difference is due to rivals' price responses.\hfill$\square$

\subsection{Proof of Lemma \ref{lem:frontier}}
Consider a dense model with $\tau=1$ and write $t_N=A_\ell N^{-a}$, $t_D=B_\ell D^{-b}$, and $\varsigma=t_N/(t_N+t_D)$. Then $\partial h/\partial\log N=a\varsigma$ and $\partial h/\partial\log D=b(1-\varsigma)$. With $\log N+\log D=\log(C/6)$ fixed, $\log W=\beta_hh-\eta\log N$ plus a constant is strictly concave in $\log N$, because $h$ is minus the logarithm of a sum of exponentials that are linear in logarithms. Its derivative tends to $\beta_ha-\eta>0$ as $\log N\to-\infty$ and to $-\beta_hb-\eta<0$ as $\log N\to\infty$, so the maximizer is unique and interior. The first-order condition $\beta_h\{a\varsigma-b(1-\varsigma)\}=\eta$ is \eqref{eq:designmix} and gives the constant loss share $\varsigma=(\eta/\beta_h+b)/(a+b)$. A constant $\varsigma$ means that $t_N/t_D$ is constant, so $-a\log N+b\log D$ is constant, which with the compute constraint gives $N\propto C^\chi$ and $D\propto C^{1-\chi}$. Then $h=a\log N$ plus a constant, which equals $\gamma\log C$ plus a constant, and $\log W=(\beta_h\gamma-\eta\chi)\log C$ plus a constant, with $\beta_h\gamma-\eta\chi=b(\beta_ha-\eta)/(a+b)=\varepsilon$, which is positive because $\eta<\beta_ha$. This proves (i) and (ii) for one model. The same calculation establishes invariance of the elasticity to the mix: along any path $N\propto C^\chi$, $D\propto C^{1-\chi}$, both loss terms are proportional to $C^{-\gamma}$, so for any starting design and any $r$ and $\tau$, multiplying compute by $t>0$ changes $h$, $\log c$, and $\log W$ by $\gamma\log t$, $\chi\log t$, and $\varepsilon\log t$, respectively. The ratio of $W$ to the frontier is constant along the path, giving $\omega_fK_fC^\varepsilon$ with a constant $\omega_f\le1$. If feasible designs are restricted to this path, scalar compute maximization and \eqref{eq:firmfoc} hold with $\omega_fK_f$ in place of $K_f$; when $\omega_f<1$, the unrestricted frontier offers strictly higher attractiveness at every positive compute level. For several models $j$ with $W_j=K_jC_j^\varepsilon$ and $C_j\ge0$, where $C_j=0$ corresponds to a withdrawn model, $G_f(C)$ is the maximum of $\sum_jK_jC_j^\varepsilon$ subject to $\sum_jC_j=C$. If $\varepsilon<1$, the objective is strictly concave and its derivative in $C_j$ is unbounded as $C_j\to0$, so the maximizer is unique and interior, with $C_j\propto K_j^{1/(1-\varepsilon)}$, $W_j\propto C_j$, and $G_f(C)=\{\sum_jK_j^{1/(1-\varepsilon)}\}^{1-\varepsilon}C^\varepsilon$. If $\varepsilon\ge1$, the objective is convex, so $G_f(C)=\max_jK_j\,C^\varepsilon$, attained by giving all compute to one model with the largest $K_j$; for $\varepsilon=1$, any split among models with that $K_j$ is also optimal. Because all of a closed firm's models carry the same markup, $s_j^*/S_f^*=W_j/W_f$, which equals $C_j/C_f$ when $\varepsilon<1$. For an open firm, every open share equals its attractiveness times $s_0$, so the firm's payoff depends only on the sum of its models' attractiveness, and the same argument applies.

For (iii), let $N^e=Nr^\theta$ and $D^e=\tau D$. The constraint $6ND\le C$ becomes $6N^eD^e\le r^\theta\tau C$, capability depends on $(N^e,D^e)$ as for a dense model with $\tau=1$, and the serving cost is $2N^e(b^{\rm in}+b^{\rm out})\kappa_{\se}/r^\theta$, so attractiveness is $r^{\theta\eta}$ times that of the dense model with design $(N^e,D^e)$. For several models the argument applies model by model, so $K_j(r_j,\tau_j)=r_j^{\theta\eta}(r_j^\theta\tau_j)^\varepsilon K_j(1,1)$.

For (iv), an open firm with $\varphi=0$ uniquely exits because training is costly. Otherwise, fix rivals' designs and set $G_f(0)=0$ for exit. Because $K_f>0$ and $\varepsilon>0$, $G_f$ is continuous on $[0,\infty)$ and strictly increasing, and the payoff evaluated at $G_f(0)$ is zero, the payoff of exit, because a firm's share vanishes with its attractiveness. By (i) and (ii), $G_f(C)$ is attained for every $C\ge0$. If a best response with compute $C_f$ had attractiveness below $G_f(C_f)$, a design attaining $G_f(C_f)$ would cost the same and earn strictly more, because $V_f$ increases in $W_f$ by Lemma \ref{lem:psi} and an open firm's share increases in its attractiveness. If some $C'\le\overline C_f$ gave a higher payoff at $G_f(C')$ than $C_f$ gives at $G_f(C_f)$, a design attaining $G_f(C')$ would do strictly better. Conversely, a design that attains $G_f(C_f)$ at a maximizing $C_f$ does at least as well as any feasible alternative, because a design with compute $C$ has attractiveness at most $G_f(C)$.

The original design conditions give the same separation: for an active closed product, the conditions for $\log N_j$ and $\log D_j$ share the positive marginal-return factor $\Psi_fw_j/W_f$, with $w_j=e^{v_j}c_j^{-\eta}$, and marginal compute cost $(k_f+\lambda_f)C_j$. Subtracting them gives \eqref{eq:designmix}; the competitive marginal return remains in the scale condition \eqref{eq:firmfoc}.

\emph{Several sales periods.} If sales accrue over periods $t$ with discount factor $\varrho$ while the training bill is paid once, the same argument gives $(\kappa_f+\Lambda_f)C_f=\varepsilon\sum_t\varrho^tE_t\,\mathrm{MB}_{ft}$ in place of \eqref{eq:firmfoc}, where $\Lambda_f\ge0$ is the multiplier on the limit in dollars per FLOP and is zero for a firm with a slack compute limit. A one-year block of constant weekly flows is the case used in the text.\hfill$\square$

\subsection{Proof of Lemma \ref{lem:concave}}
Fix rivals' attractiveness and write $S=S_f^*$, $u=1-S$, $q=u(1+\eta u)$, $a=a_\eta(S)$, and $\phi=1/a=1/S+\eta/q$. Let $a_g=a_\eta(S_g^*)$ for each rival $g$, $R=T-a=s_0B+\sum_{g\ne f}a_g$, and $\rho=R/(R+a)=1-a/T\in(0,1)$. Because $\partial V_f/\partial W_f=\Psi_f/W_f$, we have $\partial^2V_f/\partial W_f^2=(\Psi_f/W_f^2)(\partial\log\Psi_f/\partial\log W_f-1)$, so $V_f$ is strictly concave in $W_f$ if $\partial\log\Psi_f/\partial\log W_f<1$.

By the proof of Lemma \ref{lem:psi}, $\partial S/\partial\log W_f=a\rho$, $\partial\log s_0/\partial\log W_f=-(1-\rho)$, and $\partial S_g/\partial\log W_f=-(1-\rho)a_g$. Since $\Psi_f=V'(S)\,a\rho$ with $V'(S)=(1+\eta)/(1+\eta u)^2$,
\[
 \frac{\partial\log\Psi_f}{\partial\log W_f}=\Bigl(\frac{V''}{V'}+\frac{a'}{a}\Bigr)a\rho+\frac{\partial\log\rho}{\partial\log W_f},
\]
where $\partial\log\rho/\partial\log W_f=(1-\rho)(\partial\log R/\partial\log W_f-\partial\log a/\partial\log W_f)$, $\partial\log a/\partial\log W_f=a'\rho$, and $\partial\log R/\partial\log W_f=-(1-\rho)\kappa$ with $\kappa=\{s_0B+\sum_{g\ne f}a'(S_g^*)a_g\}/R$. Collecting terms,
\begin{equation}\label{eq:curvature}
 \frac{\partial\log\Psi_f}{\partial\log W_f}=1-\rho(1-\sigma)-(1-\rho)X,\qquad \sigma=a\frac{V''}{V'}+a',\qquad X=1+\rho a'+(1-\rho)\kappa .
\end{equation}
The term $\sigma$ is the value of $\partial\log\Psi_f/\partial\log W_f$ when the outside share is held fixed ($\rho=1$). With $V''/V'=2\eta/(1+\eta u)$, $a'=-\phi'/\phi^2$, and $\phi'=-1/S^2+\eta(1+2\eta u)/q^2$, a direct calculation gives
\[
 \sigma=1-\frac{\eta(2q+1+\eta)}{(q\phi)^2}=1-\frac{\eta(2q+1+\eta)}{(q/S+\eta)^2}<1 .
\]
It remains to show that $X>0$. Suppose first that $\eta\le1$. Then $a'(s)\ge-a(s)/(1-s)$ for every $s\in(0,1)$. The inequality is equivalent to $(1-s)\phi'(s)\le\phi(s)$, and $\phi-(1-s)\phi'=1/s^2-\eta^2/\{1+\eta(1-s)\}^2$, which is nonnegative if and only if $\eta s\le1+\eta(1-s)$, that is, $s\le(1+\eta)/(2\eta)$; this holds for every $s<1$ when $\eta\le1$. Applying the inequality to firm $f$ and to each rival,
\[
 (R+a)X=R(1+a')+a(1+\kappa)\ \ge\ R-\frac{Ra}{u}+a+\frac{a\,s_0B}{R}-\frac aR\sum_{g\ne f}\frac{a_g^2}{1-S_g^*}.
\]
Because $a_\eta(s)\le s$, $R\le s_0B+\sum_{g\ne f}S_g^*=u$. Because $1-S_g^*\ge S\ge a$, the last sum satisfies $(a/R)\sum_ga_g^2/(1-S_g^*)\le\sum_ga_g^2/R\le(\sum_ga_g)^2/R\le R$. Hence $(R+a)X\ge a(1-R/u)+a\,s_0B/R>0$, because $s_0B>0$. By \eqref{eq:curvature}, $\partial\log\Psi_f/\partial\log W_f<1$. If $\eta\ge1$, then $a'(s)>-1$ for every $s\in(0,1)$, because $a'+1=(\phi^2-\phi')/\phi^2$ and, with $v=1-s$ and $q_s=v(1+\eta v)$, $q_s^2(\phi^2-\phi')=2q_s^2/s^2+(\eta/s)\{\eta(1-3v+4v^2)-(1-3v)\}$, where the term in braces equals $(\eta-1)(1-3v+4v^2)+4v^2>0$ because $1-3v+4v^2>0$. Since $\kappa$ is a weighted average of one, with weight $s_0B/R>0$, and of the values $a'(S_g^*)$, $\kappa>-1$, so $X>1-\rho-(1-\rho)=0$, and the conclusion again follows from \eqref{eq:curvature}.

For an open firm with total attractiveness $w$ and share $s=ws_0$, let $\rho_o=1-s/T$ and $R_o=T-s=s_0(B-w)+\sum_ga_g$. By Lemma \ref{lem:psi}, $\partial s/\partial\log w=s\rho_o$, and the same steps give
\[
 \frac{\partial\log(s\rho_o)}{\partial\log w}-1=-(1-\rho_o)\{1+\rho_o+(1-\rho_o)\kappa_o\},\qquad \kappa_o=\frac{s_0(B-w)+\sum_ga'(S_g^*)a_g}{R_o}.
\]
As above, if $\eta\le1$, then, using $s\le1-S_g^*$, $(R_o+s)\{1+\rho_o+(1-\rho_o)\kappa_o\}=2R_o+s+s\kappa_o\ge2R_o+s-\sum_ga_g^2/R_o\ge R_o+s>0$; if $\eta\ge1$, then $\kappa_o>-1$ and $2R_o+s+s\kappa_o>2R_o>0$. Hence $s$ is strictly concave in $w$; continuity extends both concavity results to zero attractiveness.\hfill$\square$

\subsection{Proof of Proposition \ref{prop:exist}}
By Lemma \ref{lem:frontier}(iv), it suffices to find a Nash equilibrium of the reduced game in which each firm chooses compute and earns its payoff at attractiveness $G_f(C_f)=K_fC_f^\varepsilon$. A firm's payoff is at most $E(1+\varphi)-\kappa_fC_f$, and zero compute earns zero, so, because $\kappa_f>0$, every best response lies at or below $(1+\varphi)/k_f$, and each firm's strategy set, an interval from zero to the smaller of this number and $\overline C_f$, is nonempty, compact, and convex. The equilibrium shares of Proposition \ref{prop:price} are continuous in all attractiveness indexes, by the implicit function theorem applied to the aggregate condition, and extend continuously to zero attractiveness using $H_\eta^{-1}(0)=0$. Payoffs are therefore continuous in all firms' compute, including exit. For a closed firm, $V_f$ is increasing and, by Lemma \ref{lem:concave}, strictly concave in $W_f$, and $G_f$ is strictly increasing and concave because $0<\varepsilon\le1$. Hence $V_f\{G_f(C)\}$ is strictly concave in $C$, and subtracting $k_fC$ preserves strict concavity. The same holds for an open firm with $\varphi>0$, whose payoff is $\varphi$ times its share less its training cost; if $\varphi=0$, its payoff is $-\kappa_fC$ and exit is its unique best response. By the theorem of \citet{debreu1952social}, \citet{glicksberg1952further}, and \citet{kyfan1952fixed}, the reduced game has a Nash equilibrium in pure strategies. Designs that attain $G_f$ at the equilibrium compute, together with the unique price equilibrium after every history, form a subgame-perfect equilibrium. Thus, given rivals' designs, each firm's optimal compute and attractiveness are unique; zero compute means exit. By Lemma \ref{lem:frontier}(i) and (ii), the designs that attain $G_f$ are unique when $\varepsilon<1$; when $\varepsilon=1$, models whose $K_j$ is below the largest are withdrawn, and compute may be split in more than one way among models with the largest $K_j$. To see the case $\varepsilon<1$, recall that a closed firm's operating profit and an open firm's adoption share strictly increase in attractiveness (Lemma \ref{lem:psi}), while training costs depend only on aggregate compute, so any best response maximizes total attractiveness conditional on $C_f$. If $C_f^*>0$, Lemma \ref{lem:frontier}(ii) implies that the firm trains all of its models and uniquely allocates $C_f^*$ across them, so every model $j$ receives a unique $C_j^*$, and Lemma \ref{lem:frontier}(i) gives a unique design $(N_j^*,D_j^*)$ at that compute. Uniqueness of a best response is conditional on rivals' designs. The argument extends to several markets when a firm sells the same models in each market it serves and each model's appeal differs across markets by a firm-specific constant, $v_{jm}=v_j+\delta_{fm}$, with common serving costs: the firm's attractiveness in market $m$ is then $e^{\delta_{fm}}G_f(C)$ and its payoff a sum of concave functions of its compute.\hfill$\square$

\subsection{Proof of Proposition \ref{prop:access}}
For (i), by Lemma \ref{lem:frontier}, designs and attractiveness are functions of $C_f$ and the fixed index $K_f$ in the comparisons considered here. If the limit binds in the situations compared, $C_f=\overline C_f$ in each, so designs, capability, and attractiveness coincide whether or not rivals' designs adjust. With rivals' designs fixed, all attractiveness indexes and $B$ are fixed, so by Proposition \ref{prop:price} prices, shares, and $\mathrm{MB}_f$ remain fixed as $\kappa_f$ or $E$ changes, and $\lambda_f$ follows from \eqref{eq:firmfoc}. A lower $\kappa_f$ or a larger $E$ lowers $k_f=\kappa_f/E$ and therefore raises $\lambda_f=\varepsilon\,\mathrm{MB}_f/\overline{C}_f-k_f$, so the limit continues to bind. If the limit is slack, $\lambda_f=0$ and $C_f$ maximizes $E\{V_f(G_f(C))-k_fC\}$, a strictly concave function that depends on $\kappa_f$ and $E$ only through $k_f$. The maximizer is weakly decreasing in $k_f$ and strictly decreasing where it is positive, which is always the case when $\varepsilon<1$ because $G_f'(C)\to\infty$ as $C\to0$.

For (ii), compare efficiency $\tau\tau_f$ with the original efficiency $\tau_f$, and let $\tilde D_j=\tau D_j$. The constraint $\sum_j6N_jD_j\le\overline C_f$ is equivalent to $\sum_j6N_j\tilde D_j\le\tau\overline C_f$, while effective training tokens satisfy $(\tau\tau_f)D_j=\tau_f\tilde D_j$. Thus capability at $(N_j,D_j)$ under efficiency $\tau\tau_f$ equals capability at $(N_j,\tilde D_j)$ under efficiency $\tau_f$, and serving costs are the same because active parameters are unchanged. Writing $G_f$ for the frontier at efficiency $\tau_f$ and $\tilde C=\tau C$, the payoff becomes $E\,V_f\{G_f(\tilde C)\}-(\kappa_f/\tau)\tilde C$ on $\tilde C\le\tau\overline C_f$, which is the payoff of a firm with limit $\tau\overline C_f$ and price $\kappa_f/\tau$. The same change of variables applies to an open firm with payoff $\varphi E S_f^O-\kappa_fC_f$.

For (iii), at $\tau_f^*=\tilde C_f/\overline C_f$ the effective limit equals $\tilde C_f$. Rivals' payoffs depend on firm $f$ only through its attractiveness, so if $f$ attains its unconstrained attractiveness, rivals' designs remain best responses. Given rivals' designs, $f$'s payoff in effective compute is concave, and at $\tilde C_f$ its derivative is $\kappa_f-\kappa_f/\tau_f^*>0$ by the first-order condition of the unconstrained equilibrium. The payoff therefore increases up to $\tilde C_f$, the effective limit binds, and $f$ attains its unconstrained attractiveness, so prices, shares, and consumer surplus coincide with the unconstrained equilibrium. For $\tau<\tau_f^*$, $f$'s attractiveness is at most $G_f(\tau\overline C_f)<G_f(\tilde C_f)$, so attainable attractiveness falls below the unconstrained level. For $\tau>\tau_f^*$, the effective limit exceeds $\tilde C_f$ and the derivative at $\tilde C_f$ is $\kappa_f-\kappa_f/\tau>0$, so against the same rivals $f$ chooses more effective compute than $\tilde C_f$, and the equilibrium outcome changes.

For (iv), let firm $f$ choose $(C_f,\tau_f)$ at cost $\kappa_fC_f+F_f(\tau_f)$. By Lemma 2(iii), its attractiveness is $K_f(\tau_fC_f)^{\varepsilon}$, so it maximizes $E\,V_f\{K_f(\tau_fC_f)^{\varepsilon}\}-\kappa_fC_f-F_f(\tau_f)$ subject to $C_f\le\overline{C}_f$. When the limit binds, $C_f=\overline{C}_f$, the term $\kappa_f\overline{C}_f$ is a constant, and $\tau_f$ maximizes $E\,V_f\{K_f(\tau_f\overline{C}_f)^{\varepsilon}\}-F_f(\tau_f)$. A lower training price raises the payoff of every feasible choice by the price reduction times its compute, which is largest at $C_f=\overline{C}_f$, so the limit continues to bind; the reduced objective is the same at both training prices, yielding the same $\tau_f$ and capability. In the remaining comparisons the limit is assumed to bind before and after the change.
By the proof of Proposition \ref{prop:exist}, this objective is strictly concave in $\tau_f$, with derivative $\varepsilon E\Psi_f/\tau_f-F_f'(\tau_f)$. Its cross derivative with respect to $\tau_f$ and $E$ is $\varepsilon\Psi_f/\tau_f>0$, and with respect to $\tau_f$ and a downward shift in $F_f'$ it is positive, so by monotone comparative statics the chosen efficiency weakly rises with demand and with a fall in the marginal cost of efficiency. Capability, $\gamma\log(\tau_f\overline C_f)$ plus a constant, rises with it. For an active open firm, $\varphi>0$; replace $V_f$ by $\varphi S_f^O$ and $\Psi_f$ by $\varphi S_f^O(1-S_f^O/T)$. If $\varphi=0$, exit is optimal and a positive compute cap is slack.\hfill$\square$

\subsection{Proof of Proposition \ref{prop:premium}}
Throughout this proof, $\sigma$ denotes the subsidy rate. Fix rivals' designs and let $R_f(C)$ be firm $f$'s second-stage payoff in dollars at the frontier value $G_f(C)$, which is $E\,V_f\{G_f(C)\}$ for a closed firm and $\varphi E\,S_f^O$ for an open firm. By the proof of Proposition \ref{prop:exist}, $R_f$ is strictly concave, and its derivative is $\Gamma_f(C)=\varepsilon E\,\mathrm{MB}_f/C$, evaluated at compute $C$, which is continuous and strictly decreasing. The cost of compute, $\kappa_f\min\{C,\overline C_f\}+\kappa_f^{+}\max\{C-\overline C_f,0\}$, is convex because $\kappa_f^{+}\ge\kappa_f$, so the payoff is strictly concave and has a unique maximizer. The maximizer is $\overline C_f$ if and only if $\kappa_f\le\Gamma_f(\overline C_f)\le\kappa_f^{+}$. In the original equilibrium $\Gamma_f=\Gamma_f(\overline C_f)$.

For (i), $\kappa_f\le\Gamma_f\le\delta_f\Gamma_f$ holds for every $\delta_f\ge1$, so $\overline C_f$ remains the best response to the same rival designs. If the firm has no limit and pays $\Gamma_f$ for every FLOP, its first-order condition $\Gamma_f(C)=\Gamma_f$ has the unique solution $\overline C_f$. Rivals' payoffs depend on firm $f$ only through its attractiveness, so their designs remain best responses, and Proposition \ref{prop:price} gives the same prices and shares. Now consider a ceiling $\hat C_f<\overline C_f$ on total compute and an equilibrium in which it binds when the firm pays $\Gamma_f$ for every FLOP. At the rival designs of that equilibrium, the derivative of $R_f$ is at least $\Gamma_f$ at $\hat C_f$ and larger at lower compute. Because $\kappa_f\le\Gamma_f$, the payoff with cost $\kappa_fC$ on this range also increases up to $\hat C_f$, so the ceiling binds for every $\delta_f$ and the equilibrium is the same.

For (ii), the subsidy changes the two prices to $(1-\sigma)\kappa_f$ and $(1-\sigma)\kappa_f^{+}$. Because $(1-\sigma)\kappa_f<\Gamma_f$, the maximizer is $\overline C_f$ if and only if $\Gamma_f\le(1-\sigma)\kappa_f^{+}$, that is, $\sigma\le1-1/\delta_f=\sigma_f^*$, and rivals' designs then remain best responses. If $\sigma>\sigma_f^*$, the maximizer exceeds $\overline C_f$ and solves
\[
 \Gamma_f(C)=(1-\sigma)\kappa_f^{+}=\frac{1-\sigma}{1-\sigma_f^*}\,\Gamma_f=\Bigl(1-\frac{\sigma-\sigma_f^*}{1-\sigma_f^*}\Bigr)\Gamma_f ,
\]
which is the first-order condition of a firm without a limit that pays $\Gamma_f$ for every FLOP and receives a subsidy at the stated rate. Designs coincide by Lemma \ref{lem:frontier}. The price of compute up to $\overline C_f$ does not enter this condition, so a subsidy restricted to compute beyond $\overline C_f$ leads to the same choices.

The argument extends to equilibria in which a subsidy covers several firms with $\sigma>\sigma_f^*$. Take an equilibrium of the game in which each covered firm has no limit, pays $\Gamma_f$ for every FLOP, receives a subsidy at its own rate $(\sigma-\sigma_f^*)/(1-\sigma_f^*)$, and uses at least $\overline C_f$. At the rival designs of this equilibrium, each covered firm satisfies the displayed condition, and the derivative of $R_f$ at lower compute is at least $(1-\sigma)\kappa_f^{+}\ge(1-\sigma)\kappa_f$. Its compute is therefore also its best response under the two prices, and the profile is an equilibrium of the game with limits.

For (iii), let $e=\tau C$ be effective compute in units of the original efficiency. By Lemma \ref{lem:frontier}(iii), attractiveness is $G_f(e)$. Under the efficiency gain the marginal cost of $e$ is $\kappa_f/\tau$ up to $\tau\overline C_f$ and $\kappa_f^{+}/\tau$ beyond it. Under the subsidy at rate $1-1/\tau$, it is $\kappa_f/\tau$ up to $\overline C_f$ and $\kappa_f^{+}/\tau$ beyond it. Let $e_\tau$ and $e_\sigma$ be the two maximizers. At $\overline C_f$, $\Gamma_f\ge\kappa_f>\kappa_f/\tau$ and $\tau\overline C_f>\overline C_f$, so $e_\tau>\overline C_f$ for every $\delta_f$. Because marginal cost is weakly lower under the efficiency gain at every $e$, $e_\tau\ge e_\sigma$. Suppose that $\kappa_f^{+}>\kappa_f$ and $e_\sigma<\tau\overline C_f$. If $e_\sigma=\overline C_f$, then $e_\tau>e_\sigma$ by the first comparison. If $e_\sigma>\overline C_f$, then $\Gamma_f(e_\sigma)=\kappa_f^{+}/\tau>\kappa_f/\tau$, the payoff under the efficiency gain is still increasing at $e_\sigma$, and $e_\tau>e_\sigma$. Attractiveness increases in effective compute, which gives the result.

For (iv), multiplying $E$ by $n$ at fixed rival designs multiplies $\Gamma_f(C)$ by $n$ at every $C$. Because $n\Gamma_f\ge\kappa_f$, the maximizer remains $\overline C_f$ if and only if $n\Gamma_f\le\kappa_f^{+}$, that is, $n\le\delta_f$.\hfill$\square$

\subsection{Proof of Proposition \ref{prop:shadow} and Remark \ref{rem:pricebound}}
For an open firm $ f $ with adoption value $ \varphi_f $ and frontier $ K_fC^{\varepsilon_f} $, the first-stage problem is
\begin{align*}
\max_{0\le C^O_f\le \overline{C}_f}\ \varphi_f E\,S^O_f-\kappa_f C^O_f.
\end{align*}
The firm's total attractiveness is $ K_f(C^O_f)^{\varepsilon_f} $, whose elasticity with respect to $ C^O_f $ is $ \varepsilon_f $. By Lemma \ref{lem:psi}, the share $ S^O_f $ responds to the firm's total attractiveness with elasticity $ 1-S^O_f/T $. By the chain rule,
\begin{align*}
\frac{dS^O_f}{dC^O_f}=\frac{\varepsilon_f\,S^O_f\,(1-S^O_f/T)}{C^O_f}.
\end{align*}
Because $ C^O_f>0 $, the first-order condition with multiplier $ E\lambda_f\ge 0 $ on the limit \eqref{eq:limit} is
\begin{align*}
\varphi_f E\,\frac{dS^O_f}{dC^O_f}=\kappa_f+E\lambda_f.
\end{align*}
Substituting the derivative and multiplying both sides by $ C^O_f $,
\begin{align*}
(\kappa_f+E\lambda_f)\,C^O_f=E\,\varphi_f\,\varepsilon_f\,S^O_f\Bigl(1-\frac{S^O_f}{T}\Bigr),
\end{align*}
which is \eqref{eq:firmfoc} in levels with $ \varphi_f $ and $ \varepsilon_f $ in place of $ \varphi $ and $ \varepsilon $. Dividing both sides by $ E\varphi_f\varepsilon_fC^O_f $ and using the definition of $ A_f $,
\[
A_f=\frac{\kappa_f+E\lambda_f}{E\,\varphi_f\,\varepsilon_f}.
\]
For the unconstrained firm, $A_u=\kappa_u/(E\varphi_u\varepsilon_u)$. Dividing the expression for $ A_f $ by that for $ A_u $, the factor $ E $ cancels:
\[
\frac{A_f}{A_u}
=\frac{\kappa_f+E\lambda_f}{E\,\varphi_f\,\varepsilon_f}\cdot\frac{E\,\varphi_u\,\varepsilon_u}{\kappa_u}
=\frac{\kappa_f+E\lambda_f}{\kappa_u}\cdot\frac{\varphi_u\,\varepsilon_u}{\varphi_f\,\varepsilon_f}.
\]
Since $ k_f=\kappa_f/E $ and $ k_u=\kappa_u/E $ with the same $ E $,
\[
\frac{\kappa_f+E\lambda_f}{\kappa_u}=\frac{E\,(k_f+\lambda_f)}{E\,k_u}=\frac{k_f+\lambda_f}{k_u}=\Theta_f ,
\]
so the ratio of marginal costs in dollars per FLOP equals $ \Theta_f $ as defined in Section \ref{sec:id_shadow}. Substituting gives \eqref{eq:shadowratio}. If $ \varphi_f=\varphi_u $ and $ \varepsilon_f=\varepsilon_u $, the last factor in \eqref{eq:shadowratio} equals one, and $ A_f/A_u=\Theta_f $.

For Remark \ref{rem:pricebound}, let the limit apply only to compute bought at $\kappa_f$. A firm that can add any quantity of compute at price $\kappa_f^{+}$ to its runs buys it while the marginal benefit of compute exceeds $\kappa_f^{+}$, so $\kappa_f+E\lambda_f\le\kappa_f^{+}$, with $\lambda_f$ the multiplier on the limited compute, and $\Theta_f\le\kappa_f^{+}/\kappa_u$. When the firm uses exactly its limit, $\Gamma_f=\kappa_f+E\lambda_f=\Theta_f\kappa_u$, which gives $\delta_f=(\kappa_f^{+}/\kappa_u)/\Theta_f$. If the hardware can train only whole runs, the firm compares total payoffs, and its marginal cost can exceed $\kappa_f^{+}$.\hfill$\square$

\section{A Numerical Example}\label{app:toy}

This section solves the game for three closed firms in one market at the stated illustrative parameters and checks each step of the existence argument. Designs are unrestricted, the loss follows the parametric fit of \citet{hoffmann2022}, $\beta_h=5.54$, and $\eta=0.53$, so that $\eta<\beta_ha=1.88$ and $\varepsilon=0.611\le1$: the conditions of Proposition \ref{prop:exist} hold. Serving cost is proportional to active parameters, the training price is $2\times10^{-18}$ dollars per FLOP, the outside option and the open fringe have value $B=1$, and potential spending is \$110 million. Firms 1 and 2 are unconstrained; firm 3's limit is 40\% of its compute in the equilibrium without limits.

The frontier of Lemma \ref{lem:frontier} holds exactly. Maximizing attractiveness numerically over designs at compute levels from $10^{22}$ to $10^{26}$ FLOP reproduces $K_fC^\varepsilon$ with a relative error of $6.2\times10^{-15}$. The parameter term accounts for 60.6\% of the loss, and models are trained on 469 to 1,143 tokens per parameter, far more than compute-optimal models, because serving costs push profit-maximizing designs toward data.

Table \ref{tab:toyeq} reports the equilibria. Without limits, the firms use 4.87, 3.26, and 2.58 $\times10^{24}$ FLOP, with shares of 0.28, 0.17, and 0.13 and Lerner indexes of 0.68 to 0.72. With firm 3 limited to 1.03 $\times10^{24}$ FLOP, its share falls to 0.079, its rivals raise their compute by 4\% to 7\%, and the unscaled consumer-surplus level, $\log(1/s_0)/\eta$, falls from 1.634 to 1.550. The limit binds, with $\Theta_3=1.59$.

\begin{table}[!htbp]
\footnotesize
\noindent\caption[Equilibria of the numerical example]{{\bf Equilibria of the numerical example.} Three closed firms, loss coefficients of the parametric fit of \citet{hoffmann2022}, $\beta_h=5.54$, $\eta=0.53$, training price $2\times10^{-18}$ dollars per FLOP. Firm 3's limit is 40\% of its compute without limits. $\Theta_f=(\kappa+\Lambda_f)/\kappa$, with $\Lambda_f=E\lambda_f$ in dollars per FLOP. Consumer surplus is reported as the unscaled level $\log(1/s_0)/\eta$, in log budget units.}\label{tab:toyeq}
\centering
\adjustbox{max width=\textwidth}{\begin{tabular}{lrrrrrr}\toprule
 & \multicolumn{3}{c}{No limit} & \multicolumn{3}{c}{Firm 3 limited}\\\cmidrule(lr){2-4}\cmidrule(lr){5-7}
 & Firm 1 & Firm 2 & Firm 3 & Firm 1 & Firm 2 & Firm 3\\\midrule
Compute ($10^{24}$ FLOP) & 4.87 & 3.26 & 2.58 & 5.09 & 3.48 & 1.03\\
Active parameters (billions) & 30.8 & 25.7 & 23.2 & 31.5 & 26.5 & 15.3\\
Tokens per parameter & 854 & 821 & 803 & 857 & 826 & 735\\
Share & 0.280 & 0.169 & 0.130 & 0.298 & 0.183 & 0.079\\
Lerner index & 0.724 & 0.694 & 0.684 & 0.729 & 0.698 & 0.672\\
Price per request (\$ $\times10^{-3}$) & 6.41 & 4.83 & 4.21 & 6.66 & 5.03 & 2.68\\
Payoff (\$ million) & 12.55 & 6.42 & 4.62 & 13.69 & 7.11 & 3.79\\
Shadow value $\Theta_f$ & 1.00 & 1.00 & 1.00 & 1.00 & 1.00 & 1.59\\
Outside share & \multicolumn{3}{c}{0.421} & \multicolumn{3}{c}{0.440}\\
Consumer-surplus level, $\log(1/s_0)/\eta$ & \multicolumn{3}{c}{1.634} & \multicolumn{3}{c}{1.550}\\
\bottomrule\end{tabular}}
\end{table}

We verify the equilibria in three ways. Best-response iteration from 30 random starting points reaches the same equilibrium in each game (largest relative difference in compute $3.6\times10^{-13}$). A search over a 400 by 400 design grid spanning two orders of magnitude on each side of the equilibrium, followed by local refinement, yields a largest observed relative payoff gain of at most $2.2\times10^{-14}$. Equilibrium prices satisfy each firm's profit-maximizing conditions. And every firm's payoff is concave in its own compute, with $\partial\log\Psi_f/\partial\log W_f$ between 0.43 and 0.84; with $\eta$ of 0.34 or 0.69, all 30 starts again reach the same equilibrium.

Table \ref{tab:toypolicy} illustrates Proposition \ref{prop:access}. A 50\% training subsidy for firm 3 leaves its design and every share unchanged, with a largest change in shares of $4.3\times10^{-15}$, and raises $\Lambda_3=E\lambda_3$, the multiplier in dollars per FLOP, by exactly half the training price. Doubling potential spending raises $\Lambda_3/\kappa$ from 0.59 to 1.49 and lowers firm 3's share from 0.079 to 0.061, because the unconstrained rivals expand. Doubling firm 3's limit raises its share to 0.116. An efficiency gain of $\tau^*=2.5$, the ratio of firm 3's unconstrained compute to its limit, reproduces the shares, consumer surplus, and rivals' compute of the equilibrium without limits to within $2.6\times10^{-13}$.

\begin{table}[!htbp]
\footnotesize
\noindent\caption[Policies in the numerical example]{{\bf Policies in the numerical example.} Each row re-solves the game. Under the subsidy, firm 3's training price is halved, so $\Lambda_3/\kappa$, with $\Lambda_3=E\lambda_3$ in dollars per FLOP, is measured against the original price. The unscaled consumer-surplus level, $\log(1/s_0)/\eta$ in log budget units, is reported for scenarios evaluated at the baseline market size.}\label{tab:toypolicy}
\centering
\adjustbox{max width=\textwidth}{\begin{tabular}{P{.26\textwidth}P{.1\textwidth}P{.13\textwidth}P{.08\textwidth}P{.17\textwidth}P{.14\textwidth}}\toprule
Experiment & Firm 3 share & Firm 3 compute ($10^{24}$) & $\Lambda_3/\kappa$ & Rivals' compute ($10^{24}$) & Consumer-surplus level, $\log(1/s_0)/\eta$\\\midrule
Firm 3 limited (baseline) & 0.079 & 1.03 & 0.59 & 5.09, 3.48 & 1.550\\
50\% training subsidy for firm 3 & 0.079 & 1.03 & 1.09 & 5.09, 3.48 & 1.550\\
Potential spending doubled & 0.061 & 1.03 & 1.49 & 11.46, 8.48 & \\
Firm 3's limit doubled & 0.116 & 2.07 & 0.12 & 4.94, 3.32 & 1.610\\
Efficiency gain $\tau^*=2.5$ & 0.130 & 1.03 & 1.50 & 4.87, 3.26 & 1.634\\
No limit (reference) & 0.130 & 2.58 & 0.00 & 4.87, 3.26 & 1.634\\
\bottomrule\end{tabular}}
\end{table}

Increasing returns illustrate the role of the concavity condition. Raising $\beta_h$ to 10.03 gives $\varepsilon=1.3$ (with appeal constants shifted to keep attractiveness at the baseline compute). With rivals at their baseline compute, firm 1's payoff is then convex in its compute between $1.1\times10^{23}$ and $1.9\times10^{24}$ FLOP, zero compute is a local maximum, and its best response jumps from $8.5\times10^{24}$ FLOP to exit when rivals' compute is about 4 times larger. This example has multiple pure-strategy equilibria: 30 random starts reach four equilibria that differ in which firms are active, and simultaneous best responses cycle between all three firms active at about $1.4\times10^{25}$ FLOP and none. The condition $\varepsilon\le1$ rules out such jumps.

\section{Additional Results}\label{app:extra}

\subsection{The Training Price}\label{app:ktr}

\begin{proposition}[Training price from unconstrained firms]\label{prop:ktr}
Given demand and technology parameters, potential-spending shares, and optimal compute for the measured market, for any unconstrained closed firm $f$ and product $j$ with compute $C_j$, \eqref{eq:firmfoc} gives $k_f=m_j\equiv\varepsilon\Psi_f(s_j^*/S_f^*)/C_j$. If firm-specific prices satisfy $k_f=k_{\tr}e^{\omega_f}$ with $E[\omega_f]=0$, the mean of $\log m_j$ across unconstrained firms identifies $\log k_{\tr}$.
\end{proposition}

\emph{Proof.} For an unconstrained firm, $\lambda_f=0$, and by Lemma \ref{lem:frontier}(ii) compute is divided in proportion to within-firm shares, so $k_fC_j=\varepsilon\Psi_fs_j^*/S_f^*$. With $k_f=k_{\tr}e^{\omega_f}$, $\log m_j=\log k_{\tr}+\omega_f$, and the sample mean of $\log m_j$ is consistent if $E[\omega_f]=0$.\hfill$\square$

Under Proposition \ref{prop:ktr}'s demand, technology, optimality, and market-coverage mapping, Table \ref{tab:ktrfinal} recovers effective training costs for the 3 U.S. closed runs with compute records and at least eight weeks of usage, evaluating marginal benefit at each product's average weekly flow over one year. The geometric mean is $\hat k_{\tr}=7.00\times10^{-30}$ per dollar of annual potential spending, with a standard error of 1.18 in logarithms. The own-share bound on $\Psi_f$ in the proof of Lemma \ref{lem:psi} gives $7.26\times10^{-30}$, about 4\% above the value using the full equilibrium derivative. The roughly 59-fold range summarizes heterogeneity in model-implied effective costs across these sampled runs. The policy analysis allows program-specific effective costs.

\subsection{Opening a Model}\label{app:open}

\begin{proposition}[Opening a model]\label{prop:open}
Fix all designs and let the developer of closed product $j$ release its weights. Then the outside share falls and consumer surplus rises. Each surviving closed firm's total share, Lerner index, and operating profit fall relative to its pre-release closed portfolio. The developer releases $j$ only if the adoption value $\varphi s_j^{\rm open}$ is at least its loss in operating profit.
\end{proposition}

\emph{Proof.} Let $w_j=e^{v_j}c_j^{-\eta}$. The function $H_\eta$ is strictly convex: with $u=1-S$ and $\Delta=u(1+\eta u)$, $H_\eta''/H_\eta=2\eta/(S\Delta)+\eta(1+\eta+2\eta u)/\Delta^2>0$. Because $H_\eta(0)=0$, its inverse is concave and subadditive, and $H_\eta(S)>S$ implies $H_\eta^{-1}(y)<y$. At any $s_0$, opening product $j$ changes the left side of the aggregate condition by $s_0w_j+H_\eta^{-1}\{(W_f-w_j)s_0\}-H_\eta^{-1}(W_fs_0)\ge s_0w_j-H_\eta^{-1}(w_js_0)>0$, so the root $s_0^*$ falls. Every rival share $S_g=H_\eta^{-1}(W_gs_0^*)$ then falls, as does firm $f$'s remaining share. Lerner indexes and operating profits increase with own share, and consumer surplus, $\eta^{-1}\log(1/s_0^*)$ in log units of potential spending, rises.\hfill$\square$

\subsection{Checks on the Shadow Value}\label{app:shadowchecks}

\begin{corollary}[Changes in the shadow value]\label{cor:shadowdid}
Index training runs by release cohort $t$, let $S_{ft}$ and $C_{ft}$ be the share and compute of firm $f$'s open runs of cohort $t$, let $S_{ft}^O$ be the share of all of firm $f$'s open models in the market in which they are sold, and let $A_{ft}=S_{ft}(1-S_{ft}^O/T_t)/C_{ft}$. In each comparison, suppose that firm $f$ values adoption of all its active open models at the common rate $\varphi_{ft}=\varphi_f\varphi_t$, that cohort compute is optimal for the measured expected adoption, that elasticities $\varepsilon_t$ are common within a cohort, and that the limit of reference firm $f'$ never binds. Define $\Theta_{ft}=(k_{ft}+\lambda_{ft})/k_{f't}$. Then for any two cohorts $t$ and $t'$,
\begin{equation}\label{eq:shadowdid}
 \log\frac{\Theta_{ft}}{\Theta_{ft'}}=\Bigl[\log A_{ft}-\log A_{f't}\Bigr]-\Bigl[\log A_{ft'}-\log A_{f't'}\Bigr].
\end{equation}
\end{corollary}

\emph{Proof.} Holding earlier designs fixed, Lemma \ref{lem:psi} gives the marginal benefit per unit of log cohort compute, normalized by market spending, as $\varphi_{ft}\varepsilon_tS_{ft}(1-S_{ft}^O/T_t)$: the common adoption value accounts for diversion from the firm's earlier open models. In cohort $t$, Proposition \ref{prop:shadow} therefore gives $\log A_{ft}-\log A_{f't}=\log\Theta_{ft}-\log(\varphi_f/\varphi_{f'})$, because $\varphi_t$ and $\varepsilon_t$ cancel. Differencing across cohorts removes $\varphi_f/\varphi_{f'}$.\hfill$\square$

\begin{remark}[Several markets]\label{rem:channels}
If a share $\omega_{mf}$ of firm $f$'s marginal benefit of compute comes from market $m$, and Proposition \ref{prop:shadow} is applied to market $m$ alone, the estimator recovers $\Theta_f\,(\omega_{mf}/\omega_{mu})\,\varphi_u\varepsilon_u/(\varphi_f\varepsilon_f)$, because the first-order condition sums marginal benefits over markets. This requires each firm's attractiveness in every market to rise with its compute at the same elasticity, for example when each market's attractiveness is a fixed multiple of the same $K_fC_f^{\varepsilon_f}$.
\end{remark}

Section \ref{supp:checks} reports download and cohort-timing diagnostics.

\subsection{Architecture and Measured Capability}\label{app:arch}

Lemma \ref{lem:frontier}(iii) has a direct counterpart in gateway data. Along the frontier, capability rises with $\log C+\theta\log r$. In a regression of capability on log compute and on the log ratio of total to active parameters, the second coefficient divided by the first therefore estimates $\theta$. Table \ref{tab:archcompute} reports this regression for the 70 products whose architectures are documented. The capability index is the one that API users see, and it is separate from the benchmark accuracy of disclosed base models that gives $\theta=0.66$ in Section \ref{sec:est_tech}.

The coefficient on log compute is 0.24 and the coefficient on log sparsity is 0.28. Developers choose their architectures, and several products often share one, so inference rests on the 15 developers in the sample. Across developers, a wild cluster bootstrap rejects a zero coefficient on sparsity with a $p$-value of 0.009, and the coefficient stays between 0.20 and 0.31 when any one developer is left out. The implied $\theta$ is 1.17, with an interval of 0.91 to 1.51. At given compute, Chinese models score 0.22 standard deviations higher than others (standard error 0.16), and the difference is $-0.01$ once sparsity is included.

Within developers the evidence is weaker. With developer effects the coefficient on sparsity is 0.20 with a $p$-value of 0.17, because few developers offer both dense and sparse models, and it rests mainly on Alibaba, without which it falls to 0.07. Separate estimates for Chinese and other developers have $p$-values of 0.09 and 0.28. The valuation in Section \ref{sec:cf_offset} does not use these estimates. At the exponents that they imply, 0.83 within developers and 1.17 across developers, the Chinese spending share without documented sparsity would be 12.6\% and 12.0\%, against 13.2\% at the exponent from disclosed training runs.

\subsection{Quadratic Capability Specification}\label{app:flexible}

The capability index can also be specified as a flexible function of $(\log N,\log D)$. On the 50 dense runs, the quadratic and loss-based indexes have in-sample root mean squared errors of 3.67 and 4.23 MMLU points and leave-one-out errors of 4.46 and 4.42, respectively. They satisfy the sign condition implied by the design-mix condition at 48\% and 68\% of these runs, respectively.

\subsection{Additional Policy Scenarios}\label{app:scenarios}

\paragraph{Support at every premium and specification.} Table \ref{tab:premiumsens} extends Table \ref{tab:sens} to all values of $\delta_f$. In every specification the subsidy has no effect from $\delta_f=2$ upward, and the efficiency gain raises the Chinese share at least as much as the subsidy at each $\delta_f$. When potential spending doubles, the Chinese share falls in every specification if constrained programs cannot exceed their limits, and it rises in every specification if they already buy at the margin. We also solve the market on a grid of subsidy rates from 10\% to 70\% and values of $\delta_f$ from 1.25 to 3 in each specification. The share and consumer surplus at rate $\sigma$ equal those at $\delta_f=1$ and the rescaled rate of Proposition \ref{prop:premium}(ii) to within 0.0001 percentage points, and the efficiency gain $\tau=1/(1-\sigma)$ never yields less than the subsidy.

\paragraph{Combinations of policies.} Table \ref{tab:policycombo} extends the subsidy to all Chinese programs. If the limits cannot be exceeded, the Chinese spending share rises to 23.6\%, entirely through Alibaba, which we classify as unconstrained and whose compute increases 6.7-fold. Once Alibaba is also constrained, all programs' compute remains unchanged and the share stays at 19.8\%. If all programs buy at the margin, the subsidy raises the share to 43.2\%. Doubling the limits and extending the subsidy to all programs raises the share to 30.9\%.

\begin{figure}
\centering
\includegraphics[width=.75\textwidth]{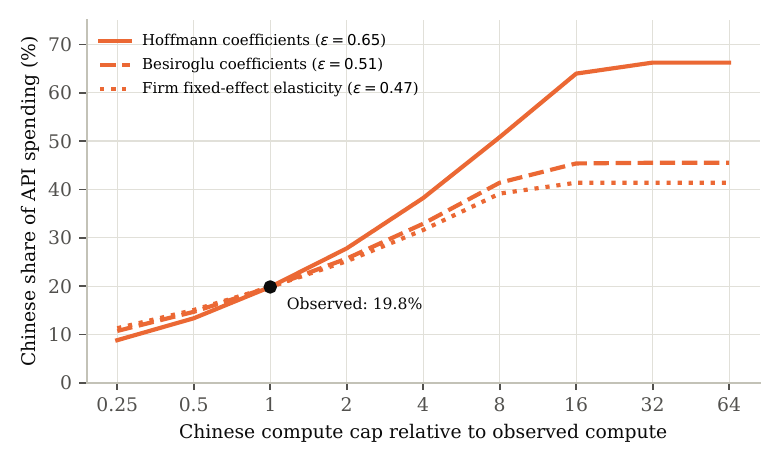}
\caption[Chinese spending share under compute limits]{{\bf Chinese spending share under compute limits.} Equilibrium Chinese share of API spending as the limit changes, for three compute elasticities. Each line flattens once developers reach their unconstrained compute.}\label{fig:cfshare}
\end{figure}

\paragraph{Removing the limits.} If every calibrated Chinese limit is removed and constrained programs can buy any quantity at the reference price, the Chinese spending share is 66.2\% and the token share 57.1\%. Consumer surplus rises by 74.3 log points, or \$1.50 billion to first order, U.S. API profit falls by \$0.29 billion, and Chinese API profit rises by \$0.14 billion (Figure \ref{fig:cfshare}). Each program's compute rises until $\varepsilon\,\mathrm{MB}_f/C_f$ falls by the factor $\Theta_f$. This scenario is sensitive to the calibrated wedge and compute elasticity (Table \ref{tab:sensextra}). With a uniform $\Theta$ of 3.3, the median H20 price ratio when the contract and on-demand benchmarks are pooled, the Chinese share is 62\% and the geometric mean unconstrained-compute multiple of the open programs of DeepSeek, Kimi, and Zhipu is 12.4. With $\Theta$ of 1.5 or 2, the share is 33\% or 43\% and this summary multiple is 2.6 or 4.8. At the lower end of the developer-level interval for $\Theta$ there is no wedge to remove. Across compute elasticities, the share ranges from 30\% with tokens fixed to 79\% at the cross-sectional elasticity.

\paragraph{The efficiency gain that offsets the limits.} By Proposition \ref{prop:access}(iii), simultaneous removal of the calibrated Chinese limits gives uncapped compute multiples of 16.0 for DeepSeek's open program, 30.7 for Kimi's open program, 14.8 for Zhipu's open program, 16.1 for MiniMax's open program, and 14.0 for Xiaomi's closed program (Table \ref{tab:cfoffset}, panel A). These are five displayed programs from the calibrated constrained set, and other constrained Chinese programs remain part of the joint counterfactual. If only one of the four open programs were offset, the required multiples would be 28 for DeepSeek, 45 for Kimi, 24 for Zhipu, and 27 for MiniMax. The five joint-removal efficiency equivalents correspond to 30 to 40 months of algorithmic progress at the halving time estimated by \citet{ho2024algorithmic}. For the open portfolios of DeepSeek, Kimi, and Zhipu, documented architectures account for 24\% to 41\% of the composite compute-equivalent factor $\rho_f\tau_f^*$ in logarithms. MiniMax's open program and Xiaomi's closed program have documented coverage of 0.264\% and 0.767\%, respectively, so their documented portfolio factors remain close to one. Panel B separately reports architecture factors of 6.7 to 9.5 and log shares of about 40\% to 42\% for four individual documented flagship models, whose ratios describe their own architectures.

\paragraph{Open weights.} Opening a model transfers surplus from its developer to users and lowers rivals' margins (Proposition \ref{prop:open}), so its private benefit must come from adoption. At observed designs, closing all Chinese open models lowers the Chinese token share from 42.6\% to 21.9\% and the spending share from 19.8\% to 15.3\% while raising Chinese API profit by \$0.059 billion a year. Dividing this joint-counterfactual profit gain by baseline spending on those models gives 0.44 dollars per dollar, a collective break-even benchmark for this fixed-design joint closure. Reoptimizing training compute under joint closure gives a spending share of 14.4\% (Tables \ref{tab:cfopen} and \ref{tab:sensextra}). Open weights also insulate developers from limits on their own serving capacity. If first-party inference in China cost 50\% more, the Chinese spending share would fall by 5\% of its level with open weights and by 15\% if all Chinese models were closed, holding release decisions fixed.

\clearpage
\section{Data Construction}\label{app:data}

Table \ref{tab:datasources} lists the sources. This section describes how they are combined.

\paragraph{Usage panel.} We retrieve OpenRouter rankings from the Internet Archive and extract model-level requests and tokens over seven-day windows. We retain one platform-wide ranking per week with at least 150 paid standard API products before matching to Artificial Analysis, yielding 46 observed weeks within the 69 calendar weeks from January 2025 to April 2026. Embedding models are excluded. Model identifiers retain their date and version suffixes. For the same model version, usage on the standard route and the corresponding \texttt{:beta} service route is combined before calculating daily averages. Products are matched to Artificial Analysis records by their identifiers, first with and then without size information. For weeks without a new AA snapshot, we retain the most recent capability value for at most eight weeks.

\paragraph{Reported-spending comparison.} The comparison uses 1,843 product-week observations from 19 comparable weekly rankings ending between January 5 and August 17, 2025. The median weekly reported-to-list spending ratio is 0.576, and the correlation between log product spending shares under the reported and list-price measures is 0.967.

\paragraph{Training runs and compute.} For the 50 dense runs, we record parameters, tokens, and base-model accuracy from technical reports and model cards. The 10 sparse runs add total and active parameters, each checked against its technical report. We link products by hand to their corresponding Epoch AI training runs and link fine-tuned or reasoning variants to the base run. The full capability regression uses 1,596 product-weeks for 77 APIs, while commercial scarcity uses 1,275 record-weeks for 60 Chinese and U.S. open-weight named records or base proxies (37 Chinese, 23 U.S.). The sample ledger records shared pretraining bases, cumulative training stages, $6ND$ proxies, confidence labels, and model lineage for the linked records.

\paragraph{Downloads.} For every developer of an open-weight run, we retrieved the public Hugging Face model listing with all-time and 30-day downloads. A repository is assigned to the run whose normalized name is the longest prefix of the repository's name, excluding distilled models and repositories created more than 120 days before the run.

\paragraph{Compute prices.} Quotes in China are in yuan per eight-GPU server per month. We convert them assuming eight GPUs per server, 720 hours per month, and 7.15 yuan per dollar, and compute prices per training FLOP with dense BF16 peak throughput: 989 TFLOPS for H100, H800, and H200; 312 for A100; 148 for H20; and 780 for Ascend 910C. The H100 and H20 throughputs follow \citet{nvidia2023h100} and \citet{shilov2023h20}, respectively. U.S. benchmarks are one-year H100 contract prices, interpolated between published values, and Silicon Data's daily index.

\begin{table}[!htbp]
\small
\noindent\caption[Market data sources]{{\bf Market data sources.} Coverage and use of each public source.}\label{tab:datasources}
\centering
\adjustbox{max width=\textwidth}{\begin{tabular}{P{.27\textwidth}P{.42\textwidth}P{.24\textwidth}}\toprule
Source & Coverage & Used for\\\midrule
OpenRouter rankings (Internet Archive) & 46 observed weekly rankings, Jan 2025 to Apr 2026; requests and tokens by model & Demand shares, shadow-value measurement and policy calibration; Sections \ref{sec:est_demand}, \ref{sec:shadow} and \ref{sec:cf}\\
Artificial Analysis & Weekly capability index, list prices, context, release date, open-weight and reasoning flags & Capability and price, Sections \ref{sec:est_demand} to \ref{sec:est_tech}\\
OpenRouter endpoints API & 1,384 endpoints, 336 models, 80 providers & Serving cost, Section \ref{sec:est_costs}\\
Disclosed training runs & 50 dense and 10 sparse runs: parameters, tokens, base-model MMLU & Capability bridge, Section \ref{sec:est_tech}\\
Epoch AI records and documented pretraining bases & 66 named records/base proxies linked by hand to 77 products & Compute, Sections \ref{sec:est_tech}, \ref{sec:est_costs}, \ref{sec:shadow}\\
Compute rental quotes & SMM compute reports, financial press, Silicon Data, computingpower.org; Oct 2025 to Oct 2026 & Price bound on the shadow value, Section \ref{sec:shadow}\\
Hugging Face model listings & 220 open-weight runs, all-time and 30-day downloads & Second adoption channel, Section \ref{sec:shadow}\\
\bottomrule\end{tabular}}
\end{table}

\clearpage

\section{Additional Tables and Figures}\label{app:tables}
\begin{table}[!htbp]
\small
\noindent\caption[Capability bridge under three sets of loss coefficients]{{\bf Capability bridge under three sets of loss coefficients.} $\ell=A_\ell(Nr^\theta)^{-a}+B_\ell D^{-b}$ on 50 dense and 10 sparse runs. $\theta$ is chosen by least squares, with a 90\% bootstrap interval. RMSE is in MMLU percentage points. ``Without sparsity'' sets $\theta=0$. $\varepsilon$ uses $\eta=0.431$, $\beta_x=1.70$, $\zeta_1=1.46$ and Lemma \ref{lem:frontier}; the elasticity standard error uses joint demand covariance with the bridge fixed. The first column uses the parametric loss fit of \citet{hoffmann2022}; the replication column uses the main estimates of \citet{besiroglu2024chinchilla}, and the last column their estimates with five outlying runs kept (Table 3 of their second version).}\label{tab:bridgefinal}
\centering
\adjustbox{max width=\textwidth}{\begin{tabular}{lccc}\toprule
& Hoffmann et al. & Replication & Outliers kept\\\midrule
$(A_\ell,B_\ell)$ & (406.4, 410.7) & (482.0, 2,085.4) & (463.3, 12,530.0)\\
$(a,b)$ & (0.340, 0.280) & (0.348, 0.366) & (0.345, 0.452)\\
$\theta$ (90\% interval) & 0.66 (0.44 to 0.90) & 0.85 (0.60 to 1.00) & 1.00 (0.72 to 1.00)\\
$\psi_0$ & $-$2.43 & $-$2.26 & $-$2.03\\
$\psi_1$ (s.e.) & 2.22 (0.12) & 1.64 (0.10) & 1.37 (0.09)\\
RMSE, all runs & 4.31 & 6.01 & 7.26\\
Leave-one-out RMSE & 4.45 & 6.18 & 7.45\\
RMSE, sparse runs & 4.66 & 5.48 & 6.14\\
RMSE, sparse runs without sparsity & 11.16 & 14.34 & 16.19\\
Share of runs with $\partial h/\partial\log N>\partial h/\partial\log D$ & 0.67 & 0.93 & 0.95\\
$\gamma$, $\chi$ & 0.154, 0.452 & 0.178, 0.513 & 0.196, 0.567\\
$\beta_h$ & 5.53 & 4.09 & 3.41\\
$\varepsilon$ & 0.65 & 0.51 & 0.42\\
\bottomrule\end{tabular}}
\end{table}

\clearpage
\begin{table}
\small
\noindent\caption[Predicted and disclosed designs]{{\bf Predicted and disclosed designs.} $N$ is active parameters in billions and $D$ tokens in trillions. Predictions use only each run's compute and total-to-active ratio, with Lemma \ref{lem:frontier} at the calibrated $\eta/\beta_h$ and estimated $\theta$ of each coefficient set. The capability bridge uses reported model sizes and token counts. For Llama 3.3-70B, the recorded compute proxy is $6.9\times10^{24}$ FLOP, and $6ND$ calculated from the reported counts is $6.3\times10^{24}$ FLOP. The sample is the disclosed flagship runs with Epoch compute records.}\label{tab:designfit}
\centering
\adjustbox{max width=\textwidth}{\begin{tabular}{lcrrrrrr}\toprule
& & \multicolumn{2}{c}{Disclosed} & \multicolumn{2}{c}{Hoffmann et al.} & \multicolumn{2}{c}{Replication}\\\cmidrule(lr){3-4}\cmidrule(lr){5-6}\cmidrule(lr){7-8}
Run & Compute (FLOP) & $N$ & $D$ & $N$ & $D$ & $N$ & $D$\\\midrule
DeepSeek-V3 & $3.3\times10^{24}$ & 37 & 14.8 & 11.0 & 49.8 & 22.3 & 24.6\\
Kimi K2 & $3.0\times10^{24}$ & 32 & 15.5 & 8.5 & 58.1 & 16.6 & 29.9\\
GLM-4.5 & $4.4\times10^{24}$ & 32 & 23.1 & 15.0 & 49.0 & 31.9 & 23.1\\
Qwen3-235B & $4.8\times10^{24}$ & 22 & 36 & 15.8 & 50.3 & 33.6 & 23.6\\
Llama 4 Maverick & $2.2\times10^{24}$ & 17 & 22 & 8.5 & 44.2 & 16.4 & 22.7\\
Llama 3.1-405B & $3.8\times10^{25}$ & 405 & 15.6 & 94.3 & 67.1 & 261.6 & 24.2\\
Llama 3.3-70B & $6.9\times10^{24}$ & 70 & 15 & 43.6 & 26.3 & 108.8 & 10.5\\
\midrule
Root-mean-square log error &  &  &  & 0.98 & 0.99 & 0.42 & 0.41\\
\bottomrule\end{tabular}}
\end{table}

\clearpage
\begin{table}
\footnotesize
\noindent\caption[Compute, capability and spending]{{\bf Compute, capability and spending.} The dependent variable in columns (1) to (6) is capability $x_{jt}$, and in columns (7) to (8) the log spending share. All columns have week effects and the reasoning flag; (7) to (8) also control for log age. Standard errors, clustered by model, are in parentheses. Log sparsity is the log ratio of total to active parameters, known for 70 products. Columns (4) to (6) share the same 1,427 product-weeks and underlie Table \ref{tab:archcompute}; columns (1) to (3) and (7) to (8) use 1,596 product-weeks for 77 products.}\label{tab:computereg}
\centering
\adjustbox{max width=\textwidth}{\begin{tabular}{lcccccccc}\toprule
& (1) & (2) & (3) & (4) & (5) & (6) & (7) & (8)\\\midrule
Log compute & 0.28 (0.04) & 0.21 (0.04) & 0.25 (0.03) & 0.26 (0.03) & 0.24 (0.03) & 0.25 (0.02) & 0.72 (0.19) & 0.47 (0.24)\\
Log sparsity &  &  &  &  & 0.28 (0.03) & 0.20 (0.04) &  & \\
Release month & 0.071 (0.012) & 0.069 (0.010) & 0.078 (0.006) & 0.091 (0.013) & 0.065 (0.009) & 0.071 (0.012) & 0.142 (0.066) & 0.184 (0.053)\\
China &  & 0.33 (0.14) &  & 0.22 (0.16) & -0.01 (0.10) &  &  & \\
Open weights control & & Yes & & Yes & Yes & & & \\
Firm effects & & & Yes & & & Yes & & Yes\\
Observations & 1,596 & 1,596 & 1,596 & 1,427 & 1,427 & 1,427 & 1,596 & 1,596\\
Products & 77 & 77 & 77 & 70 & 70 & 70 & 77 & 77\\
\bottomrule\end{tabular}}
\end{table}

\clearpage
\begin{table}
\small
\noindent\caption[Sparsity as a substitute for compute]{{\bf Sparsity as a substitute for compute.} The dependent variable is capability $x_{jt}$. Log sparsity is the log ratio of total to active parameters. All columns have week effects and control for release month and reasoning status, and all except column (3) control for open weights. Standard errors clustered by product are in parentheses. The implied $\theta$ is the coefficient on log sparsity divided by that on log compute, with a 90\% Fieller interval clustered by developer. The last row of estimates reports the $p$-value of a restricted wild cluster bootstrap by developer, with Webb weights, for a zero coefficient on log sparsity. Columns (4) and (5) split the sample by the origin of the developer.}\label{tab:archcompute}
\centering
\adjustbox{max width=\textwidth}{\begin{tabular}{lccccc}\toprule
& \multicolumn{3}{c}{All developers} & Chinese & Other\\\cmidrule(lr){2-4}
& (1) & (2) & (3) & (4) & (5)\\\midrule
Log compute & 0.26 (0.03) & 0.24 (0.03) & 0.25 (0.02) & 0.34 (0.05) & 0.21 (0.03)\\
Log sparsity &  & 0.28 (0.03) & 0.20 (0.04) & 0.32 (0.03) & 0.19 (0.05)\\
China & 0.22 (0.16) & $-$0.01 (0.10) &  &  & \\\midrule
Implied $\theta$ & & 1.17 & 0.83 & 0.96 & 0.94\\
\quad 90\% interval, by developer & & 0.91 to 1.51 & 0.48 to 1.14 & 0.88 to 1.06 & 0.37 to 1.63\\
\quad $p$-value for no effect of sparsity, by developer & & 0.009 & 0.17 & 0.09 & 0.28\\\midrule
Developer effects & & & Yes & & \\
Observations & 1,427 & 1,427 & 1,427 & 742 & 685\\
Products & 70 & 70 & 70 & 42 & 28\\
Developers & 15 & 15 & 15 & 6 & 9\\
\bottomrule\end{tabular}}
\end{table}

\paragraph{Descriptive compute equivalent.} In column (2) of Table \ref{tab:computereg}, $\exp(\hat b_{\rm CN}/\hat b_{\log C})=4.68$, with an approximate 90\% delta-method interval [1.33, 16.44] using the joint model-clustered covariance. The comparison uses non-Chinese products, predominantly U.S. products. The factor is a descriptive compute equivalent of the conditional capability association; it aggregates the architectural, data, and post-training differences captured by the country coefficient. Its interval conditions on recorded compute. On the common architecture-observable sample, the corresponding conversion is 2.28 [0.82, 6.36] without log sparsity and 0.95 [0.48, 1.88] with it. The country coefficient is 0.329 in the full sample and $-0.013$ in the architecture-controlled common sample. For the portfolio architecture accounting, each unit $f$ is a developer-by-openness program. Let $\omega_{jf}$ be product $j$'s share of that program's spending over the last eight retained rankings (ISO weeks 2026-W09 and 2026-W11 to 2026-W17). Set $A_j=r_j^\theta$ for documented architectures and $A_j=1$ for products whose architecture contribution is held fixed. The fixed-calibration accounting uses
\[
 \rho_f=\left\{\sum_{j\in\mathcal J_f}\omega_{jf}A_j^{-(\varepsilon+\eta\chi)}\right\}^{-1/(\varepsilon+\eta\chi)}.
\]
Table \ref{tab:cfoffset}, panel C, reports the resulting portfolio factors, their documented-spending coverage, and $100\log\rho_f/\log(\rho_f\tau_f^*)$. This is architecture's share of the composite factor $\rho_f\tau_f^*$ in log units. Panel B instead applies the same log-share formula to one documented flagship's $r^\theta$.

\clearpage
\begin{table}
\footnotesize
\noindent\caption[The training price from U.S. closed runs]{{\bf The training price from U.S. closed runs.} $m_m$ is the marginal operating value per FLOP of Proposition \ref{prop:ktr}, in units of annual potential spending. The own-share bound replaces $\Psi_f$ by $(1+\eta)S_f/\{1+\eta(1-S_f)\}^2$ from the proof of Lemma \ref{lem:psi}. A run's products are summed. GPT-5 includes its chat variant and Grok 3 its beta.}\label{tab:ktrfinal}
\centering
\adjustbox{max width=\textwidth}{\begin{tabular}{lllccccc}\toprule
Run & Firm & Epoch confidence & Compute (FLOP) & Weeks & $\overline{\Psi_fs_m/S_f}\,\varepsilon$ & $m_m$ & Own-share bound\\\midrule
GPT-4 (Jun 2023) & OpenAI & Likely & $2.10\times10^{25}$ & 35 & $1.20\times10^{-4}$ & $5.72\times10^{-30}$ & $6.00\times10^{-30}$\\
GPT-5 & OpenAI & Speculative & $6.60\times10^{25}$ & 28 & $3.90\times10^{-3}$ & $5.92\times10^{-29}$ & $6.22\times10^{-29}$\\
Grok 3 & xAI & Likely & $3.50\times10^{26}$ & 35 & $3.54\times10^{-4}$ & $1.01\times10^{-30}$ & $1.03\times10^{-30}$\\
\midrule
\multicolumn{6}{l}{Geometric mean, $\hat k_{\tr}$} & $7.00\times10^{-30}$ & $7.26\times10^{-30}$\\
\multicolumn{6}{l}{Standard error of $\log\hat k_{\tr}$} & 1.18 & \\
\multicolumn{6}{l}{Through-origin OLS} & $3.02\times10^{-30}$ & \\
\multicolumn{6}{l}{\quad $\eta=0.431$} & $7.00\times10^{-30}$ & \\
\multicolumn{6}{l}{\quad $\eta=0.493$} & $6.71\times10^{-30}$ & \\
\multicolumn{6}{l}{\quad $\iota=0.25$} & $3.55\times10^{-30}$ & \\
\multicolumn{6}{l}{\quad $\iota=0.75$} & $1.03\times10^{-29}$ & \\
\multicolumn{6}{l}{\quad First 26 weeks of each run} & $7.88\times10^{-30}$ & \\
\multicolumn{6}{l}{\quad No speculative records (2 runs)} & $2.41\times10^{-30}$ & \\
\bottomrule\end{tabular}}
\end{table}

\clearpage
\begin{table}
\small
\noindent\caption[The shadow value of compute]{{\bf The shadow value of compute.} Equation \eqref{eq:shadowreg} on open-weight runs of Chinese and U.S. developers, with week effects and log age. Standard errors and intervals in panel A are clustered by training record. Panel B clusters by developer. Its columns report conventional clustered standard errors with $t$ critical values at the number of developers minus one, the bias-reduced estimator with Satterthwaite degrees of freedom, and the restricted wild cluster bootstrap with Webb weights and 99,999 draws, inverted to obtain an interval. The bootstrap and permutation $p$-values test $\Theta=1$ and are two-sided. The permutation test uses every assignment of the Chinese label to five developers. The last column gives the range of $\hat\Theta$ when one developer is left out. $\hat\Theta$ estimates $\Theta_f=(k_f+\lambda_f)/k_u$ under Proposition \ref{prop:shadow}, with U.S. open-weight developers as the reference. Firm-level ratios compare spending per FLOP in the last eight weeks with U.S. open-weight runs released from December 2024.}\label{tab:shadow}
\centering
\textbf{Panel A. Estimates and record-level intervals}\par
\adjustbox{max width=\textwidth}{\begin{tabular}{lcccccc}\toprule
Sample & $\hat\Theta$ & 90\% interval & $\log\hat\Theta$ (s.e.) & Observations & Chinese runs & U.S. runs\\\midrule
All open-weight runs & 3.77 & 1.49 to 9.55 & 1.33 (0.56) & 1,275 & 37 & 23\\
Released from December 2024 & 2.77 & 1.04 to 7.35 & 1.02 (0.59) & 948 & 34 & 13\\
Excluding Meta & 5.79 & 1.83 to 18.24 & 1.76 (0.70) & 945 & 37 & 15\\
Excluding speculative records & 3.77 & 1.49 to 9.55 & 1.33 (0.56) & 1,275 & 37 & 23\\
\midrule
Firm-level, last eight weeks & \multicolumn{6}{l}{Kimi 4.94, Zhipu 3.71, DeepSeek 3.77, Xiaomi 3.77 (pooled), Alibaba 0.93}\\
Closed check, against $\hat k_{\tr}$ & \multicolumn{6}{l}{MiMo-V2.5-Pro 13.23 (one week), Qwen3-Max 0.77}\\
\bottomrule\end{tabular}}
\par\vspace{.5\baselineskip}
\textbf{Panel B. Developer-level inference, 90\% intervals}\par
\adjustbox{max width=\textwidth}{\begin{tabular}{lcccccccc}\toprule
Sample & $\hat\Theta$ & \shortstack{Developers\\(China, U.S.)} & \shortstack{Clustered,\\$t$ interval} & \shortstack{Bias-reduced,\\Satterthwaite} & \shortstack{Wild cluster\\bootstrap} & \shortstack{Bootstrap\\$p$-value} & \shortstack{Permutation\\$p$-value} & \shortstack{One developer\\left out}\\\midrule
All open-weight runs & 3.77 & 5, 8 & 1.13 to 12.6 & 0.87 to 16.4 & 0.72 to 25.4 & 0.16 & 0.12 & 2.44 to 5.79\\
Released from December 2024 & 2.77 & 5, 7 & 0.79 to 9.73 & 0.62 to 12.3 & 0.74 to 18.9 & 0.20 & 0.17 & 1.70 to 4.65\\
Excluding Meta & 5.79 & 5, 7 & 1.06 to 31.5 & 0.72 to 46.5 & 0.82 to 42.8 & 0.14 & 0.10 & 3.27 to 14.0\\
\bottomrule\end{tabular}}
\end{table}

\clearpage
\begin{table}
\footnotesize
\noindent\caption[The shadow value: a second channel and export-control timing]{{\bf The shadow value: a second channel and export-control timing.} The download estimates in panels A and B use public Hugging Face listings for 220 open-weight language-model runs with Epoch compute records. Regressions include release half-year effects and log compute, and include other-country interactions in panel B. Standard errors are clustered by developer. Panel B's regimes assign runs by release date, with three months for training; Chinese runs in the sample begin in 2023. Rows labeled ``change'' are the China $\times$ post-October-2023 coefficient in a pooled regression. Panel C repeats Table \ref{tab:shadow}'s regression with separate China coefficients by release period, using the 1,274 record-weeks with known release dates; one missing-date record-week is excluded only here.}\label{tab:shadowtiming}
\centering
\adjustbox{max width=\textwidth}{\begin{tabular}{P{.42\textwidth}ccccc}\toprule
& Estimate & Std.\ error & $\exp(\cdot)$ & Chinese runs & U.S. runs\\\midrule
\multicolumn{6}{l}{\emph{A. China and U.S. difference in log adoption per FLOP}}\\
Gateway spending (Table \ref{tab:shadow}) & 1.33 & 0.56 & 3.77 & 37 & 23\\
Downloads, all time & 0.50 & 1.20 & 1.64 & 104 & 66\\
Downloads, last 30 days & 1.04 & 1.16 & 2.83 & 104 & 66\\
\midrule\multicolumn{6}{l}{\emph{B. Downloads by export-control regime of the release date}}\\
China $\times$ Oct 2022 rule (Jan 2023 to Jan 2024) & 0.50 & 0.81 & & 12 & 8\\
China $\times$ Oct 2023 rule (Feb 2024 to Feb 2025) & 0.74 & 0.64 & & 41 & 29\\
China $\times$ Dec 2024 rule (Mar to Jul 2025) & 0.10 & 0.50 & & 24 & 18\\
China $\times$ H20 licensing (from Aug 2025) & $-$1.12 & 0.99 & & 27 & 8\\
Change after the Oct 2023 rule, China: all runs & $-$0.03 & 1.14 & & 104 & 66\\
Change after the Oct 2023 rule, China: without Alibaba & $-$1.91 & 0.97 & & 59 & 66\\
Change after the Oct 2023 rule, China: without Meta & $-$0.08 & 1.17 & & 104 & 58\\
Change after the Oct 2023 rule, China: runs above $10^{23}$ FLOP & 0.58 & 1.17 & & 87 & 44\\
Change after the Oct 2023 rule, other countries (placebo) & 0.06 & 0.83 & & & \\
\midrule\multicolumn{6}{l}{\emph{C. Gateway spending by release period}}\\
China $\times$ Released before March 2025 & 1.19 & 1.27 & 3.29 & 5 & 12\\
China $\times$ March to July 2025 & 0.86 & 0.69 & 2.37 & 17 & 4\\
China $\times$ From August 2025 & 1.09 & 1.15 & 2.98 & 15 & 7\\
\bottomrule\end{tabular}}
\end{table}

\clearpage
\begin{table}
\footnotesize
\noindent\caption[Rental prices of compute in China relative to the United States]{{\bf Rental prices of compute in China relative to the United States.} Quotes are yuan per eight-GPU server per month (k = thousand), converted at eight GPUs $\times$ 720 hours and 7.15 yuan per dollar. PFLOP-hours use dense BF16 peak throughput: 989 TFLOPS for H100, H800 and H200, 312 for A100, 148 for H20, and 780 for Ascend 910C. The H100 and H20 throughputs follow \citet{nvidia2023h100} and \citet{shilov2023h20}, respectively. Ratios divide by the U.S. H100 price per PFLOP-hour on the same date: one-year contracts (\$1.70 per GPU-hour in October 2025, \$2.35 in March 2026, and \$2.00 to \$2.40 in August 2026, interpolated and held at the last value afterward) or Silicon Data's on-demand index. The ratios use same-date prices while retaining each quote's reported contract term. Sources: SMM weekly and daily compute reports; Cailian Press; Sina Finance; Silicon Data; computingpower.org.}\label{tab:computeprices}
\centering
\adjustbox{max width=\textwidth}{\begin{tabular}{llP{.3\textwidth}cccc}\toprule
Date & Hardware & Quote & \$ per GPU-hour & \$ per PFLOP-hour & Ratio, contract & Ratio, on-demand\\\midrule
2025-10-15 & H100 & 40 to 50k, low point, unstated term & 1.09 & 1.10 & 0.64 & 0.52\\
2026-02-10 & H100 & 50k, before Spring Festival & 1.21 & 1.23 & 0.55 & 0.53\\
2026-02-10 & H200 & 60 to 64k, before Spring Festival & 1.51 & 1.52 & 0.68 & 0.66\\
2026-04-16 & H100 & 80 to 90k, current, includes cabinet & 2.06 & 2.09 & 0.89 & 0.85\\
2026-05-20 & H100 & 67 to 68k, current & 1.64 & 1.66 & 0.72 & 0.66\\
2026-05-20 & H800 & 63 to 64k, current & 1.54 & 1.56 & 0.67 & 0.62\\
2026-05-20 & H200 & 80k, current & 1.94 & 1.96 & 0.85 & 0.78\\
2026-05-20 & H20 & 40k, current, 141G & 0.97 & 6.56 & 2.83 & 2.60\\
2026-07-10 & H100 & 75 to 80k, monthly & 1.88 & 1.90 & 0.84 & 0.72\\
2026-07-10 & H100 & 76k, one year & 1.85 & 1.87 & 0.82 & 0.71\\
2026-07-10 & A100 & 38k, 80G, quasi-spot & 0.92 & 2.96 & 1.30 & 1.12\\
2026-09-24 & H100 & 78 to 87k, monthly index & 2.00 & 2.03 & 0.91 & 0.72\\
2026-09-24 & A100 & 35 to 40k, 80G, monthly index & 0.91 & 2.92 & 1.31 & 1.04\\
2026-09-24 & H200 & 120 to 125k, SXM, five-year fixed & 2.97 & 3.01 & 1.35 & 1.07\\
2026-09-24 & H200 & 135 to 143k, SXM, three-year fixed & 3.38 & 3.41 & 1.53 & 1.21\\
2026-09-24 & 910C & 65k, online & 1.58 & 2.02 & 0.91 & 0.72\\
2026-10-12 & H100 & 87 to 88k, one-year minimum, bid & 2.12 & 2.15 & 0.97 & 0.75\\
2026-10-12 & H20 & 41 to 46k, 96G, annual and presale & 1.06 & 7.14 & 3.21 & 2.49\\
2026-10-12 & H20 & 59k, 141G, one year & 1.43 & 9.68 & 4.35 & 3.38\\
2026-10-26 & H20 & 59k, 141G, two-year fixed & 1.43 & 9.68 & 4.35 & 3.31\\
\bottomrule\end{tabular}}
\end{table}

\clearpage
\begin{table}[!htbp]
\footnotesize
\noindent\caption[Compute-equivalent adaptation and architecture contributions]{\footnotesize {\bf Compute-equivalent adaptation required to offset calibrated limits and architecture contributions.} Panel A reports the uncapped compute multiple $\tau_f^*$ (Proposition \ref{prop:offset}) for five displayed programs: the open programs of DeepSeek, Kimi, Zhipu and MiniMax, and Xiaomi's closed program. The counterfactual removes the calibrated Chinese limits jointly, including those of other Chinese programs. The calibration treats Chinese programs with $\Theta_f>1$ as constrained and classifies Alibaba as unconstrained. MiniMax and Xiaomi use the pooled $\Theta$; $\Theta$ is rounded in the table. Months use an 8-month halving time from \citet{ho2024algorithmic} or in-market halving times $\log(2)b_C/b_t$ from the baseline capability regression and its log-sparsity extension on the architecture-observable sample, with $(b_C,b_t)=(0.275809,0.071207)$ and $(0.237525,0.064566)$, respectively; $b_C$ and $b_t$ are the log-compute and release-month coefficients. These are descriptive conversions of conditional regression associations. Panel B uses the calibrated $\theta=0.655$ (reported as 0.66 after rounding) and independent architecture disclosures for the named flagships, with nominal counts for Kimi-K2.5 and 744 billion total and 40 billion active parameters for GLM-5. Panel C uses the observed program portfolios and spending weights defined after Table \ref{tab:computereg}; undocumented architecture contributions remain fixed. Its near-one $\rho_f$ values retain five decimals. Log shares use full-precision inputs before rounding. Panel B's flagship shares and panel C's portfolio shares describe different populations.}\label{tab:cfoffset}
\centering
\textbf{Panel A. Unconstrained compute equivalents}\par
\adjustbox{max width=\textwidth}{\begin{tabular}{lccccc}\toprule
Program & $\Theta_f$ & $\tau_f^*$ & \multicolumn{3}{c}{Months at a halving time of}\\\cmidrule(lr){4-6}
 & & & 8 months & 2.7 months & 2.5 months\\\midrule
DeepSeek, open & 3.8 & 16.0 & 32 & 11 & 10\\
Kimi, open & 4.9 & 30.7 & 40 & 13 & 13\\
Zhipu, open & 3.7 & 14.8 & 31 & 10 & 10\\
MiniMax, open & 3.8 & 16.1 & 32 & 11 & 10\\
Xiaomi, closed & 3.8 & 14.0 & 30 & 10 & 10\\
\bottomrule\end{tabular}}
\par\vspace{.5\baselineskip}
\textbf{Panel B. Architecture accounting for documented flagship models}\par
\adjustbox{max width=\textwidth}{\begin{tabular}{llcccc}\toprule
Developer & Flagship & $r$ & $r^\theta$ & $\tau_f^*r^\theta$ & Architecture log share (\%)\\\midrule
DeepSeek & DeepSeek-V3.2 & 18.1 & 6.7 & 107 & 41\\
Kimi & Kimi-K2.5 & 31.2 & 9.5 & 293 & 40\\
Zhipu & GLM-5 & 18.6 & 6.8 & 100 & 42\\
MiniMax & MiniMax-M2 & 23.0 & 7.8 & 126 & 42\\
\bottomrule\end{tabular}}
\par\vspace{.5\baselineskip}
\textbf{Panel C. Documented architecture in observed program portfolios}\par
\adjustbox{max width=\textwidth}{\begin{tabular}{lccc}\toprule
Program & Documented spending coverage (\%) & $\rho_f$ & Architecture log share (\%)\\\midrule
DeepSeek, open & 99.9 & 6.68 & 40.6\\
Kimi, open & 100 & 9.54 & 39.7\\
Zhipu, open & 65.8 & 2.38 & 24.3\\
MiniMax, open & 0.264 & 1.00258 & 0.0925\\
Xiaomi, closed & 0.767 & 1.00756 & 0.284\\
\bottomrule\end{tabular}}
\end{table}

\clearpage
\begin{table}
\small
\noindent\caption[Open weights in the calibrated market]{{\bf Open weights in the calibrated market.} Shares are of the Chinese developers. Changes in consumer surplus and profit are relative to the observed market. Compute is re-optimized in each row. Consumer-surplus log points are $CS_{\rm pts}=100\Delta[\log(1/s_0)/\eta]$; one point corresponds to a first-order money metric of $0.01E$. At observed designs, closing Chinese open models gives a spending share of 15.3\%, a token share of 21.9\%, and a Chinese API profit gain of \$0.059 billion.}\label{tab:cfopen}
\centering
\adjustbox{max width=\textwidth}{\begin{tabular}{P{.3\textwidth}Q{.1\textwidth}Q{.1\textwidth}Q{.13\textwidth}Q{.13\textwidth}Q{.13\textwidth}}\toprule
Scenario & Spending share (\%) & Token share (\%) & Consumer surplus ($CS_{\rm pts}$) & Chinese API profit (\$ billion) & U.S. API profit (\$ billion)\\\midrule
Observed & 19.8 & 42.6 & 0.0 & +0.00 & +0.00\\
Chinese open models close & 14.4 & 21.6 & $-$5.5 & +0.05 & +0.03\\
Half compute, open as observed & 13.4 & 39.2 & $-$6.5 & $-$0.02 & +0.03\\
Half compute, all closed & 9.6 & 19.4 & $-$10.0 & +0.02 & +0.05\\
First-party serving cost $\times1.5$, open as observed & 18.9 & 39.8 & $-$1.0 & $-$0.01 & +0.00\\
Serving cost $\times1.5$, all closed & 12.2 & 13.3 & $-$7.6 & +0.04 & +0.04\\
\bottomrule\end{tabular}}
\end{table}

\clearpage
\begin{table}
\footnotesize
\noindent\caption[Support at every premium, by specification]{{\bf Support at every premium, by specification.} Chinese spending shares in percent. The subsidy and the efficiency gain apply to the constrained programs, and doubled spending raises $E$ at fixed training prices for all developers. $\delta_f$ is the price of additional compute relative to its value to the developer, and ``none'' means that limits cannot be exceeded. Rows follow Table \ref{tab:sens}.}\label{tab:premiumsens}
\centering
\adjustbox{max width=\textwidth}{\begin{tabular}{lccccccccccccc}\toprule
& Base & \multicolumn{5}{c}{50\% subsidy at $\delta_f$ of} & \multicolumn{5}{c}{Efficiency doubled at $\delta_f$ of} & \multicolumn{2}{c}{\shortstack{Spending doubled\\at $\delta_f$ of}}\\\cmidrule(lr){3-7}\cmidrule(lr){8-12}\cmidrule(lr){13-14}
Specification & share & 1 & 1.25 & 1.5 & 2 & none & 1 & 1.25 & 1.5 & 2 & none & 1 & none\\\midrule
Baseline & 19.8 & 41.6 & 33.7 & 27.8 & 19.8 & 19.8 & 41.6 & 33.7 & 27.9 & 27.8 & 27.8 & 22.1 & 13.5\\
All Chinese developers, any common $\Theta_f>1$ & 19.8 & 43.2 & 34.9 & 28.5 & 19.8 & 19.8 & 43.2 & 34.9 & 28.7 & 28.7 & 28.7 & 22.1 & 12.2\\
Only DeepSeek, Kimi, Zhipu & 19.8 & 33.0 & 27.7 & 24.1 & 19.8 & 19.8 & 33.0 & 27.7 & 24.1 & 23.8 & 23.8 & 22.1 & 18.3\\
$\varepsilon=0.31$, fixed tokens & 19.8 & 24.5 & 22.9 & 21.7 & 19.8 & 19.8 & 24.5 & 23.1 & 23.1 & 23.1 & 23.1 & 20.2 & 16.8\\
$\varepsilon=0.42$, outliers kept & 19.8 & 27.8 & 25.0 & 22.9 & 19.8 & 19.8 & 27.8 & 25.0 & 24.6 & 24.6 & 24.6 & 20.6 & 15.7\\
$\varepsilon=0.47$, firm effects & 19.8 & 29.5 & 26.1 & 23.5 & 19.8 & 19.8 & 29.5 & 26.1 & 25.2 & 25.2 & 25.2 & 20.8 & 15.2\\
$\varepsilon=0.51$, replication coefficients & 19.8 & 31.4 & 27.3 & 24.2 & 19.8 & 19.8 & 31.4 & 27.3 & 25.7 & 25.7 & 25.7 & 21.0 & 14.8\\
$\varepsilon=0.72$, cross-section & 19.8 & 49.6 & 39.0 & 30.8 & 19.8 & 19.8 & 49.6 & 39.0 & 30.8 & 28.9 & 28.9 & 23.0 & 12.9\\
$\iota=0.25$ & 19.8 & 44.1 & 35.2 & 28.5 & 19.8 & 19.8 & 44.1 & 35.2 & 28.5 & 27.8 & 27.8 & 22.3 & 12.0\\
$\iota=0.75$ & 19.8 & 38.8 & 32.0 & 26.9 & 19.8 & 19.8 & 38.8 & 32.0 & 27.6 & 27.6 & 27.6 & 21.3 & 14.2\\
$\iota=0.90$ & 19.8 & 36.8 & 30.8 & 26.2 & 19.8 & 19.8 & 36.8 & 30.8 & 27.4 & 27.4 & 27.4 & 20.5 & 14.4\\
$\eta=0.34$ & 19.8 & 46.2 & 36.7 & 29.5 & 19.8 & 19.8 & 46.2 & 36.7 & 29.5 & 28.5 & 28.5 & 22.5 & 13.1\\
$\eta=0.69$ & 19.8 & 32.8 & 28.2 & 24.7 & 19.8 & 19.8 & 32.8 & 28.2 & 26.1 & 26.1 & 26.1 & 21.3 & 14.6\\
Actual relative prices & 21.4 & 43.9 & 35.8 & 29.8 & 21.4 & 21.4 & 43.9 & 35.8 & 29.9 & 29.9 & 29.9 & 23.8 & 14.6\\
\bottomrule\end{tabular}}
\end{table}

\clearpage
\begin{table}
\small
\noindent\caption[Combinations of policies]{{\bf Combinations of policies.} Baseline Chinese spending share 19.8\%. Compute is relative to observed. Consumer surplus is the change $CS_{\rm pts}=100\Delta[\log(1/s_0)/\eta]$, in log points of potential spending. When limits cannot be exceeded, programs with a revealed shadow value above one are at a limit equal to observed compute, and Alibaba has no limit. At $\delta_f=1$, no program has a limit and observed compute is optimal at the calibrated price, which the subsidy halves. In panel B, ``limits doubled'' doubles the limits of the constrained programs only, which equals doubling their efficiency wherever the doubled limit binds, as it does for all constrained programs, and the subsidy covers all Chinese programs.}\label{tab:policycombo}
\centering
\adjustbox{max width=\textwidth}{\begin{tabular}{P{.40\textwidth}Q{.14\textwidth}Q{.15\textwidth}Q{.12\textwidth}Q{.14\textwidth}}\toprule
Scenario & Chinese spending share (\%) & Consumer-surplus change (log points) & DeepSeek compute & Alibaba compute (open models)\\\midrule
\multicolumn{5}{l}{\emph{A. 50\% training subsidy to all Chinese programs}}\\
\quad Limits cannot be exceeded & 23.6 & 4.1 & 1.00 & 6.66\\
\quad Programs already buy at the margin, $\delta_f=1$ & 43.2 & 29.4 & 4.85 & 4.96\\
\midrule\multicolumn{5}{l}{\emph{B. Relaxed access, limits cannot be exceeded}}\\
\quad Limits doubled & 27.8 & 8.9 & 2.00 & 0.90\\
\quad Limits doubled and 50\% subsidy & 30.9 & 12.6 & 2.00 & 6.04\\
\quad All limits removed and 50\% subsidy & 84.9 & 141.9 & 46.77 & 1.28\\
\bottomrule\end{tabular}}
\end{table}

\clearpage
\begin{table}
\footnotesize
\noindent\caption[Scenarios that depend on the size of the wedge]{{\bf Removing the limits and closing open models, by specification.} Chinese shares in percent; CS is the consumer-surplus change $CS_{\rm pts}=100\Delta[\log(1/s_0)/\eta]$, in log points of potential spending. $\tau^*_{\rm DKZ}$ is the geometric mean unconstrained-compute multiple of the open programs of DeepSeek, Kimi, and Zhipu (DKZ), the three constrained developers with developer-specific $\Theta_f$ in the baseline calibration. The same three programs define this statistic in every row. The baseline uses developer-specific $\Theta_f$ where available and the pooled value otherwise; rows with one $\Theta$ apply it to all Chinese developers, including Alibaba. The joint-closure columns reoptimize training compute.}\label{tab:sensextra}
\centering
\adjustbox{max width=\textwidth}{\begin{tabular}{lccccccc}\toprule
& Base share & \multicolumn{3}{c}{No limit} & $\tau^*_{\rm DKZ}$ & \multicolumn{2}{c}{\shortstack{Open models close\\Compute reoptimized}}\\\cmidrule(lr){3-5}\cmidrule(lr){7-8}
Specification & Spend & Spend & Tokens & CS & & Spend & CS\\\midrule
Baseline & 19.8 & 66.2 & 57.1 & +74 & 19.4 & 14.4 & $-$5.5\\
\midrule\multicolumn{8}{l}{\emph{Compute constraint}}\\
$\Theta=2.77$, all developers (from Dec.\ 2024) & 19.8 & 55.5 & 54.3 & +51 & 9.1 & 15.1 & $-$4.8\\
$\Theta=3.77$, all developers & 19.8 & 66.6 & 57.6 & +75 & 15.7 & 15.1 & $-$4.8\\
$\Theta=5.79$, all developers (no Meta) & 19.8 & 79.2 & 62.1 & +115 & 30.6 & 15.1 & $-$4.8\\
$\Theta=3.3$, all developers (price bound, legal hardware) & 19.8 & 61.9 & 56.2 & +64 & 12.4 & 15.1 & $-$4.8\\
$\Theta=1.5$, all developers & 19.8 & 32.6 & 47.5 & +15 & 2.6 & 11.0 & $-$8.8\\
$\Theta=2.0$, all developers & 19.8 & 43.2 & 50.8 & +29 & 4.8 & 13.3 & $-$6.6\\
Only DeepSeek, Kimi, Zhipu constrained & 19.8 & 55.0 & 50.5 & +50 & 24.5 & 13.5 & $-$6.3\\
$\varepsilon=0.31$, fixed tokens & 19.8 & 29.7 & 18.8 & +14 & 6.9 & 15.0 & $-$6.2\\
$\varepsilon=0.47$, firm effects & 19.8 & 41.4 & 42.6 & +32 & 10.5 & 14.7 & $-$6.0\\
$\varepsilon=0.42$, outliers kept & 19.8 & 37.4 & 34.8 & +26 & 9.2 & 14.8 & $-$6.1\\
$\varepsilon=0.51$, replication coefficients & 19.8 & 45.5 & 41.2 & +38 & 11.9 & 14.7 & $-$5.9\\
$\varepsilon=0.72$, cross-section & 19.8 & 78.6 & 66.2 & +101 & 24.4 & 14.3 & $-$5.2\\
\midrule\multicolumn{8}{l}{\emph{Outside option}}\\
$\iota=0.25$ & 19.8 & 71.1 & 59.3 & +53 & 26.8 & 14.5 & $-$2.8\\
$\iota=0.75$ & 19.8 & 60.5 & 54.5 & +91 & 15.3 & 14.5 & $-$9.0\\
$\iota=0.90$ & 19.8 & 56.5 & 52.7 & +102 & 13.4 & 14.6 & $-$11.9\\
\midrule\multicolumn{8}{l}{\emph{Demand and prices}}\\
$\eta=0.34$ & 19.8 & 73.7 & 62.2 & +113 & 22.3 & 14.7 & $-$6.2\\
$\eta=0.69$ & 19.8 & 48.7 & 46.7 & +27 & 13.0 & 13.9 & $-$4.2\\
Actual relative prices & 21.4 & 68.3 & 57.0 & +78 & 18.4 & 15.4 & $-$6.2\\
\bottomrule\end{tabular}}
\end{table}

\clearpage
\begin{table}
\small
\noindent\caption[The subsidy at the margin, by price sensitivity and compute elasticity]{{\bf The subsidy at the margin, by price sensitivity and compute elasticity.} Each cell applies the 50\% training subsidy of Table \ref{tab:cfpolicy} to the constrained programs when they already buy at the margin ($\delta_f=1$). The base Chinese spending share is 19.8\%. For $\delta_f\ge2$ the same subsidy leaves the share at 19.8\% and consumer surplus unchanged in every cell. The first five columns hold $\varepsilon$ fixed as $\eta$ varies. The last two let $\varepsilon$ move with $\eta$ along the calibrated frontier (Lemma \ref{lem:frontier}), as in the rows for $\eta$ of Table \ref{tab:sens}. The 90\% interval of the demand estimate of $\eta$ runs from below zero to 1.19, and the model requires $\eta>0$. The baseline is $\eta=0.431$ and $\varepsilon=0.654$.}\label{tab:subsidygrid}
\centering
\adjustbox{max width=\textwidth}{\begin{tabular}{lccccccc}\toprule
& \multicolumn{5}{c}{Compute elasticity $\varepsilon$ held at} & \multicolumn{2}{c}{$\varepsilon$ on the frontier}\\\cmidrule(lr){2-6}\cmidrule(lr){7-8}
$\eta$ & 0.31 & 0.42 & 0.51 & 0.654 & 0.72 & $\varepsilon$ & Result\\\midrule
\multicolumn{8}{l}{\emph{A. Chinese spending share (\%)}}\\
0.10 & 24.6 & 27.8 & 31.6 & 42.0 & 49.7 & 0.80 & 63.9\\
0.20 & 24.6 & 27.8 & 31.6 & 41.9 & 49.5 & 0.76 & 55.4\\
0.34 & 24.6 & 27.7 & 31.5 & 41.7 & 49.3 & 0.70 & 46.2\\
0.431 & 24.6 & 27.7 & 31.4 & 41.6 & 49.2 & 0.65 & 41.6\\
0.69 & 24.5 & 27.6 & 31.4 & 41.4 & 48.9 & 0.54 & 32.8\\
1.00 & 24.5 & 27.6 & 31.3 & 41.2 & 48.6 & 0.40 & 26.9\\
1.19 & 24.5 & 27.6 & 31.2 & 41.2 & 48.5 & 0.31 & 24.5\\
\midrule\multicolumn{8}{l}{\emph{B. Consumer-surplus change (log points of potential spending)}}\\
0.10 & +27.8 & +44.6 & +63.9 & +114.9 & +152.9 & 0.80 & +224.7\\
0.20 & +14.0 & +22.5 & +32.2 & +57.8 & +76.8 & 0.76 & +91.4\\
0.34 & +8.3 & +13.3 & +19.1 & +34.2 & +45.4 & 0.70 & +40.8\\
0.431 & +6.6 & +10.6 & +15.1 & +27.1 & +35.9 & 0.65 & +27.1\\
0.69 & +4.2 & +6.7 & +9.6 & +17.0 & +22.6 & 0.54 & +10.6\\
1.00 & +2.9 & +4.7 & +6.6 & +11.8 & +15.7 & 0.40 & +4.2\\
1.19 & +2.5 & +3.9 & +5.6 & +10.0 & +13.2 & 0.31 & +2.5\\
\bottomrule\end{tabular}}
\end{table}

\clearpage
\begin{table}
\small
\noindent\caption[Market size with fixed training prices]{{\bf Market size with fixed training prices.} Potential spending changes at fixed training prices. Compute for Chinese developers with $\Theta_f>1$ is capped at the observed level, the last column of Table \ref{tab:cfpolicy}; Alibaba and non-Chinese firms choose compute freely. A smaller market lowers compute at developers whose limit stops binding.}\label{tab:exposure}
\centering
\adjustbox{max width=\textwidth}{\begin{tabular}{Q{.14\textwidth}Q{.14\textwidth}Q{.14\textwidth}Q{.14\textwidth}Q{.14\textwidth}Q{.14\textwidth}}\toprule
Market size ($\times$ observed) & Chinese spending share (\%) & Chinese token share (\%) & Anthropic compute & OpenAI compute & Alibaba compute\\\midrule
$0.5$ & 31.1 & 46.6 & 0.38 & 0.27 & 0.26\\
$1$ & 19.8 & 42.6 & 1.00 & 1.00 & 1.00\\
$2$ & 13.5 & 39.4 & 2.30 & 3.06 & 3.28\\
$4$ & 9.9 & 36.6 & 4.91 & 8.12 & 9.40\\
\bottomrule\end{tabular}}
\end{table}

\clearpage
\begin{figure}
\centering
\includegraphics[width=.68\textwidth]{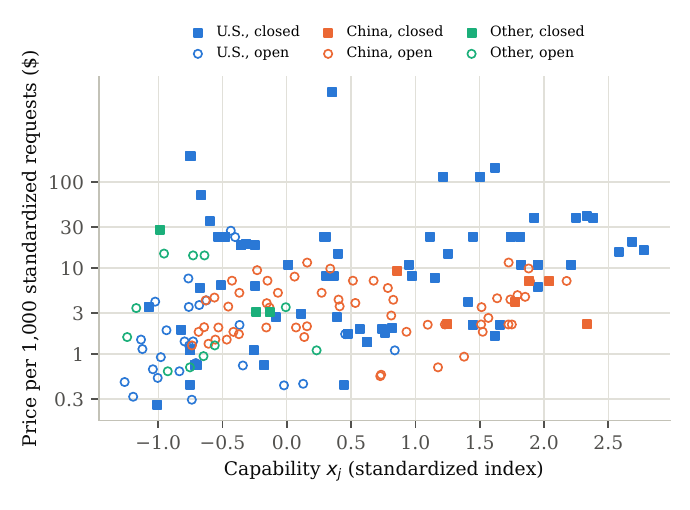}
\caption[Price and capability, last eight weeks]{{\bf Price and capability, last eight weeks.} Each mark is a product. Filled squares are closed; hollow circles are open-weight.}\label{fig:pricecap}
\end{figure}

\clearpage
\begin{figure}
\centering
\includegraphics[width=.68\textwidth]{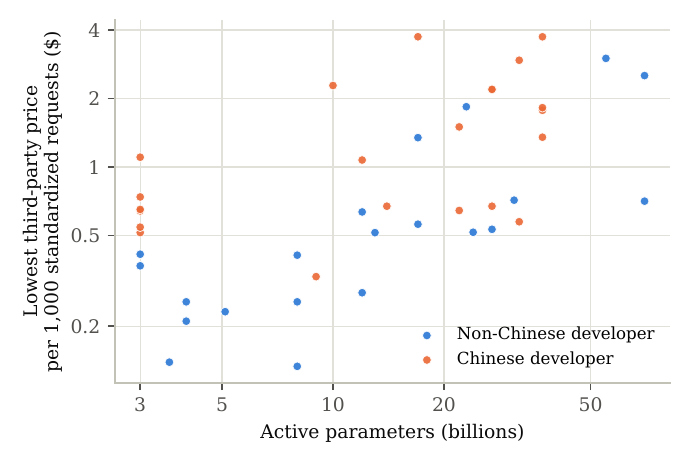}
\caption[Host prices and model size]{{\bf Host prices and model size.} Lowest third-party price against active parameters for open-weight models with known size and at least two hosts.}\label{fig:hosting}
\end{figure}

\clearpage
\begin{figure}
\centering
\includegraphics[width=.75\textwidth]{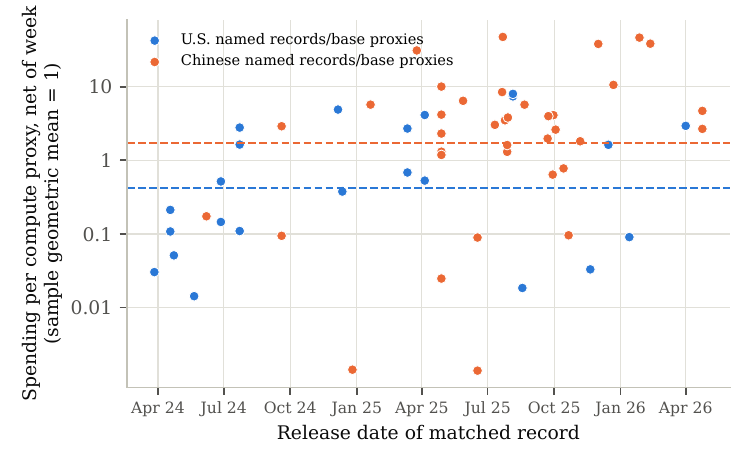}
\caption[Spending per unit of compute, open-weight runs]{{\bf Spending per unit of compute, open-weight runs.} Each mark is an open-weight run, averaged over its weeks after removing week means. Dashed lines are group means in logs. The regression in Table \ref{tab:shadow} also controls for age.}\label{fig:shadow}
\end{figure}

\clearpage

\clearpage
\begin{figure}
\centering
\includegraphics[width=.78\textwidth]{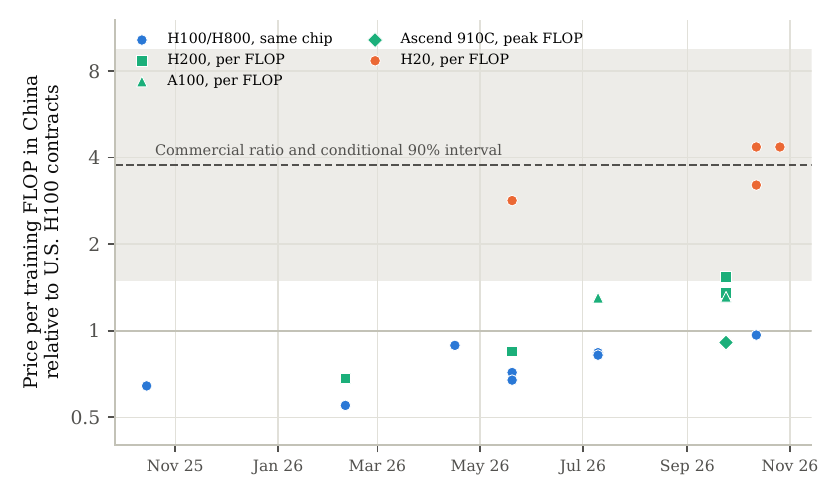}
\caption[Price of a training FLOP in China relative to the United States]{{\bf Price of a training FLOP in China relative to the United States.} Each mark is a rental quote in China divided by the U.S. one-year contract price of an H100 on the same date, per dense BF16 FLOP. The shaded band is the revealed shadow ratio's 90\% interval clustered by training record, and the dashed line its point estimate (Table \ref{tab:shadow}).}\label{fig:computeprices}
\end{figure}

\clearpage
\begin{figure}
\centering
\includegraphics[width=.75\textwidth]{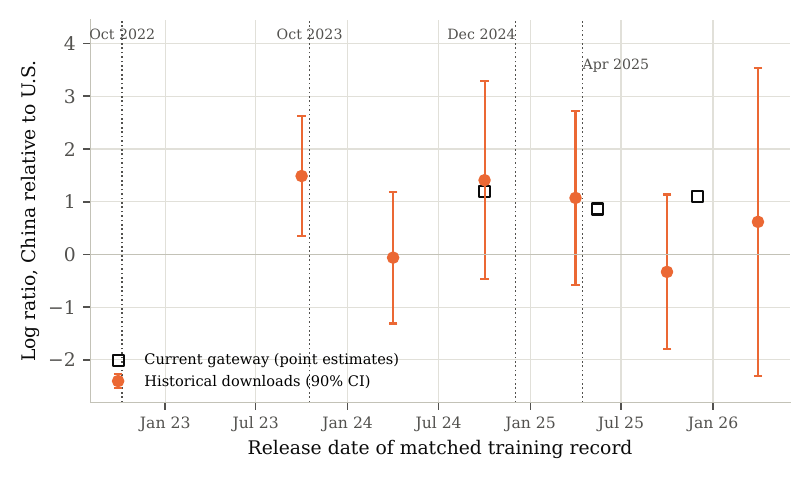}
\caption[Adoption per FLOP by release date, China relative to the United States]{{\bf Adoption per FLOP by release date, China relative to the United States.} Circles: China and U.S. difference in log downloads per FLOP by release half-year, at the same compute, with 90\% intervals. Squares: the gateway estimate by release period. Dotted lines mark the export-control rules of October 2022, October 2023 and December 2024, and the April 2025 licensing requirement for the H20.}\label{fig:shadowtiming}
\end{figure}

\clearpage
\section{Further Checks on the Shadow Value}\label{supp:checks}

\paragraph{Rental prices.} Remark \ref{rem:pricebound} states the procurement conditions under which rental prices provide an upper bound on $\Theta$. We collected 20 quotes for renting servers in China between October 2025 and October 2026 \citep{smm2026computing,cailian2026h100,sina2026survey}, converted them to dollars per dense training FLOP at 720 hours a month and 7.15 yuan per dollar, using dense BF16 throughputs of 989 TFLOPS for the H100 and 148 for the H20 \citep{nvidia2023h100,shilov2023h20}, and divided them by the U.S. one-year contract price and Silicon Data's on-demand index for H100 servers on the same dates \citep{silicondata2026h100,computingpower2026index}. H100 and H800 servers rent in China at 0.55 to 0.97 times the U.S. contract price, in line with a ratio of about 0.6 for A100 servers at small Chinese providers in 2024 \citep{trendforce2024rent}. The H20 rents for about half to two thirds of the price of an H100 server but delivers 15\% of its dense throughput, so it costs 2.8 to 4.4 times the U.S. contract price per FLOP (median 3.8) and 2.5 to 3.4 times the on-demand index (median 3.0). The one Ascend 910C quote corresponds to 0.91 times the contract price and 0.72 times the on-demand index at peak throughput, with lower utilization in practice. The quoted ratio for H100 servers rose from 0.64 in October 2025 to 0.97 in October 2026, a comparison that combines changes in quoted prices and contract terms. If H20s could be bought in any quantity at these prices, Remark \ref{rem:pricebound} would turn the price ratio and the shadow value into a threshold for the subsidy. At the pooled estimate of 3.77, even the highest quote implies a threshold of only 14\%. At the lower end of the record-level interval, the median quote implies 61\%.

\paragraph{Reading the gateway estimate.} Restricting the gateway comparison to models released from December 2024 yields a ratio of 2.77. Meta accounts for eight of the 23 U.S. reference records, the largest contribution from any U.S. developer, and excluding Meta gives 5.79. Two closed models provide additional comparisons relative to U.S. training prices. Xiaomi's MiMo-V2.5-Pro, observed for one week before its weights were released, gives 13.23, and Alibaba's Qwen3-Max gives 0.77. Lower adoption values or an unanticipated demand shift toward Chinese developers raise the gateway ratio, while a smaller gateway share of marginal returns relative to the U.S. reference lowers it (Remark \ref{rem:channels}).

\paragraph{Developer-level inference.} Origin varies only across developers, and the gateway comparison has five Chinese and eight U.S. developers, of which Alibaba and Meta supply more than half of the record-weeks. Panel B of Table \ref{tab:shadow} therefore clusters by developer. Conventional clustered standard errors give a 90\% interval of 1.13 to 12.6 but tend to be too small with so few clusters. The bias-reduced estimator with Satterthwaite degrees of freedom \citep{imbens2016robust}, here 5.2, gives 0.87 to 16.4. The restricted wild cluster bootstrap \citep{cameron2008bootstrap,webb2023reworking} gives 0.72 to 25.4, the widest of the three intervals. The permutation test compares the estimate with those from every assignment of the Chinese label to five of the 13 developers and gives a $p$-value of 0.12. When one developer is left out, the estimate is lowest without the Allen Institute for AI and highest without Meta or OpenAI, and it stays above 1.6 in all three samples.

\paragraph{Downloads.} Developers of open models are paid in adoption, and downloads offer a second measure of it; open-model downloads have shifted toward Chinese developers \citep{longpre2025economies}. Using public Hugging Face listings, we aggregate downloads for 220 open-weight runs with compute records: 104 Chinese, 66 U.S., and 50 from elsewhere. Download adoption is concentrated among smaller models used locally, with a shallow compute gradient. We compare runs of the same release half-year at the same compute. Chinese runs receive 1.6 times as many downloads per FLOP as U.S. runs (log difference 0.50, standard error 1.20) and 2.8 times as many over the most recent 30 days. The download point estimate is directionally aligned with the gateway estimate; 45 of the 104 Chinese runs belong to Alibaba's Qwen family. The two channels measure different forms of adoption: gateway spending provides the commercial estimate, and downloads serve as a separate check.

\paragraph{Power-calibrated timing diagnostic.} Corollary \ref{cor:shadowdid} motivates a cohort-timing diagnostic for discrete changes in the relative compute wedge. Under its comparability conditions, a discrete tightening that raises the relative wedge predicts an increase in Chinese adoption per FLOP relative to the U.S. reference. We assign runs to the regimes defined by the rules of October 2022, October 2023 and December 2024 and the H20 licensing requirement of April 2025, using release dates and allowing three months for training (Table \ref{tab:shadowtiming} and Figure \ref{fig:shadowtiming}). Chinese runs in the download sample begin in 2023, after the first rule. The October 2023 difference-in-differences is $-0.03$ (standard error 1.14). At this precision, conventional power corresponds to approximately a 24-fold change in $\Theta$. The cohort comparisons describe the diagnostic's detection scale; the contemporaneous gateway comparison in Table \ref{tab:shadow} provides the main commercial-scarcity estimate, and rental prices in Table \ref{tab:computeprices} provide an independent market-price benchmark. In the full download sample, the Chinese regime coefficients are 0.74 for runs released after the October 2023 rule and 0.10 and \ensuremath{-}1.12 after the later rules. Excluding Alibaba, whose Qwen family accounts for many Chinese runs, gives an October 2023 change of \ensuremath{-}1.91 (standard error 0.97). Gateway point estimates are 3.3 before March 2025 and 2.4 and 3.0 in the subsequent release periods; these are descriptive cohort comparisons based on small numbers of training records. Developers outside the United States and China have an estimated October 2023 change of 0.06 (standard error 0.83). Higher-frequency adoption and procurement data would extend the diagnostic to smaller regulatory shifts.

\clearpage
\section{Limitations}\label{app:limits}

\paragraph{Calibration.} The quantitative exercises combine demand calibration, expansion paths anchored at observed designs, and an at-cost interpretation of host prices. The price coefficient is estimated with limited precision, so the paper reports the main comparisons over a range of substitution parameters. Their direction is common to all specifications, and their size depends mainly on the compute elasticity (Section \ref{sec:robust}). With the estimated elasticity of host prices with respect to active parameters in place of one, $\varepsilon$ would be about 0.74, slightly above the range in Table \ref{tab:sens}. The frontier at the calibrated parameters implies smaller models trained on more data than developers built. The sign restriction of the design-mix condition holds at 67\% of the disclosed runs under the fit of \citet{hoffmann2022} and at 93\% under the first replication fit (Table \ref{tab:designfit}).

\paragraph{Classification.} The classification of developers as constrained rests on relative adoption per unit of compute. It requires that developers have comparable adoption values, technology elasticities, and gateway coverage, with compute chosen optimally for expected adoption. With 13 developers, the 90\% interval for the pooled ratio is 0.72 to 25.4 and does not exclude equal compute costs, and the classification uses point estimates.

\paragraph{Architecture.} The evidence on sparsity compares developers that chose their architectures. It is precise across developers and less so within them (Section \ref{app:arch}). The valuation of documented architectures holds loss coefficients fixed, and actual serving costs may also change after reoptimization.

\paragraph{Support.} The premium on additional compute is constant in the analysis, whereas an actual premium may rise with the quantity bought. The comparison of a subsidy with an efficiency gain of equal proportion does not model what either one costs to obtain. Data on developers' purchases of compute would show where they stand between the two ends of the range that the paper studies, and data on their access to chips and finance would connect the measured ratio to its sources.

\paragraph{Scope.} The two-stage model treats closed and open programs separately and conditions on product sets and release choices. Hosting prices and downloads are measured after the usage window. Joint modeling of compute, architecture, and openness would extend the framework to technology and release choices over time.

\end{document}